\documentclass[10pt,letterpaper]{article}

\usepackage{amsmath, amsthm, amssymb}
\allowdisplaybreaks 

\usepackage{amssymb,epsfig}

\usepackage[bookmarks=true]{hyperref}

\makeatletter

\gdef\@punct{.\ \ }  
\def\@sect#1#2#3#4#5#6[#7]#8{%
  \ifnum #2>\c@secnumdepth
     \def\@svsec{}
  \else
     \refstepcounter{#1}\edef\@svsec{%
     \ifnum #2>0{{\csname the#1\endcsname}}.\fi%
    \hskip .5em}
  \fi
  \@tempskipa #5\relax
  \ifdim \@tempskipa>\z@
     \begingroup #6\relax
       \@hangfrom{\hskip #3\relax\@svsec}{\interlinepenalty \@M #8\par}
     \endgroup
     \csname #1mark\endcsname{#7}
     \addcontentsline{toc}{#1}{\ifnum #2>\c@secnumdepth\else
          \protect\numberline{\csname the#1\endcsname}\fi#7}
  \else
     \def\@svsechd{#6\hskip #3\@svsec #8\@punct\csname
#1mark\endcsname{#7}
     \addcontentsline{toc}{#1}{\ifnum #2>\c@secnumdepth \else
          \protect\numberline{\csname the#1\endcsname}\fi#7}}
  \fi
  \@xsect{#5}}

\def\@ssect#1#2#3#4#5{\@tempskipa #3\relax
  \ifdim \@tempskipa>\z@
     \begingroup #4\@hangfrom{\hskip #1}{\interlinepenalty \@M
#5\par}\endgroup
  \else \def\@svsechd{#4\hskip #1\relax #5\@punct}\fi
  \@xsect{#3}}

\makeatother
\def\qed{\hskip 3pt \hbox{\vrule width4pt depth2pt height6pt}}

\newtheorem{Lemma}{Lemma}
\newtheorem{Example}[Lemma]{Example}
\newtheorem{Theorem}[Lemma]{Theorem}
\newtheorem{Proposition}[Lemma]{Proposition}
\newtheorem{Corollary}[Lemma]{Corollary}
\newtheorem{Definition}[Lemma]{Definition}

\newtheorem{Remark}[Lemma]{Remark}

\usepackage{calc}
\usepackage{tikz}
\usepackage{caption}
\usepackage{mathptmx}
\usepackage{bm}
\usepackage{booktabs}

\usepackage{needspace}
\usepackage{microtype}
\newcommand{\R}{\mathbb{R}}
\newcommand{\cA}{\mathcal{A}}
\newcommand{\cE}{\mathcal{E}}
\newcommand{\cU}{\mathcal{U}}

\pgfmathsetmacro{\squarePlotExponent}{2*ln(1+sqrt(2))/ln(2)}
\pgfmathsetmacro{\squarePlotHeight}{2*(sqrt(2)-1)}
\pgfmathsetmacro{\squarePlotSlope}{\squarePlotExponent*\squarePlotHeight/2}

\title{Maximum Interference Degree and
Maximal Scheduling Under Cumulative Interference}

\author{Ashwin Ganesan\thanks{School of Natural and Computing Sciences,
		University of Aberdeen Mumbai, Chromium, Jogeshwari--Vikhroli Link Road,
		Powai, Mumbai 400072, Maharashtra, India.
		E-mail: \texttt{ashwin.ganesan@abdn.in}, \texttt{ashwin.ganesan@gmail.com}.}}
\date{}

\hypersetup{pdftitle={Maximum Interference Degree and Maximal Scheduling Under Cumulative Interference},
  pdfauthor={Ashwin Ganesan}}
\begin{document}
\maketitle

\begin{abstract}
\noindent
How long does a greedy distributed maximal scheduling
algorithm take to serve a fixed batch? Consider
$N\ge2$ equal-power stations in the plane. A
station at distance $d$ contributes interference $d^{-\gamma}$,
where $\gamma>0$. A set is feasible if each member receives
less than a common threshold. Minimal infeasible sets
form hyperedges. At time zero and after each
completion, a priority scan admits each unfinished
station whose addition preserves feasibility.
Each station adds to its demand the weighted demands of
its neighbors, with weight $1/(h-1)$ for a smallest shared
edge of size $h$. The largest row sum bounds completion
time. Its maximum ratio to the minimum schedule length
over nonzero batches is the interference degree.
In a star the leaves are feasible together and each
conflicts with the hub. We resolve two open problems.
First, equal spacing on the circle where one transmitter
meets the threshold at the hub always attains the maximum
leaf count $r=r(\gamma)$, which ranges from two to five.
Second, the interference degree is unbounded even at
fixed $\gamma$. Its exact maximum over all placements of
$N$ stations is $N-1$ for $N\le r+1$ and $(N+r-2)/2$
otherwise.
This ratio can be attained when every maximal schedule
for the batch is optimal. On any finite hypergraph with
$N\ge2$ vertices and feasible singletons, serving a maximal
feasible subset of unfinished vertices almost everywhere
takes at most $1+\lfloor (N-1)^2/4\rfloor/(N-1)$ times the
minimum schedule length. Collinear placements attain equality
for odd $N$ at every $\gamma>0$ and for even $N$ at every
$\gamma\ge2$.
\end{abstract}


\tableofcontents

\Needspace{7\baselineskip}
\section{Introduction}\label{sec:intro}

Can a distributed algorithm accept a new airtime request
without delaying any request beyond the end of the frame?
Let $S$ consist of $N\ge2$ distinct stations. Including the
new request, the input is a frame of length $t>0$ and a
nonzero vector $\tau=(\tau(i))_{i\in S}$ of nonnegative
airtime demands, all available at time zero. Several stations
may transmit simultaneously subject to interference constraints
\cite{Ganesan:ToN:2020,Ganesan:TIT:2021}.

One approach is to use a sufficient condition for admission
that can be checked at each station. For example, suppose
a conflict graph joins pairs of stations that cannot transmit
together. Each station adds its own demand to the demands of
its neighbors. If each sum is at most $t$, the demands can
be met. These inequalities are known as the row constraints
\cite{Gupta:Musacchio:Walrand:07,Ganesan:2009,Ganesan:2010}.

How much longer must the frame be for the row test to
accept every batch that fits the original frame? For a graph
with at least one edge, the smallest factor is the maximum
number of pairwise nonadjacent neighbors of a vertex
\cite[Theorem~3]{Ganesan:2009}, \cite[Theorem~3]{Ganesan:2010}.
This number, the interference degree, also appears in
throughput guarantees for maximal scheduling with arrivals
\cite{Chaporkar:Kar:Sarkar:2005,Chaporkar:Kar:Luo:Sarkar:2008}.
For unit disk graphs it is at most five
\cite[discussion preceding Corollary~14]{Ganesan:WN:2014}.

A station may tolerate the interference from any one of
several other stations and yet be unable to tolerate their
cumulative interference. We consider equal-power stations
in the plane. In a network $\langle S,\gamma,\beta\rangle$,
a station at distance $d$ contributes interference
$d^{-\gamma}$, where $\gamma>0$ is the path loss exponent.
A set is feasible if the interference at each of its members
from all the others is strictly less than $\beta>0$.
The inclusion-minimal infeasible sets are the edges of a
hypergraph $H$ on $S$ \cite{Ganesan:TMC:2025}. A set is
independent if it contains no edge, equivalently if it is
feasible. Distinct stations are neighbors if they share
an edge.

The row constraints now weight the demands of the neighbors
according to the rule of Li and Negi \cite[eq.~(5)]{Li:Negi:2012},
also used in \cite[p.~2954]{Ganesan:TIT:2021}. For distinct
stations $i,j$, if a smallest edge containing both has size $h$,
station $i$ assigns weight $1/(h-1)$ to the demand of $j$.
If no such edge exists, the weight is zero. Given these weights
and its neighbors' demands, each station adds its own demand
to the weighted sum. The largest of the resulting sums,
including rows of idle stations, is the row bound
$B(H,\tau)$. The test admits the request if $B(H,\tau)\le t$.
A failed test leaves feasibility undecided.

Consider a greedy distributed maximal scheduling algorithm.
We adapt the greedy maximal scheduling procedure of
\cite[Section~III]{Li:Negi:2012} to our batch model,
performing a scan at time zero and after each completion
while work remains. Scan stations with unmet demand in a common priority
order, starting with the empty set. Accept each station
whose addition preserves feasibility. Rejection persists as
the set grows, so the result is \emph{maximal} since no
further unfinished station can join feasibly. Each accepted
station transmits at unit rate until the next completion.
The order may change between scans.

For a distributed scan, each station knows its incident
edges and which neighbors are unfinished. It waits for
the decisions of its higher-priority unfinished neighbors,
accepts unless this would complete an edge, and sends its
decision to its lower-priority unfinished neighbors.
Stations with no pending dependencies can decide in parallel.
We count airtime, excluding constraint discovery, message
exchange and synchronization. Theorem~\ref{thm:batch-duration}
bounds the completion time by $B(H,\tau)$ for every order.

For fixed $H$, the largest ratio of $B(H,\tau)$ to the
minimum completion time, over nonzero batches $\tau$, is the
interference degree $\sigma(H)$
\cite[Theorem~8]{Ganesan:TIT:2021}. We resolve two open
problems from \cite[Sections~X and~XII]{Ganesan:TMC:2025}.
First, does equal spacing always realize the largest star?
Second, how large can the interference degree of a realizable
hypergraph be? Theorems~\ref{thm:main:intro} and~\ref{thm:exact}
answer these questions, respectively.

The star $K_{1,k}$ has just the $k$ pair edges from a hub
to its leaves. An induced restriction keeps exactly the
edges wholly contained in the selected vertex set.
In a graph with an edge, $\sigma(H)$ counts the leaves
of a largest induced star. In our model no induced star
has more than five leaves, yet at fixed $\gamma$ the
worst ratios to the optimum grow as $N/2+O(1)$ for the
row bound and $N/4+O(1)$ for maximal scheduling.

\Needspace{7\baselineskip}
\subsection{Simultaneous transmission and the accuracy of the row bound}

A hypergraph is realizable at exponent $\gamma$ if some
placement and some threshold generate it up to relabeling.
At threshold one the leaves of $K_{1,k}$ must lie in the
closed unit disk about the hub and be feasible together.
Let $r(\gamma)$ be the largest possible number of leaves
\cite[Definition~26]{Ganesan:TMC:2025}. Antipodal leaves
work. Among six leaves two subtend an angle at most $\pi/3$
at the hub and are at distance at most one, so cannot
transmit together. Can equal spacing on the boundary
always attain $r(\gamma)$?

For each integer $k\ge1$, put the hub at the origin $0$
and let $\cU_k$ consist of $k$ equally spaced points on
the unit circle, starting at $(1,0)$. With the hub silent
and all $k$ points active, each receives
\[
 F_k(\gamma)=\sum_{m=1}^{k-1}(2\sin(m\pi/k))^{-\gamma}
\]
from the others, with the empty sum understood as zero.
Let $u(\gamma)$ be the largest $k$ for which $F_k(\gamma)<1$.
The construction in \cite[Lemma~34]{Ganesan:TMC:2025} gives
\begin{equation}\label{eq:u:le:r}
 u(\gamma)\le r(\gamma)\qquad(\gamma>0).
\end{equation}
Theorem~\ref{thm:main:intro} resolves the question of equality
posed in \cite[Section~X]{Ganesan:TMC:2025}.

	\Needspace{4\baselineskip}
	\begin{Theorem}\label{thm:main:intro}
		Fix $\gamma>0$ and an integer $k\ge1$. The star $K_{1,k}$ is
		realizable at path loss exponent $\gamma$ if and only if
		$F_k(\gamma)<1$. Whenever this
		holds, the network $\langle\cU_k\cup\{0\},\gamma,1\rangle$
		realizes the star with hub at the origin. Consequently
		$u(\gamma)=r(\gamma)$.
	\end{Theorem}

For $k=3,4,5$ let $\gamma_k$ be the unique positive root
of $F_k(\gamma)=1$ (Proposition~\ref{prop:threshold}).
As $\gamma$ increases, $r(\gamma)$ rises from two to five,
increasing by one just after each of
$\gamma_3=\log_3 4$, $\gamma_4=\log_2(3+2\sqrt2)$ and
$\gamma_5=4.8556211\ldots$. Equality is forbidden, so
$r(\gamma_k)=k-1$. The threshold for the regular triangle
was computed in \cite[Lemma~33]{Ganesan:TMC:2025}.
Theorem~\ref{thm:main:intro} makes it sharp over all
three-leaf placements. Section~\ref{sec:corollary}
derives the square threshold in closed form and gives
an exact equation and a certified interval for the pentagon.

Now fix a station $i$ in a larger network. Among any independent
set of its neighbors, the members of weight one, together with
$i$, induce a star whenever there is at least one such member.
Thus $r(\gamma)$ bounds their number even when the whole
hypergraph is far from a star. Let $\Sigma_\gamma(N)$ be the
largest $\sigma(H)$ over all $N$-station networks at exponent~$\gamma$.

\Needspace{4\baselineskip}
\begin{Theorem}[Exact maximum]\label{thm:exact}
Fix $\gamma>0$ and let $r=r(\gamma)$. For every integer $N\ge2$,
\[
 \boxed{\displaystyle
 \Sigma_\gamma(N)=
 \begin{cases}
 N-1,&2\le N\le r+1,\\[2pt]
 (N+r-2)/2,&N\ge r+2 .
 \end{cases}}
\]
\end{Theorem}

For a fixed network, maximize the contribution of one
unit of simultaneous service over all rows and feasible
sets. Requiring the row station to be absent gives $\Delta'$,
and requiring it to be present gives $\Delta''$
(Definition~\ref{def:degree}). Over placements the two
maxima are $\Sigma_\gamma(N)$ and $N/2$, respectively,
possibly on different networks (Corollary~\ref{cor:local}).

\noindent\textbf{Completion time
(Theorem~\ref{thm:batch-duration}).}
On any finite hypergraph with $N\ge2$ vertices and feasible
singletons, fix a nonzero batch of nonnegative demands.
Write $\chi_f$ for the minimum completion time, $B$ for
the row bound and $T$ for the duration of any measurable
schedule serving an inclusion-maximal feasible set of
unfinished vertices at unit rate almost everywhere until
completion. Put $n=N-1$ and
$\rho_N=1+\lfloor n^2/4\rfloor/n$. Then
\[
 \boxed{\chi_f\le T\le\min\{B,\rho_N\chi_f\}.}
\]
The active set may change between completions.
The factor $\rho_N$ is sharp for every $N$. A fixed
priority order on a line attains both upper bounds
simultaneously for odd $N$ at every $\gamma>0$ and for
even $N$ at every $\gamma\ge2$
(Section~\ref{subsec:two-orders}).

At $\gamma=4$, Theorem~\ref{thm:exact} first gives a
sixfold row ratio at $N=10$. In Section~\ref{sec:ring}
give unit demand to four leaves and four distant stations.
Leave the hub and the auxiliary station idle. All eight
transmitters can run together, so every maximal schedule
finishes in one unit. The idle hub's row is $4+4/2=6$.
Even with strictly positive demands the row ratio can
approach six (Section~\ref{subsec:noconstant}).

At the same $N=10$ and $\gamma=4$, the largest possible
delay ratio $T/\chi_f$ is $\rho_{10}=1+20/9=29/9$.
A sixfold \emph{delay} requires at least 21 stations,
since Theorem~\ref{thm:batch-duration} gives
$T/\chi_f\le\rho_N\le(N+3)/4$.
Section~\ref{subsec:two-orders} attains six with exactly
21 stations at every positive exponent.

\Needspace{7\baselineskip}
\subsection{Proof ideas for the two extremal problems}

To see why equal spacing works, normalize the threshold to one.
In a realized star, projecting the leaves onto the unit circle about the hub can only
decrease their mutual interference or leave it unchanged
\cite[Lemmas~13 and~14]{Ganesan:TMC:2025}. The classical
circle energy inequality minimizes the average interference
at equal spacing. Every leaf then receives this same average,
which is strictly below one. Section~\ref{sec:key} gives
the short cyclic proof, Remark~\ref{rem:classical} gives
the history and Section~\ref{sec:main} completes the proof
of Theorem~\ref{thm:main:intro}.

For $N\ge r+3$ a count and a construction already give
\[
 (N+r-2)/2\le\Sigma_\gamma(N)\le(N+r-1)/2
\]
(Theorem~\ref{thm:sigma}). This settles the growth rate.
Most of the proof of Theorem~\ref{thm:exact} is devoted
to the remaining half unit. The geometric result that
settles it, Lemma~\ref{lem:exclude}, is a main contribution
in its own right. Together with our construction, it gives
an exact realizability criterion for an infinite family
of interference hypergraphs (Corollary~\ref{cor:prescribed}).
By~\eqref{eq:count}, exceeding the lower bound forces
all $N-1$ other stations to be independent together and
to be neighbors of the hub. Exactly $r$ are \emph{pair
neighbors}, each forming a two-element edge (a \emph{spoke})
with the hub. Put $q=N-1-r$ for the number of exterior
stations, those outside the hub's pairwise conflict disk.
An edge joining the hub to an exterior station cannot
contain a spoke by minimality. Lemma~\ref{lem:exclude}
rules out triples, so each such edge needs at least three
exterior stations. If $q=2$ neither can be a neighbor.
If $q\ge3$ their total weight is at most $q/3\le(q-1)/2$
(Section~\ref{sec:exact-proof}).

For a concrete placement problem, prescribe exactly $k$
spokes $\{h,s_i\}$ and $m\ge1$ triples $\{h,z,p_j\}$ on
distinct stations $h,z,s_1,\ldots,s_k,p_1,\ldots,p_m$.
Corollary~\ref{cor:prescribed} shows that this edge list
is realizable exactly when $k<r$, independently of $m$.
With all $r$ spokes, Section~\ref{sec:ring} retains the
triples and allows additional edges. The station $z$
remains in the network but is omitted from the independent
set used to evaluate the hub row. Its weight is $1/2$.

For the scheduling bound, go from Section~\ref{subsec:sigma}
directly to Section~\ref{sec:schedule} and the two priority
orders in Section~\ref{subsec:two-orders}. The geometry
begins in Section~\ref{sec:stars}. Section~\ref{sec:sigma}
reduces Theorem~\ref{thm:exact} to Lemma~\ref{lem:exclude},
proved in Section~\ref{sec:exclude:proof} and
Appendix~\ref{sec:pair}. Section~\ref{sec:examples} gives
extremal placements. Section~\ref{sec:conclusion} shows
why their margins matter. A fixed positive relative margin
at every receiver in every feasible set bounds both ratios
independently of $N$.

\Needspace{7\baselineskip}
\subsection{Related work}\label{sec:related}

\emph{Graph models.}  A conflict graph joins incompatible pairs.  For conflict
graphs, Chaporkar et al.\
\cite{Chaporkar:Kar:Sarkar:2005,Chaporkar:Kar:Luo:Sarkar:2008}
give throughput guarantees for maximal scheduling in terms of the
interference degree, and show that they are tight in their traffic model,
with adverse arrival patterns and scheduling choices.  For graphs with
at least one edge, this parameter coincides with the induced star number
of \cite{Ganesan:2009,Ganesan:2010}, where it is shown to equal the
exact worst-case performance factor of the row constraints.  Bounds on the
	interference degree are known for several structured classes.  In the unit disk
    model, two points are adjacent when their distance is at most a fixed
    radius \cite{Huson:Sen:1995}. A unit disk graph
	has no induced subgraph isomorphic to $K_{1,6}$ \cite[Lemma~3.2]{MaratheEtAl:1995}, so its
	interference degree is at most $5$.
	For the line networks in \cite[Theorem~17]{Ganesan:ToN:2020},
	all transmissions are directed to the right and each node can
	reach at most two nodes to its right. Under the protocol model
	of Construction~11 there, the conflict graph has interference
	degree at most three, and this bound is sharp.
	For the protocol interference model, see \cite{Gupta:Kumar:2000}.  The conflict
	graphs used for user pairing in non-orthogonal multiple access (NOMA) cellular
	networks in \cite{Kose:etal:IEEECommLett:2021} are claw-free, that is, they
	have no induced $K_{1,3}$, so their interference degree is at most $2$.

	\emph{Hypergraph models.}  Hypergraph models of cellular systems were studied in
	\cite{McEliece:Sivarajan:1991,McEliece:Sivarajan:1994,Sarkar:Sivarajan:1998,Sarkar:Sivarajan:VTC:2002}.
	Sarkar and Sivarajan \cite{Sarkar:Sivarajan:1998} showed that a cellular system
	can carry more traffic when it is modeled by a hypergraph than when it is
	modeled by a graph.  Zhang, Song and Han \cite{Zhang:Song:Han:2016} used
	hypergraph coloring to allocate channels in device-to-device underlay
communication. Li and Negi \cite[Theorem~1]{Li:Negi:2012}
give a sufficient condition for rate stability under their
arrival assumptions. For a fixed batch,
\cite[Corollary~4 and Theorem~8]{Ganesan:TIT:2021}
gives the weighted row test and its exact worst-case
factor. The time to clear a backlog with no new arrivals
is also called \emph{evacuation time}. Sang, Gupta and Ji
\cite{Sang:Gupta:Ji:2018} analyze specific scheduling
algorithms under matching constraints.
For resource-constrained list scheduling without precedence
constraints, Garey and Graham \cite[Theorem~3]{Garey:Graham:1975}
give a factor of $(p+1)/2$ relative to the best list on
$p\ge2$ processors. Theorem~\ref{thm:batch-duration} bounds
$T/\chi_f$ for every maximal schedule in terms of the vertex
count of a finite hypergraph with feasible singletons. Halld\'orsson and Tonoyan
\cite{Halldorsson:Tonoyan:2021} approximate physical
interference constraints by conflict graphs.

	\emph{The physical model and realizability.}  Avin et al.\
	\cite{Avin:Emek:etal:JACM:2012} study the reception zones of the stations when
	all stations transmit simultaneously, the reception zone of a station being
	the set of points at which its transmission is received, and prove that these
	zones are convex if all transmission powers are equal and the reception
	threshold is at least $1$.
As in \cite{McEliece:Sivarajan:1994,Sarkar:Sivarajan:1998},
we ask which sets can transmit simultaneously.
The planar equal-power model was studied at exponent four
in \cite{Ganesan:ICDCN:23} and for arbitrary positive
exponents in \cite{Ganesan:TMC:2025}. The regular placement
already gives sufficiency in Theorem~\ref{thm:main:intro}
\cite[Lemma~34]{Ganesan:TMC:2025}. We prove necessity and
determine the maximum interference degree for each order
and exponent. See Remarks~\ref{rem:openproblems}
and~\ref{rem:classical} for the transition ranges and the
circle energy inequality.

\Needspace{7\baselineskip}
\section{The interference model and preliminaries}\label{sec:prelim}

Throughout, $\lVert a\rVert$ denotes the Euclidean norm of $a\in\R^2$,
$d(a,b):=\lVert a-b\rVert$ the Euclidean distance between points
$a,b\in\R^2$, and $[k]:=\{1,2,\ldots,k\}$, with $[0]:=\varnothing$.  The \emph{closed unit disk}
is $\{x\in\R^2:\lVert x\rVert\le 1\}$ and the \emph{unit circle} is its
boundary $\{x\in\R^2:\lVert x\rVert=1\}$, both centered at the origin.
A hypergraph $H=(V,\cE)$ is finite, with $\cE\subseteq 2^V$.
It is \emph{$q$-uniform} if every edge has size $q$.
For $T\subseteq V$ its restriction to $T$ is
$H[T]=(T,\{e\in\cE:e\subseteq T\})$.
We identify hypergraphs up to relabeling when discussing
realizability. We first recall the model of
\cite{Ganesan:TMC:2025}.

\Needspace{7\baselineskip}
\subsection{Wireless networks and their hypergraphs}\label{sec:star-test}

A \emph{wireless network} is a triple $\cA=\langle S,\gamma,\beta\rangle$,
where $S=\{s_1,\ldots,s_N\}\subseteq\R^2$ is a finite set of pairwise
distinct points, called \emph{stations}, $\gamma>0$ is the \emph{path loss
	exponent}, and $\beta>0$ is the \emph{reception threshold}.  For
$W\subseteq S$ and $w\in W$, the \emph{energy} (interference) at $w$ due to
transmissions by the stations in $W-\{w\}$ is
\begin{equation}\label{eq:energy:def}
E(W-\{w\},\,w)\;=\;\sum_{s\in W-\{w\}}\frac{1}{d(s,w)^\gamma},
\end{equation}
an empty sum being $0$.  More generally, for a finite set $A\subseteq\R^2$ and
a point $w\notin A$ we write $E(A,w):=\sum_{a\in A}d(a,w)^{-\gamma}$.  A subset $W\subseteq S$ is \emph{forbidden} (for
$\cA$) if there exists $w\in W$ such that $E(W-\{w\},w)\ge\beta$; a forbidden
set is a \emph{minimal forbidden set} if it does not properly contain a
forbidden set.  The \emph{hypergraph generated by} $\cA$ is the hypergraph
$H=(S,\cE)$ whose hyperedge set $\cE$ is the collection of all minimal
forbidden sets \cite[Definition~1]{Ganesan:TMC:2025}.  In particular, a sum
equal to $\beta$ is forbidden, and no hyperedge properly contains another.  A hypergraph is
\emph{realizable} if it is generated by some wireless network.  An
\emph{independent set} (or \emph{feasible set}) of a hypergraph $(S,\cE)$ is
a subset of $S$ that contains no hyperedge.

The constraint here is an interference budget at each active
site. One may regard a site as a reference point for an
active cell with a prescribed budget for interference from
other cells. The model includes neither separate intended
receivers nor a desired link gain. In
\cite[Section~2.2]{Avin:Emek:etal:JACM:2012}, $\beta$ is
a lower bound on a signal-to-interference-plus-noise ratio.
Here the interference must be strictly below $\beta$
\cite{Ganesan:ICDCN:23,Ganesan:TMC:2025}. All sets are
finite and the points are distinct, so the model is defined
also for $0<\gamma\le2$. It makes no assertion about an
infinite field of transmitters.

The following elementary facts are used repeatedly (they are implicit in
\cite{Ganesan:TMC:2025}); we isolate them for reference.

\Needspace{4\baselineskip}
\begin{Lemma}\label{lem:monotone}
Let $\cA=\langle S,\gamma,\beta\rangle$ be a wireless network and let $H$ be
the hypergraph generated by $\cA$.
\begin{itemize}
\item[(a)] If $W'\subseteq W\subseteq S$ and $W'$ is forbidden, then $W$ is
forbidden.
\item[(b)] Every forbidden set contains a minimal forbidden set.  Moreover,
every forbidden set has at least two elements.
\item[(c)] A subset $W\subseteq S$ is an independent set of $H$ if and only
if $W$ is not forbidden, which holds if and only if
$E(W-\{w\},w)<\beta$ for every $w\in W$.
\item[(d)] If $\beta=1$, then for distinct $s,w\in S$ the pair $\{s,w\}$ is
forbidden if and only if $d(s,w)\le 1$, and in that case it is a hyperedge
of $H$.
\end{itemize}
\end{Lemma}

\Needspace{4\baselineskip}

\begin{proof}
(a) Adding stations can only increase the energy at a
receiver witnessing forbiddenness.
(b) Choose a forbidden subset of least cardinality.
It is minimal and has size at least two since empty sets
and singletons are feasible.
(c) By (a) and (b), being forbidden is equivalent to
containing a hyperedge. Negating the receiver test gives
the strict inequalities.
(d) At threshold one a pair is forbidden precisely when
$d(s,w)^{-\gamma}\ge1$, or $d(s,w)\le1$. By (b) it is
then minimal.
\end{proof}

	\Needspace{4\baselineskip}
	\begin{Lemma}\label{lem:restrict}
Let $H$ be generated by $\langle S,\gamma,\beta\rangle$.
For every nonempty $T\subseteq S$, the network
$\langle T,\gamma,\beta\rangle$ generates $H[T]$.
	\end{Lemma}

\Needspace{3\baselineskip}

\begin{proof}
For $W\subseteq T$, the energies in $W$ and in each
proper subset of $W$ are unchanged. Thus forbiddenness
and minimality of $W$ agree in the two networks.
\end{proof}

For $k\ge1$ the star $K_{1,k}$ has a center (or hub) $s_0$ and $k$ leaves
(or clients) $L=\{s_1,\ldots,s_k\}$. Its only hyperedges are
$\{s_0,s\}$ for $s\in L$. Realizability at $\gamma$ means that
some placement of these distinct stations and some $\beta>0$
generate this hypergraph up to isomorphism
\cite{Ganesan:TMC:2025}.

\noindent\textbf{Star test.}
Call $R=\beta^{-1/\gamma}$ the \emph{forbidden radius}.
Two stations conflict as a pair exactly when their
distance is at most $R$. A placement on $\{s_0\}\cup L$
generates this star if and only if
\[
 0<d(s_0,s)\le R,\qquad E(L-\{s\},s)<\beta\quad(s\in L).
\]
To check the edge list, separate sets containing the hub from
sets of leaves alone. The first condition gives exactly the required hub pairs,
since $d(s_0,s)^{-\gamma}\ge\beta$ iff $d(s_0,s)\le R$ and
singletons are feasible. The second says that $L$ is independent
by Lemma~\ref{lem:monotone}(c). Both are necessary. They suffice
because any larger set containing the hub already contains a
forbidden pair. By Lemma~\ref{lem:restrict} this test also applies
to the restriction of a larger network.

\Needspace{4\baselineskip}
\begin{Definition}[{\cite[Definition~26]{Ganesan:TMC:2025}}]\label{def:r}
The function $r\colon(0,\infty)\to\mathbb{Z}_{>0}$ is defined by letting
$r(\gamma)$ be the largest integer $k$ such that the hypergraph $K_{1,k}$ is
generated by some wireless network with path loss exponent $\gamma$.
\end{Definition}

\Needspace{4\baselineskip}
\begin{Remark}\label{rem:r:welldef}
The quantity $r(\gamma)$ is well defined and satisfies
$2\le r(\gamma)\le 5$ for every $\gamma>0$:\ the hypergraph $K_{1,2}$ is
realizable for every $\gamma>0$ \cite[Lemma~23]{Ganesan:TMC:2025}, and
$K_{1,6}$ is not realizable for any $\gamma>0$
\cite[Proposition~25]{Ganesan:TMC:2025}.  Hence $K_{1,k}$ is not realizable
for any $k\ge 6$:\ if a wireless network generated $K_{1,k}$, then by
Lemma~\ref{lem:restrict} the sub-network consisting of the center and any six
of the leaves would generate $K_{1,6}$.  (The upper
bound $r(\gamma)\le 5$
is also re-derived, independently, by
Proposition~\ref{prop:necessity} below; see Remark~\ref{rem:minmax}.)
\end{Remark}

\Needspace{7\baselineskip}
\subsection{Maximal scheduling and the interference degree}\label{subsec:sigma}

Let $H=(V,\cE)$ be a finite hypergraph with $V\ne\varnothing$
and every edge of size at least two. Write $\mathcal I(H)$
for its independent sets, including $\varnothing$, and
$\mathbf1_I$ for the incidence vector of $I$ on $V$.
A \emph{fractional schedule} for demands $\tau(i)\ge0$
assigns a duration $t_I\ge0$ to each $I\in\mathcal I(H)$
so that $\sum_{I\ni i}t_I\ge\tau(i)$ for every $i$.
The weighted fractional chromatic number is
\[
 \chi_f(H,\tau)=\min\left\{\sum_I t_I:
   \sum_{I\ni i}t_I\ge\tau(i)\ (i\in V),\ t_I\ge0\right\}.
\]
Singletons give a schedule of length $\sum_i\tau(i)$.
Restricting to schedules of at most this length leaves a
nonempty compact feasible set, so the minimum exists.

\Needspace{4\baselineskip}
\begin{Definition}[\cite{Ganesan:TIT:2021}]\label{def:degree}
For $i\in V$ let $N(i)$ consist of those $j\ne i$ sharing
an edge with $i$. Define $D=[\Delta_{ij}]$ by
\[
 \Delta_{ij}=
 \begin{cases}
  1/(h_{ij}-1),&j\in N(i),\\
  0,&j\notin N(i),
 \end{cases}
\]
where $h_{ij}$ is the size of a smallest edge containing
$i,j$ when they are neighbors. In particular $\Delta_{ii}=0$.
Put
\begin{align*}
 \Delta'_i&=\max_{\substack{J\subseteq N(i)\\J\in\mathcal I(H)}}
              \sum_{j\in J}\Delta_{ij},\\
 \Delta''_i&=\max_{\substack{J\subseteq N(i)\\J\cup\{i\}\in\mathcal I(H)}}
              \left(1+\sum_{j\in J}\Delta_{ij}\right).
\end{align*}
Both allow $J=\varnothing$. The \emph{interference degree}
is $\sigma(H)=\max\{\Delta',\Delta''\}$, where
$\Delta'=\max_i\Delta'_i$ and $\Delta''=\max_i\Delta''_i$.
\end{Definition}

A unit of service contributes at most $\Delta'_i$ to row $i$
if $i$ is absent and at most $\Delta''_i$ if $i$ is present.
The weighted row bound is
\begin{equation}\label{eq:B}
 B(H,\tau)=\max_{i\in V}\left(\tau(i)+
       \sum_{j\in N(i)}\Delta_{ij}\tau(j)\right).
\end{equation}
The unit-frame test of \cite[Corollary~4]{Ganesan:TIT:2021}
gives $\chi_f(H,\tau)\le B(H,\tau)$ by applying it to
$\tau/B(H,\tau)$ for $\tau\ne0$. The zero case is immediate.
Define
\[
 \eta(H)=\sup_{\tau\ge0,\ \tau\ne0}
           \frac{B(H,\tau)}{\chi_f(H,\tau)}.
\]

An independent set $I$ \emph{blocks} $i$ if $i\notin I$
and $I\cup\{i\}$ contains an edge. More generally,
\cite[Theorem~3]{Ganesan:TIT:2021} allows any symmetric
matrix $W$ with entries in $[0,1]$, zero on the diagonal
and at nonneighbors, satisfying
\[
 \sum_{j\in E-\{i\}}W_{ij}\ge1
 \qquad(E\in\cE,\ i\in E).
\]
Thus a set blocking $i$ has weight at least one in its row.
The matrix $D$ satisfies this condition since each of the
$|E|-1$ other members has weight at least $1/(|E|-1)$.

By positive homogeneity, $\eta(H)$ equals the supremum
of $B(H,\tau)$ over $\chi_f(H,\tau)\le1$. This is the
quantity denoted by $\beta(H)$ in
\cite[Theorem~8]{Ganesan:TIT:2021}, which proves
\begin{equation}\label{eq:eta}
 \eta(H)=\sigma(H).
\end{equation}
Remark~\ref{rem:schedule} recalls the argument and gives
an attaining demand for each $H$.

\noindent\textbf{Distributed admission test.}
Each station evaluates its row in~\eqref{eq:B} and compares
it with the frame length $t$. If every row passes, the batch
fits. Given the neighbor list, weights and demands, station
$i$ uses $O(1+|N(i)|)$ arithmetic operations. This cost
excludes finding the weights, collecting the demands and
combining the decisions. Neighbors may be arbitrarily far
apart (Section~\ref{sec:conclusion}).

\noindent\textbf{Maximal scheduling for a fixed batch.}
All demands are available at time zero. At time $u$ a
measurable schedule $\mathcal M$ serves an independent
set $A(u)$ of unfinished stations at unit rate. Station
$i$ is unfinished at time $u$ if
$\int_0^u\mathbf1_{\{i\in A(v)\}}\,dv<\tau(i)$.
Preemption is allowed. Write
$T=T_{\mathcal M}(H,\tau)$ for the first time all demands
have been met, with $T=+\infty$ if this never occurs.
The schedule is \emph{maximal} if $A(u)$ is
inclusion-maximal among the unfinished stations almost
everywhere before $T$.

For $T<\infty$, let $t_I$ be the time spent in state $I$ on $[0,T)$.
Conversely, concatenate intervals of lengths $t_I$ from a
fractional schedule and drop each station as it finishes.
Subsets remain feasible. Thus $\chi_f$ is the minimum
completion time, and an optimum can serve each demand exactly.

For $|V|\ge2$ let $\mathcal M$ range over maximal schedules
and define
\[
 \rho_{\rm max}(H)=
 \sup_{\tau\ge0,\ \tau\ne0}\ \sup_{\mathcal M}
 \frac{T_{\mathcal M}(H,\tau)}{\chi_f(H,\tau)} .
\]
The performance factor $\eta(H)$ in
\cite[Section~II.D, Theorem~4]{Ganesan:TMC:2025} uses
$B(H,\tau)$ in the numerator, as does the factor in
\cite[Theorem~8]{Ganesan:TIT:2021}. Both compare the frame
length required by the row test with the optimum. The numerator for
$\rho_{\rm max}(H)$ is elapsed service time.
Theorem~\ref{thm:batch-duration} gives
$\rho_{\rm max}(H)\le\eta(H)=\sigma(H)$.
On a $k$-leaf star the two factors are
$\eta=k$ and $\rho_{\rm max}=1$
(Section~\ref{subsec:stars}).

\noindent\textbf{Work per greedy scan.}
Given the priority order and incidence lists, initialize
one counter per edge to its size. Reject a candidate if
an incident counter equals one. Otherwise accept it and
decrement every incident counter. A serial scan takes
$O(|V|+\sum_{E\in\cE}|E|)$ operations. Each nonempty
service interval finishes at least one station, so at
most $|V|$ such scans are needed.

Given the pair powers instead, a centralized scan can
maintain the interference sums at the accepted stations.
For each candidate, test its own sum and the updated sum
at every accepted station against $\beta$. Commit the
updates only on acceptance. This costs $O(N^2)$ arithmetic
operations and comparisons per scan for $N=|V|$ stations.
Neither count includes communication. The second procedure
does not compute the weights in~\eqref{eq:B}.

\noindent\textbf{Size of the edge list.}
Fix $\gamma>0$, $\beta=1$ and $m\ge2$. Place $m$ equally
spaced stations on a circle of radius $\rho$ about $h$.
Put $k=\lfloor m/2\rfloor$ and choose $z$ at distance
$R_z$ from $h$ with
\[
 R_z^{-\gamma}=1-(k-1/2)\rho^{-\gamma}.
\]
As $\rho\to\infty$, $R_z\to1$ and all loads at ring
receivers tend to zero. A ring station contributes
$\rho^{-\gamma}$ at $h$ and at most
$(\rho-R_z)^{-\gamma}=(1+o(1))\rho^{-\gamma}$ at $z$.
Thus for large $\rho$ every set missing $h$ or $z$ is
feasible. With both present, at most $k-1$ ring stations
fit since $(k-1)(1+o(1))<k-1/2$, whereas any $k$ overload
$h$. There are exactly $\binom{m}{k}\ge2^m/(m+1)$ minimal
forbidden sets.

The condition $j\ne i$ in Definition~\ref{def:degree},
implicit in the neighborhood formula of \cite{Ganesan:TMC:2025},
prevents counting the demand of $i$ twice. When all hyperedges
	are pairs, neighbors have weight $1$ and only $J=\varnothing$ is allowed in the
	maximum defining $\Delta''_i$.  Hence if $H$ is a graph with at least one edge,
	then $\sigma(H)$ is the maximum number of pairwise nonadjacent neighbors of a
	vertex.  In particular,
	\begin{equation}\label{eq:sigma:star}
		\sigma(K_{1,k})=k\qquad(k\ge 1).
		\end{equation}

For $H=(V,\cE)$ with $V\ne\varnothing$, let $s(H)$ be the largest
integer $k\ge1$ such that $H[T]\cong K_{1,k}$ for some
$T\subseteq V$. Set $s(H)=0$ if there is no such $k$.
For a graph with an edge, $s(H)=\sigma(H)$.  By Lemma~\ref{lem:restrict}, every
hypergraph realized at $\gamma$ has $s(H)\le r(\gamma)$.

Place three stations at the vertices of an equilateral
triangle of side $1<d\le2^{1/\gamma}$ at threshold one.
Every pair is feasible, but with all three active each
receives $2d^{-\gamma}\ge1$. The sole edge is the triple.
At each vertex $i$ both neighbors have weight $1/2$.
Both contribute when $i$ is absent, but only one can run
with $i$. Thus $\Delta'_i=1$ and
$\Delta''_i=3/2$. The parameter in
\cite[eq.~(6)]{Li:Negi:2012} uses $\max\{1,\Delta'_i\}$
at $i$ and equals one here. Definition~\ref{def:degree}
gives $\sigma(H)=3/2$, while $s(H)=0$ because no pair
is an edge.

\Needspace{7\baselineskip}
\subsection{Uniform circular configurations and the function
	\texorpdfstring{$u(\gamma)$}{u(gamma)}}\label{subsec:u}

	For an integer $k\ge 1$, let
	$\cU_k=\{s_1,\ldots,s_k\}$ denote the set of $k$ stations placed uniformly on
	the unit circle centered at the origin, where in polar coordinates
	$s_i=\bigl(1,(i-1)\tfrac{2\pi}{k}\bigr)$ for $i\in[k]$.

Two points on the unit circle at angular separation
$\theta\in(0,2\pi)$ are at distance
$\sqrt{2-2\cos\theta}=2\sin(\theta/2)$.
In $\cU_k$ the distance from $s_1$ to $s_{1+m}$ is
$2\sin(m\pi/k)$ for $m\in[k-1]$. Summing the contributions at
$s_1$ gives the function
	\begin{equation}\label{eq:Fk}
F_k(\gamma)\;:=\;\sum_{m=1}^{k-1}\Bigl(2\sin\frac{m\pi}{k}\Bigr)^{-\gamma}
\qquad(k\ge 1,\ \gamma>0),
\end{equation}
so that $F_1(\gamma)=0$, $F_2(\gamma)=2^{-\gamma}$,
$F_3(\gamma)=2\cdot 3^{-\gamma/2}$, and
\begin{equation}\label{eq:F4F5}
F_4(\gamma)=2^{\,1-\gamma/2}+2^{-\gamma},
\qquad
F_5(\gamma)=2\Bigl(\tfrac{5-\sqrt5}{2}\Bigr)^{-\gamma/2}
+2\Bigl(\tfrac{5+\sqrt5}{2}\Bigr)^{-\gamma/2}.
\end{equation}

	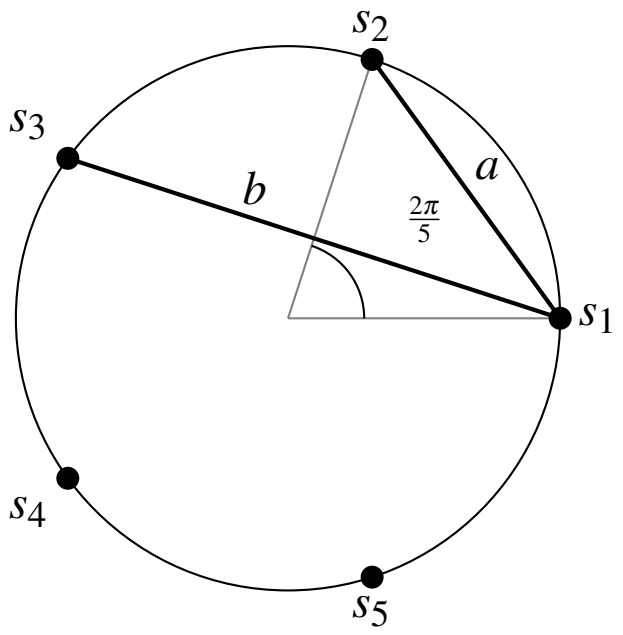
\begin{figure}[t]
		\centering
		\begin{tikzpicture}[scale=1.8,font=\small]
			\coordinate (O) at (0,0);
			\foreach \i in {1,...,5} \coordinate (s\i) at ({72*(\i-1)}:1);
			\draw (O) circle (1);
			\draw[gray] (O) -- (s1); \draw[gray] (O) -- (s2);
			\draw (0.28,0) arc (0:72:0.28);
			\node at (36:0.62) {\scriptsize $\frac{2\pi}{5}$};
			\draw[thick] (s1) -- (s2) node[midway,above right=-2pt] {$a$};
			\draw[thick] (s1) -- (s3) node[pos=0.62,above=-1pt] {$b$};
			\foreach \i/\pos in {1/right,2/above,3/above left,4/below left,5/below}
			\fill (s\i) circle (1.2pt) node[\pos] {$s_\i$};
		\end{tikzpicture}
		\caption{The configuration $\cU_5$.  Consecutive stations are $2\pi/5$ apart
			in angle.  From $s_1$, the two adjacent points in cyclic order, $s_2$ and $s_5$, are at distance
			$a=2\sin\frac{\pi}{5}$ and the two other stations $s_3$ and $s_4$ at distance
			$b=2\sin\frac{2\pi}{5}$, so that $F_5(\gamma)=2a^{-\gamma}+2b^{-\gamma}$,
			which is the formula in \eqref{eq:F4F5}.}
		\label{fig:U5}
	\end{figure}

\Needspace{4\baselineskip}
\begin{Lemma}\label{lem:Uk:feasible:iff}
Let $k\ge 1$ and $\gamma>0$, and let $H$ be the hypergraph generated by the
wireless network $\langle\cU_k,\gamma,1\rangle$.  Then
\[
E(\cU_k-\{s_i\},\,s_i)=F_k(\gamma)\quad\text{for every }i\in[k],
\]
and consequently $\cU_k$ is an independent set of $H$ if and only if
$F_k(\gamma)<1$.  Moreover, the formulas in \eqref{eq:F4F5} hold.
\end{Lemma}

\begin{proof}
The calculation preceding~\eqref{eq:Fk} gives the energy
at $s_1$. Rotation through $2\pi/k$ gives the same value
at every vertex, so Lemma~\ref{lem:monotone}(c) gives the
feasibility criterion. The square has distances
$\sqrt2,\sqrt2,2$ from a vertex. In the pentagon
(Figure~\ref{fig:U5}) each squared distance
\[
 2-2\cos(2\pi/5)=(5-\sqrt5)/2,\qquad
 2-2\cos(4\pi/5)=(5+\sqrt5)/2
\]
occurs twice, using $\cos(\pi/5)=(1+\sqrt5)/4$ and
$\cos(2\pi/5)=(\sqrt5-1)/4$. This proves~\eqref{eq:F4F5}
(cf.\ \cite[Lemma~30]{Ganesan:TMC:2025}).
\end{proof}

At radius $a>0$ each vertex receives $a^{-\gamma}F_k(\gamma)$
by Lemma~\ref{lem:Uk:feasible:iff}. Thus feasibility means
$F_k(\gamma)<\beta a^\gamma$. At fixed unit radius any
finite polygon would pass for sufficiently large $\beta$.
For the equality question in \cite[Section~X]{Ganesan:TMC:2025}
we use the normalized test there, with $\beta=a=1$, or
equivalently $a=\beta^{-1/\gamma}$ at threshold $\beta$.
In unit coordinates the test is
\begin{equation}\label{eq:feas:crit}
 E(\cU_k-\{s_1\},s_1)=F_k(\gamma)<1.
\end{equation}

\Needspace{4\baselineskip}
\begin{Definition}[{\cite[Section~X]{Ganesan:TMC:2025}}]\label{def:u}
For $\gamma>0$, let $u(\gamma)$ be the largest integer $k\ge1$
satisfying~\eqref{eq:feas:crit}.
\end{Definition}

\Needspace{4\baselineskip}
\begin{Remark}\label{rem:u:welldef}
For every $\gamma>0$, $2\le u(\gamma)\le5$.
Indeed, $F_2(\gamma)=2^{-\gamma}<1$. For $k\ge6$ the first
chord has length $2\sin(\pi/k)\le1$. Its contribution is at
least one and the remaining terms are positive, so $F_k(\gamma)>1$.
\end{Remark}

\Needspace{7\baselineskip}
\subsection{Threshold normalization and radial projection}

We recall threshold normalization and radial projection
from \cite{Ganesan:TMC:2025}. For projection we also
include the endpoint $d(a,b)=1$.

\Needspace{4\baselineskip}
\begin{Lemma}[{normalization of the threshold; \cite[Lemmas~11
and~14]{Ganesan:TMC:2025}}]\label{lem:beta:one}
If a hypergraph $H$ is generated by a wireless network
$\langle S,\gamma,\beta\rangle$, then $H$ is generated by a wireless network
$\langle S',\gamma,1\rangle$ with the same path loss exponent $\gamma$ and
reception threshold $1$.
\end{Lemma}

\begin{proof}
The bijection $s\mapsto s'=\beta^{1/\gamma}s$ onto the
scaled set multiplies every distance by $\beta^{1/\gamma}$.
Thus for every $w\in W\subseteq S$ and corresponding $W',w'$,
\[
 E(W'-\{w'\},w')=\beta^{-1}E(W-\{w\},w).
\]
The tests at thresholds $1$ and $\beta$ agree, preserving
all forbidden sets and hence their minimal members.
\end{proof}

\Needspace{4\baselineskip}
\begin{Lemma}[{radial projection; cf.\ \cite[Lemma~13]{Ganesan:TMC:2025},
		stated there for $d(a,b)>1$}]
\label{lem:projection}
Let $a$ and $b$ be points of the closed unit disk centered at the origin,
both different from the origin, such that $d(a,b)\ge 1$.  Let
$a':=a/\lVert a\rVert$ and $b':=b/\lVert b\rVert$ be the radial projections
of $a$ and $b$ onto the unit circle.  Then $d(a',b')\ge d(a,b)$.
\end{Lemma}

\begin{proof}
Dilate both points by $1/\max\{\|a\|,\|b\|\}\ge1$.
Their distance cannot decrease and their projections do
not change. The new radii are $1$ and $t\in(0,1]$ in some
order. With $\theta$ the angle between the rays, the new
distance $D$ satisfies
\[
 D^2=1+t^2-2t\cos\theta\ge1,
 \qquad 2\cos\theta\le t .
\]
Consequently
\[
 d(a',b')^2-D^2=(1-t)(1+t-2\cos\theta)\ge0.
\]
Since $D\ge d(a,b)$ this proves the assertion.
\end{proof}

\Needspace{7\baselineskip}
\section{Which stars are realizable?}\label{sec:stars}

Set the threshold to one and translate the hub to the
origin. The leaves lie in the closed unit disk and their
pairwise distances exceed one. By Lemma~\ref{lem:projection}
radial projection cannot increase any leaf's interference.
Equal spacing can increase the interference at an individual
leaf. We therefore minimize the average on the circle.
At equal spacing every leaf receives that average.

\Needspace{7\baselineskip}
\subsection{Minimum Riesz energy on a circle}\label{sec:key}

Fix $\gamma>0$ and let $W=\{x_1,\ldots,x_k\}$ consist of $k$
distinct stations. By~\eqref{eq:energy:def}, the potential at $x_i$ is
\[
 P_i(x_1,\ldots,x_k):=E(W-\{x_i\},x_i)
 =\sum_{j\ne i}d(x_i,x_j)^{-\gamma}.
\]
At threshold one, independence is equivalent to $\max_i P_i<1$
by Lemma~\ref{lem:monotone}(c). The total $\sum_iP_i$ is the
ordered Riesz $\gamma$-energy, counting each pair twice
(Remark~\ref{rem:classical}).

We use the following standard facts
\cite[Chapter~III]{Hardy:Littlewood:Polya:1934}.
\begin{Lemma}[second-derivative test]\label{lem:second:derivative}
If $f''>0$ on an open interval then $f$ is strictly convex there.
\end{Lemma}
\begin{Theorem}[Jensen's inequality]\label{thm:jensen}
For a convex function $f$ on an interval and $k\ge1$
points $x_i$ in it,
\[
 f\Bigl(k^{-1}\sum_i x_i\Bigr)\le k^{-1}\sum_i f(x_i).
\]
For strictly convex $f$, equality holds exactly when
all the $x_i$ coincide.
\end{Theorem}
A convex function lies below its chords and above every
tangent at a differentiable interior point. These inequalities
reverse for concave functions. At an endpoint with a finite
one-sided limit, use the limit as the function value.
The chord inequality extends by continuity. For a tangent,
keep the point of tangency fixed and let the point of
evaluation approach the endpoint.

By the chord formula in Section~\ref{subsec:u}, the pair energy
on the unit circle is the following function of the angle.
	\begin{equation}\label{eq:fgamma:def}
		f_\gamma(\delta):=\Bigl(2\sin\frac{\delta}{2}\Bigr)^{-\gamma},
		\qquad \delta\in(0,2\pi).
	\end{equation}
	The endpoints $\delta=0,2\pi$ are excluded because they correspond to
	coincident points.  In this notation $1/d(x_i,x_j)^{\gamma}=f_\gamma(\delta)$
	whenever $x_i,x_j$ lie on the unit circle at angular separation $\delta$,
	and \eqref{eq:Fk} reads $F_k(\gamma)=\sum_{m=1}^{k-1}f_\gamma(2\pi m/k)$.

\Needspace{4\baselineskip}
\begin{Lemma}\label{lem:convex}
	For every $\gamma>0$, the function $f_\gamma$ of \eqref{eq:fgamma:def} is
	strictly convex on $(0,2\pi)$.  In fact, for all $\delta\in(0,2\pi)$,
\begin{equation}\label{eq:fpp}
f_\gamma''(\delta)
=\frac{\gamma}{4}\cdot 2^{-\gamma}
\Bigl(\sin\frac{\delta}{2}\Bigr)^{-\gamma-2}
\Bigl(1+\gamma\cos^2\frac{\delta}{2}\Bigr)\;>\;0 .
\end{equation}
\end{Lemma}

\begin{proof}
Writing $s=\sin(\delta/2)$ and $c=\cos(\delta/2)$,
differentiate $f_\gamma=2^{-\gamma}s^{-\gamma}$ to get
\[
 f_\gamma'(\delta)=-\frac{\gamma c}{2s}f_\gamma(\delta).
\]
Differentiate again using $(c/s)'=-1/(2s^2)$ and replace
$f_\gamma'$ by the displayed expression.
Substitution gives~\eqref{eq:fpp}. Its positivity and
Lemma~\ref{lem:second:derivative} give strict convexity.
\end{proof}

We include the cyclic proof of the classical circle
inequality (Remark~\ref{rem:classical}) because we use
the same gap identity in Section~\ref{sec:pair-sum}.
Section~\ref{sec:main} transfers the estimate to the disk
with the cutoff explained in Remark~\ref{rem:minmax}.

\Needspace{4\baselineskip}
\begin{Lemma}[equally spaced points minimize the potential energy on the
circle]\label{lem:energy}
Let $\gamma>0$ and $k\ge 2$, and let $x_1,\ldots,x_k$ be pairwise distinct
points on the unit circle centered at the origin.  Then
\begin{equation}\label{eq:energy}
\sum_{i=1}^{k}P_i(x_1,\ldots,x_k)
\;=\;\sum_{\substack{(i,j)\in[k] \times [k]\\ i\ne j}}\frac{1}{d(x_i,x_j)^{\gamma}}
\;\ge\; k\,F_k(\gamma),
\end{equation}
with equality if and only if the $k$ points are equally spaced on the circle,
i.e., $\{x_1,\ldots,x_k\}$ is the image of $\cU_k$ under a rotation about the
origin.  In particular,
\begin{equation}\label{eq:maxpot}
\max_{i\in[k]}\;P_i(x_1,\ldots,x_k)\;\ge\;F_k(\gamma).
\end{equation}
\end{Lemma}

\begin{proof}
Order the points by increasing angle. Write $g_i>0$ for
the gap to the next point, with cyclic indices, so
$\sum_i g_i=2\pi$. For $1\le m<k$ the directed angle
to the $m$th successor satisfies
\begin{equation}\label{eq:delta:range}
 0<\delta_i^{(m)}:=\sum_{t=0}^{m-1}g_{i+t}<2\pi,
\end{equation}
since at least one gap is omitted. Each gap occurs for
exactly $m$ starting positions, giving
\begin{equation}\label{eq:delta:sum}
 \sum_{i=1}^k\delta_i^{(m)}=2\pi m.
\end{equation}
Every ordered pair of distinct points has a unique start
and step $m$. The chord formula gives
\begin{equation}\label{eq:decompose}
 \sum_i P_i=\sum_{m=1}^{k-1}\sum_{i=1}^k
 f_\gamma(\delta_i^{(m)}).
\end{equation}
By Lemma~\ref{lem:convex} and Theorem~\ref{thm:jensen},
\begin{equation}\label{eq:jensen}
 \frac1k\sum_i f_\gamma(\delta_i^{(m)})
 \ge f_\gamma(2\pi m/k).
\end{equation}
Summing over $m$ gives~\eqref{eq:energy} by~\eqref{eq:Fk}.
Equality requires equality at every step. At $m=1$ strict
convexity forces all gaps to equal $2\pi/k$. Conversely,
equal gaps give equality for every $m$.
Finally $\max_i P_i\ge k^{-1}\sum_i P_i$ gives~\eqref{eq:maxpot}.
\end{proof}

\Needspace{4\baselineskip}
\begin{Remark}\label{rem:classical}
Lemma~\ref{lem:energy} is classical. Fejes T\'oth maximizes
the sum of distances in \cite[Theorem~1]{FejesToth:1956}
and treats the minimum sum of reciprocal distances in the
unnumbered discussion on p.~398. Doubling the latter sum
gives~\eqref{eq:energy} and its equality case for $\gamma=1$.
Alexander and Stolarsky
\cite[Corollary~2.1]{Alexander:Stolarsky:1974}
state the general result with uniqueness, omitting the proof.
Take $a=c=0$ and $b=-\gamma$ in their notation.
Using half the chord length multiplies each inverse power
by $2^\gamma$ and leaves the minimizers unchanged.

For squared distance $t>0$, $g(t)=t^{-\gamma/2}$ satisfies
$(-1)^n g^{(n)}(t)>0$ for all integers $n\ge0$.
Thus the bound also follows from universal optimality of the
regular polygon \cite[Table~1 and Theorem~1.2]{Cohn:Kumar:2007}.
See also \cite[p.~621]{Brauchart:Hardin:Saff:2009}.
\end{Remark}

\Needspace{7\baselineskip}
\subsection{From the circle to the disk}\label{sec:main}

\Needspace{4\baselineskip}
\begin{Lemma}[{\cite[proof of Lemma~34]{Ganesan:TMC:2025}}]
\label{lem:construction}
For $\gamma>0$ and $k\ge1$ with $F_k(\gamma)<1$, the network
$\langle\cU_k\cup\{0\},\gamma,1\rangle$ realizes $K_{1,k}$
with hub at the origin.
\end{Lemma}
\begin{proof}
Each leaf is at distance one from the hub. The leaves
are feasible together by Lemma~\ref{lem:Uk:feasible:iff}.
Apply the star test of Section~\ref{sec:star-test}.
\end{proof}

\Needspace{4\baselineskip}
\begin{Proposition}[necessity]\label{prop:necessity}
Let $\gamma>0$ and $k\ge2$. If $K_{1,k}$ is realizable at
exponent $\gamma$, then $F_k(\gamma)<1$. Equivalently,
$\cU_k$ is feasible at exponent $\gamma$ and threshold one.
\end{Proposition}

\begin{proof}
Normalize by Lemma~\ref{lem:beta:one} and center the hub
at the origin. The star test puts the independent leaves
$s_i$ in the punctured closed unit disk. Their mutual
distances exceed one by Lemma~\ref{lem:monotone}(d).
Write $s'_i=s_i/\|s_i\|$. By Lemma~\ref{lem:projection}
the $s'_i$ are distinct, and termwise comparison gives
\[
 P'_i:=P_i(s'_1,\ldots,s'_k)\le P_i(s_1,\ldots,s_k)=:P_i .
\]
Applying Lemma~\ref{lem:energy} on the circle gives
\[
 kF_k(\gamma)\le\sum_i P'_i\le\sum_i P_i<k .
\]
\end{proof}

\begin{proof}[Proof of Theorem~\ref{thm:main:intro}]
Lemma~\ref{lem:construction} gives the stated realization
when $F_k(\gamma)<1$. For $k\ge2$ the converse is
Proposition~\ref{prop:necessity}. For $k=1$ it follows
from $F_1(\gamma)=0$. Thus the sets of admissible sizes in
Definitions~\ref{def:r} and~\ref{def:u} coincide, proving
$r(\gamma)=u(\gamma)$.
\end{proof}

\Needspace{4\baselineskip}
\begin{Remark}[a geometric min--max formulation]\label{rem:minmax}
For $k\ge2$ distinct points $y_1,\ldots,y_k$ in a closed disk
of radius one and any $\gamma>0$,
\begin{equation}\label{eq:minmax}
 \max_i P_i(y_1,\ldots,y_k)\ge\min\{1,F_k(\gamma)\}.
\end{equation}
We split according to whether projection is needed.
A pair at distance at most one gives a potential at least one.
Otherwise no point is the center, and the projection and
averaging argument of Proposition~\ref{prop:necessity} gives
$\max_i P_i\ge k^{-1}\sum_iP_i\ge F_k(\gamma)$.
If $F_k(\gamma)\le1$, the regular placement uniquely
minimizes $\max_i P_i$ up to rotation about the disk
center and relabeling. Indeed a pair at distance at most
one gives a potential strictly above one for $k\ge3$,
and for $k=2$ we have $F_2(\gamma)<1$. Thus a minimizer
admits projection. If a point is interior, its distance
to any other point strictly increases in the proof of
Lemma~\ref{lem:projection}, either in the dilation or
because $1-t>0$ and $1+t-2\cos\theta\ge1$. This makes
the total energy strictly decrease, contradicting equality
in the average bound. All points therefore lie on the
circle, where Lemma~\ref{lem:energy} forces equal spacing.
For $k\ge6$, Remark~\ref{rem:u:welldef} gives $F_k(\gamma)>1$,
ruling out independent leaves. This recovers $r(\gamma)\le5$
\cite[Proposition~25]{Ganesan:TMC:2025} without a sector argument.

The minimum in~\eqref{eq:minmax} cannot in general be
replaced by $F_k(\gamma)$. Take the center and the six
vertices of a regular hexagon on the unit circle.
Every pair distance is at least one. The largest
potential is six, attained at the center. Yet the two
shortest chords from a vertex of a regular heptagon
have length $2\sin(\pi/7)<2\pi/7<9/10$, so
\[
 F_7(12)>2(10/9)^{12}>6 .
\]
\end{Remark}

\Needspace{7\baselineskip}
\subsection{The three thresholds and the largest star}\label{sec:corollary}

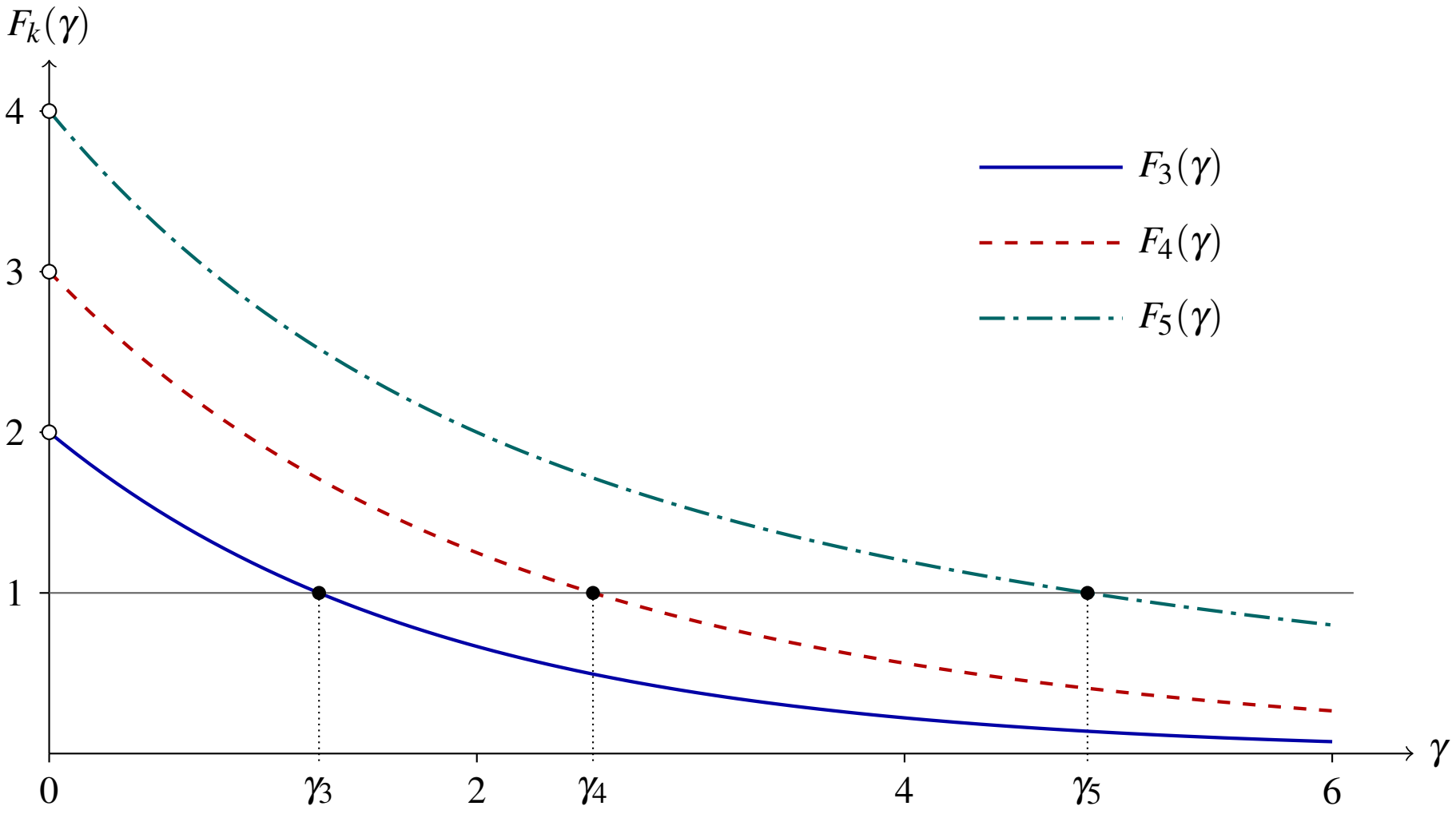
\begin{figure}[t]
		\centering
		\begin{tikzpicture}[x=1.77cm,y=1.33cm,font=\small,
			domain=0:6,samples=96,
			tri/.style={blue!65!black,thick},
			sqr/.style={red!70!black,thick,dashed},
			pent/.style={teal!80!black,thick,dash pattern=on 6pt off 2pt on 1.2pt off 2pt}]
			\draw[->] (0,0)--(6.38,0) node[right] {$\gamma$};
			\draw[->] (0,0)--(0,4.32) node[above] {$F_k(\gamma)$};
			\foreach \y in {1,2,3,4}
			\draw (0,\y)--(-.045,\y) node[left] {$\y$};
			\foreach \x in {0,2,4,6}
			\draw (\x,0)--(\x,-.055) node[below] {$\x$};
			\draw[black!60] (0,1)--(6.1,1);
			\foreach \x/\k in {1.26186/3,2.54311/4,4.85562/5}{
				\draw[densely dotted] (\x,1)--(\x,-.055)
				node[below] {$\gamma_{\k}$};}
			\draw[tri] plot (\x,{2*exp(-\x*ln(3)/2)});
			\draw[sqr] plot (\x,{2*exp(-\x*ln(2)/2)+exp(-\x*ln(2))});
			\draw[pent] plot (\x,{2*exp(-\x*ln((5-sqrt(5))/2)/2)
				+2*exp(-\x*ln((5+sqrt(5))/2)/2)});
			\foreach \y/\k/\styleid in {3.65/3/tri,3.18/4/sqr,2.71/5/pent}
			\draw[\styleid] (4.35,\y)--(5.02,\y)
			node[right,text=black] {$F_{\k}(\gamma)$};
			\foreach \x in {1.26186,2.54311,4.85562} \fill (\x,1) circle (1.65pt);
			\foreach \y in {2,3,4} \draw[fill=white] (0,\y) circle (1.65pt);
		\end{tikzpicture}
		\caption{The functions $F_3$, $F_4$, $F_5$ of \eqref{eq:Fk} and
			\eqref{eq:F4F5}, and the thresholds $\gamma_3<\gamma_4<\gamma_5$ at which
			they cross the level $1$ (Lemma~\ref{lem:thresholds}).  By
			Theorem~\ref{thm:main:intro}, $r(\gamma)=u(\gamma)$ equals $2$ plus the number of
			the three curves lying below the level $1$ at $\gamma$
			(Corollary~\ref{cor:r:complete}).}
		\label{fig:Fk}
	\end{figure}

By Theorem~\ref{thm:main:intro} and Remark~\ref{rem:u:welldef},
only $F_3,F_4,F_5$ can change the value of $r(\gamma)$.
Every chord of these polygons is longer than one, so increasing
$\gamma$ decreases each contribution. We locate the three
crossings of the level one in Figure~\ref{fig:Fk} and determine
which star sizes are possible at each crossing.

	\Needspace{4\baselineskip}
	\begin{Lemma}[monotonicity and ordering of $F_3,F_4,F_5$]\label{lem:Fk:properties}
		Let $k\in\{3,4,5\}$.
		\begin{itemize}
			\item[(a)] Every base $2\sin(m\pi/k)$, $m\in[k-1]$, occurring in
			\eqref{eq:Fk} exceeds $1$.
			\item[(b)] $F_k$ is continuous and strictly decreasing on $(0,\infty)$,
			with $\lim_{\gamma\to 0^{+}}F_k(\gamma)=k-1$ and
			$\lim_{\gamma\to\infty}F_k(\gamma)=0$.
			\item[(c)] $F_3(\gamma)<F_4(\gamma)<F_5(\gamma)$ for every $\gamma>0$.
		\end{itemize}
	\end{Lemma}

\begin{proof}
(a) The shortest chord is $2\sin(\pi/k)\ge
2\sin(\pi/5)>1$ by~\eqref{eq:F4F5}.
(b) Each of the $k-1$ inverse powers therefore decreases
continuously from one to zero.
(c) At a vertex, the two incident sides shorten strictly
from triangle to square to pentagon. The square adds a
diagonal of length two and the pentagon has two diagonals
shorter than two. This gives the strict ordering.
\end{proof}

	\Needspace{4\baselineskip}
\begin{Proposition}[feasibility at threshold one]\label{prop:threshold}
For $k\in\{3,4,5\}$ there is a unique $\gamma_k>0$ with
$F_k(\gamma_k)=1$. For every $\gamma>0$,
\begin{equation}\label{eq:threshold:crit}
 F_k(\gamma)<1\iff\gamma>\gamma_k .
\end{equation}
Thus at threshold one $\cU_k$ is feasible precisely for
$\gamma>\gamma_k$ and is infeasible at $\gamma_k$ itself.
\end{Proposition}

\begin{proof}
By Lemma~\ref{lem:Fk:properties}(b), $F_k$ decreases
continuously from $k-1>1$ to zero, so it crosses one
exactly once and is strictly below one only after that
crossing, as required by~\eqref{eq:feas:crit}.
\end{proof}

	\Needspace{4\baselineskip}
	\begin{Definition}\label{def:threshold}
		For $k\in\{3,4,5\}$, the \emph{threshold} $\gamma_k$ is the unique
		positive root of $F_k(\gamma)=1$ given by Proposition~\ref{prop:threshold}.
	\end{Definition}

	\Needspace{4\baselineskip}
	\begin{Lemma}[the thresholds]\label{lem:thresholds}
		\begin{itemize}
			\item[(a)] $\gamma_3=2\log_3 2=\log_3 4=1.261859507\ldots$;
			\item[(b)] $\gamma_4=2\log_2\bigl(1+\sqrt2\,\bigr)
			=\log_2\bigl(3+2\sqrt2\,\bigr)=2.543106606\ldots$;
			\item[(c)] $\gamma_5$ is the unique solution of
			\begin{equation}\label{eq:gamma5}
				2\Bigl(\frac{5-\sqrt5}{2}\Bigr)^{-\gamma/2}
				+2\Bigl(\frac{5+\sqrt5}{2}\Bigr)^{-\gamma/2}=1,
			\end{equation}
			and $\gamma_5=4.855621100744\ldots$; furthermore
			$F_5(4)=\tfrac{6}{5}>1$ and
			$F_5(5)=\sqrt{\tfrac{100+8\sqrt5}{125}}<1$, so that
			$4<\gamma_5<5$.
		\end{itemize}
		Moreover, $\gamma_3<\gamma_4<\gamma_5$.
	\end{Lemma}

\Needspace{4\baselineskip}

\begin{proof}
(a) $F_3(\gamma)=1$ is equivalent to $3^{\gamma/2}=2$,
giving $\gamma_3=\log_3 4$
\cite[Lemma~33]{Ganesan:TMC:2025}.

(b) With $t=2^{-\gamma/2}$ the square gives $2t+t^2=1$.
The positive root is $\sqrt2-1$, so
$\gamma_4=2\log_2(1+\sqrt2)=\log_2(3+2\sqrt2)$.

(c) By~\eqref{eq:F4F5}, equation~\eqref{eq:gamma5}
is $F_5(\gamma)=1$. Put $u=2/(5-\sqrt5)$ and
$v=2/(5+\sqrt5)$, the inverse squared chord lengths.
Then $u+v=1$ and $uv=1/5$. The power sums
$q_j=u^j+v^j$ satisfy $q_0=2$, $q_1=1$ and
$q_j=q_{j-1}-q_{j-2}/5$ for $j\ge2$.
Thus $q_2=3/5$ and $q_5=1/5$, giving
\begin{align*}
 F_5(4)&=2q_2=6/5>1,\\
 F_5(5)^2&=4(q_5+2(uv)^{5/2})\\
 &= (100+8\sqrt5)/125<1 .
\end{align*}
The value at five agrees with the proof of
\cite[Lemma~30]{Ganesan:TMC:2025}.
Hence $4<\gamma_5<5$. The rational estimates below certify
the bisection bracket
\[
 F_5(4.855621100744)>1>F_5(4.855621100745).
\]
Finally, for $k=3,4$ we have
$1=F_k(\gamma_k)<F_{k+1}(\gamma_k)$ by
Lemma~\ref{lem:Fk:properties}(c). Strict decrease gives
$\gamma_k<\gamma_{k+1}$.
\end{proof}

\noindent\emph{Checking the displayed digits.}
Put $c=(5\pm\sqrt5)/2$, $t=(c-1)/(c+1)$.
Integrating the geometric series gives
\[
 0<\log c-2\sum_{j=0}^{39}\frac{t^{2j+1}}{2j+1}
 \le\frac{2t^{81}}{81(1-t^2)}.
\]
Enclose $\sqrt5$ between $2.23606797749978969$ and
$2.23606797749978970$ by squaring. Apply the log bounds
at the resulting endpoints of $c$. For $x=(\gamma/2)\log c$
use the degree $35$ Taylor polynomial of $e^{-x}$ at zero
at the upper endpoint of $x$ for a lower bound, and degree
$36$ at the lower endpoint for an upper bound. The signs
follow from the remainders. In~\eqref{eq:F4F5} this puts
$10^{14}(F_5(\gamma)-1)$ in $(3,4)$ and $(-17,-16)$ at
the two displayed exponents, respectively. Only the coarser
bounds in Proposition~\ref{prop:star} enter Theorem~\ref{thm:exact}.

\Needspace{4\baselineskip}
\begin{Corollary}[complete determination of $r(\gamma)$ and
$u(\gamma)$]\label{cor:r:complete}
With the thresholds of Lemma~\ref{lem:thresholds}, for every $\gamma>0$,
\[
r(\gamma)\;=\;u(\gamma)\;=\;
\begin{cases}
2, & \text{if }\ 0<\gamma\le\gamma_3,\\[2pt]
3, & \text{if }\ \gamma_3<\gamma\le\gamma_4,\\[2pt]
4, & \text{if }\ \gamma_4<\gamma\le\gamma_5,\\[2pt]
5, & \text{if }\ \gamma>\gamma_5 .
\end{cases}
\]
\end{Corollary}

\begin{proof}
We count the thresholds strictly passed by $\gamma$.
Theorem~\ref{thm:main:intro}, Remark~\ref{rem:u:welldef} and
Proposition~\ref{prop:threshold} give, since
$\gamma_3<\gamma_4<\gamma_5$ by Lemma~\ref{lem:thresholds},
\[
 r(\gamma)=u(\gamma)=2+
 \bigl|\{k\in\{3,4,5\}:\gamma>\gamma_k\}\bigr|.
\]
The strict inequality gives the stated endpoints.
\end{proof}

\Needspace{4\baselineskip}
\begin{Remark}[resolution of the open problems]\label{rem:openproblems}
Theorem~\ref{thm:main:intro} proves the converse of
\cite[Lemma~34]{Ganesan:TMC:2025}. Section~X of that
paper correctly rounds the bisection outputs to $1.262$,
$2.543$ and $4.856$. The value $4.858$ in Corollary~35
and the subsequent discussion should read $4.856$ to
three decimal places.

Corollary~\ref{cor:r:complete} resolves the three open
intervals and gives the exact endpoints. Even a correctly
rounded value need not serve as an exact cutoff. For
example, $r(\gamma)=3$ throughout $(2.543,\gamma_4]$,
including at $\gamma=2.54305$.
\end{Remark}

\begin{Remark}[Earlier obstructions]\label{rem:unified}
Since $\gamma_3>1$, $\gamma_4>2$ and $\gamma_5>4$
by Lemma~\ref{lem:thresholds}, Corollary~\ref{cor:r:complete}
recovers nonrealizability of $K_{1,3}$ for $\gamma\le1$,
$K_{1,4}$ for $\gamma\le2$ and $K_{1,5}$ for $\gamma\le4$
\cite[Theorem~24, Theorem~22, and Theorem~16 with
Proposition~28, respectively]{Ganesan:TMC:2025}.
Lemma~\ref{lem:energy} gives a common argument up to the
sharp thresholds.
\end{Remark}

\Needspace{4\baselineskip}
\begin{Remark}[extremality of the uniform configuration]
By Lemma~\ref{lem:energy}, for $k\ge2$ the regular placement
uniquely minimizes total energy on the unit circle up to rotation.
Theorem~\ref{thm:main:intro} concerns existence of a realization.
Other feasible placements can also realize the same star.
\end{Remark}

\Needspace{7\baselineskip}
\section{The exact maximum interference degree}\label{sec:sigma}

Fix $\gamma>0$ and write $r=r(\gamma)$. We now use the star
criterion to prove Theorem~\ref{thm:exact}. The distinction
between a forbidden pair and a larger minimal forbidden set
will be essential. We say that $i,j$ are in \emph{pairwise
conflict} if $\{i,j\}\in\cE$. A station can have many such
neighbors. The star criterion limits how many we may use
\emph{together} in a row of the scheduling bound.

	\Needspace{4\baselineskip}
	\begin{Definition}\label{def:Sigma}
		For $\gamma>0$ and an integer $N\ge2$, let
		\[
		\Sigma_\gamma(N)=\max\{\sigma(H):H\text{ is generated by }
		\langle S,\gamma,\beta\rangle,\ |S|=N,\ \beta>0\}.
		\]
	\end{Definition}

\Needspace{4\baselineskip}

\begin{proof}[Existence of the maximum in Definition~\ref{def:Sigma}]
Any $N$ distinct points with $\beta=1$ give a candidate.
Relabeling by $1,\ldots,N$ preserves edge sizes, neighborhoods,
independent sets and hence the two maxima. There are at most
$2^{2^N}$ labeled edge families, so the attainable values
form a finite nonempty set. By Lemma~\ref{lem:beta:one} we
may fix $\beta=1$.
\end{proof}

We first isolate the part of the proof that needs only a
count and a construction. It gives the exact answer for
$2\le N\le r+2$ and leaves an interval of length $1/2$ for
every larger order. We will then examine exactly when the count
could exceed the constructed value.

	\Needspace{19\baselineskip}
	\begin{Theorem} [Counting bound and construction]\label{thm:sigma}
		Fix $\gamma>0$ and write $r=r(\gamma)$.
		\begin{enumerate}
			\item[(a)] Let $H=(S,\mathcal E)$ be generated by $\langle S,\gamma,\beta\rangle$
			with $N=|S|\ge2$. For every station $i$ and every independent set $J$ of $H$,
			at most $r$ stations $j\in J$ satisfy $\{i,j\}\in\mathcal E$. Consequently
			\[
			\sigma(H)\le\frac{N-1+\min\{r,N-1\}}{2}.
			\]

			\item[(b)] For every integer $N\ge r+3$, there exists a
			wireless network $\mathcal A=\langle S,\gamma,1\rangle$
			with $|S|=N$ that generates a hypergraph $H$ satisfying
			\[
			\sigma(H)\ge\frac{N+r-2}{2}.
			\]

			\item[(c)] The maximum interference degree $\Sigma_\gamma(N)$ satisfies
			\begin{align}
				\Sigma_\gamma(N)&=N-1 &&(2\le N\le r+1),\label{eq:small}\\
				\Sigma_\gamma(r+2)&=r,\label{eq:next}\\
				\frac{N+r-2}{2}\ \le\ \Sigma_\gamma(N)&\ \le\ \frac{N+r-1}{2}
				&&(N\ge r+3).\label{eq:large}
			\end{align}
			In particular, at every fixed $\gamma>0$ the interference degree is unbounded
			as the number of stations varies.
		\end{enumerate}
	\end{Theorem}

\Needspace{7\baselineskip}
\subsection{Proof of Theorem~\ref{thm:sigma}(a)}\label{sec:count}

We first count the neighbors of weight one in an independent
set. We then use this count to bound the two maxima in
Definition~\ref{def:degree}.

\noindent\emph{Step 1.} Pair neighbors.
For any station $i$ and independent $J$, put
$J_1=\{j\in J:\{i,j\}\in\cE\}$.
If $J_1\ne\varnothing$, it is independent, and restriction
to $\{i\}\cup J_1$ gives a star by the test in
Section~\ref{sec:star-test}. Thus $|J_1|\le s(H)\le r$
even when $J_1$ is empty. Conversely the leaves of any
induced star are such a set at its hub. Since weight one
means exactly a pair edge,
\begin{equation}\label{eq:unit-neighbors}
 s(H)=\max_{\substack{i\in S\\J\in\mathcal I(H)}}
 \bigl|\{j\in J:\Delta_{ij}=1\}\bigr|\le\Delta'.
\end{equation}

\medskip
\noindent\emph{Step 2.} The first maximum.
For independent $J\subseteq N(i)$, every $j\in J-J_1$
shares only edges of size at least three with $i$.
Hence
\begin{equation}\label{eq:count}
 \sum_{j\in J}\Delta_{ij}
 \le |J_1|+\frac{|J|-|J_1|}{2}
 =\frac{|J|+|J_1|}{2}
 \le\frac{N-1+\min\{r,N-1\}}{2}.
\end{equation}
The last bound therefore holds for $\Delta'_i$.

\medskip
\noindent\emph{Step 3.} The second maximum.
If $J\subseteq N(i)$ and $J\cup\{i\}$ is independent,
then $J_1=\varnothing$. For nonempty $J$ some edge
exists, so $J\cup\{i\}\ne S$. Thus $|J|\le N-2$,
also true for empty $J$ since $N\ge2$. By~\eqref{eq:count},
$\Delta''_i\le1+(N-2)/2=N/2$. This is at most the final
bound in~\eqref{eq:count}, proving Theorem~\ref{thm:sigma}(a).
\qed

\Needspace{7\baselineskip}
\subsection{Proof of Theorem~\ref{thm:sigma}(b)}\label{sec:ring}

Keep the $r$ leaves of a largest star and add a ring of
$m=N-r-2$ stations. An auxiliary station $z$ gives each
ring station weight $1/2$ at the hub. We need only these
weights and the independence of the leaves and ring
together. Other edges involving $z$ are immaterial here.
Section~\ref{sec:attain} uses a ray to prescribe the
entire edge list in~\eqref{eq:edges}.

\noindent\emph{Step 4.} Energy margin.
Normalize any realization of $K_{1,r}$ to $\beta=1$
by Lemma~\ref{lem:beta:one} and put the hub $s_0$ at
the origin. Its finite client set $L=\{s_1,\ldots,s_r\}$
lies in the closed unit disk and is independent, so
\[
 \varepsilon:=1-\max_{s\in L}E(L-\{s\},s)>0.
\]
For $L=\cU_r$, Theorem~\ref{thm:main:intro} and
Lemma~\ref{lem:Uk:feasible:iff} give
$\varepsilon=1-F_r(\gamma)$. We use this spare capacity
to add distant stations while keeping $L$ feasible with them.

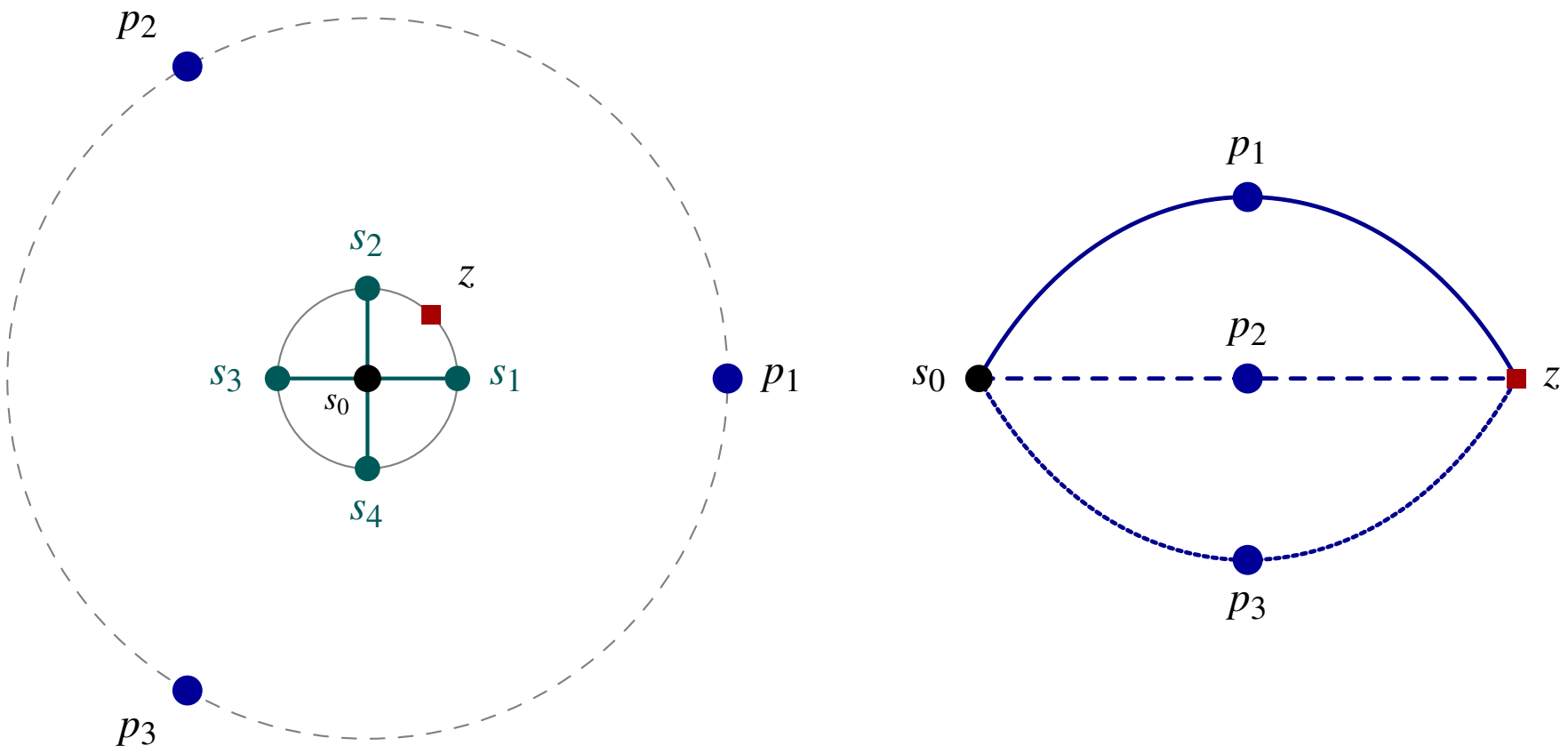
\begin{figure}[!htb]\centering
\begin{tikzpicture}[font=\small,line cap=round,
  client/.style={circle,fill=teal!70!black,inner sep=1.9pt},
  far/.style={circle,fill=blue!60!black,inner sep=2.25pt},
  hub/.style={circle,fill=black,inner sep=2.05pt},
  extra/.style={rectangle,fill=red!65!black,inner sep=2pt},
  triple/.style={draw=blue!55!black,line width=.9pt}]
 \begin{scope}[scale=.67]
  \draw[gray,dashed] (0,0) circle (4);
  \draw[gray] (0,0) circle (1);
  \foreach \ang/\id/\pos in {0/1/right,90/2/above,
                               180/3/left,270/4/below}{
    \draw[teal!70!black,thick] (0,0)--(\ang:1)
       node[client,label={\pos:$s_{\id}$}]{};
  }
  \node[hub,label={[font=\scriptsize,inner sep=1pt]225:$s_0$}]
    at (0,0) {};
  \pgfmathsetmacro{\auxrad}{(512/511)^.25}
  \node[extra,label={45:$z$}] at (45:\auxrad) {};
  \foreach \ang/\id/\pos in {0/1/right,120/2/above left,
                               240/3/below left}
    \node[far,label={\pos:$p_{\id}$}] at (\ang:4) {};
 \end{scope}
 \begin{scope}[shift={(4.55,0)}]
  \draw[triple] (0,0) .. controls (1,1.8) and (3,1.8) .. (4,0);
  \draw[triple,dashed] (0,0)--(4,0);
  \draw[triple,densely dotted] (0,0)
    .. controls (1,-1.8) and (3,-1.8) .. (4,0);
  \node[hub,label={left:$s_0$}] at (0,0){};
  \node[extra,label={right:$z$}] at (4,0){};
  \node[far,label={above:$p_1$}] at (2,1.35){};
  \node[far,label={above:$p_2$}] at (2,0){};
  \node[far,label={below:$p_3$}] at (2,-1.35){};
 \end{scope}
\end{tikzpicture}
\caption{Left, the placement in Step~5 at $\gamma=4$,
$\beta=1$, $L=\cU_4$ and $P=4\cU_3$. The circles have
radii one and four. The square marker $z$ has radius
$(512/511)^{1/4}$ and angle $\pi/4$. Right, each curve
represents one minimal forbidden triple $\{s_0,p_t,z\}$
used in Step~7. The independent set $L\cup P$ omits
both endpoints of the curves. Only edges used in the count
are shown.}
\label{fig:construction}
\end{figure}

\medskip
\Needspace{4\baselineskip}
\noindent\emph{Step 5.} Placing the ring and $z$.
Set $m=N-r-2\ge1$ and $\cU_m=\{u_1,\ldots,u_m\}$ as in
Section~\ref{subsec:u}. The energy at each vertex is
$C_m=F_m(\gamma)$, including $C_1=0$.
To separate the ring from $z$, protect the client margin
and keep each ring receiver feasible, respectively, choose
\begin{equation}\label{eq:radius}
	\rho>\max\left\{2+2^{1/\gamma},\
	1+(m/\varepsilon)^{1/\gamma},\
	1+(r+C_m)^{1/\gamma}\right\},
\end{equation}
with $\varepsilon$ from Step~4. Put $P=\{p_t=\rho u_t:1\le t\le m\}$.
Choose $z$ in any direction at distance
\[
 R_z=(1-\rho^{-\gamma}/2)^{-1/\gamma}
\]
from $s_0$. This leaves the feasible pair $\{s_0,z\}$
with margin $\rho^{-\gamma}/2$, half the power of a
ring station at the hub. Thus the margin tends to zero
as the ring expands (Section~\ref{sec:conclusion}).
Since $1/2<1-\rho^{-\gamma}/2<1$, we have
$1<R_z<2^{1/\gamma}<\rho-2$ by~\eqref{eq:radius}.
The three radial ranges separate the original
star, $z$ and $P$, giving $N$ distinct stations. Let $H$ be generated
by $\langle\{s_0,z\}\cup L\cup P,\gamma,1\rangle$
(Figure~\ref{fig:construction}). For every $s\in L$ and $p_t\in P$,
the triangle inequality gives
\[
 d(s,p_t)\ge\rho-1,\qquad d(z,p_t)\ge\rho-R_z>2.
\]

\medskip
\noindent\emph{Step 6.} Independence of $J=L\cup P$.
By Steps~4 and~5 and scaling of the ring, for $s\in L$
and $p_t\in P$ we have
\begin{align*}
 E(J-\{s\},s)&\le1-\varepsilon+m(\rho-1)^{-\gamma}<1,\\
 E(J-\{p_t\},p_t)&\le r(\rho-1)^{-\gamma}+\rho^{-\gamma}C_m\\
 &\le(r+C_m)(\rho-1)^{-\gamma}<1.
\end{align*}
Both strict bounds follow from~\eqref{eq:radius}.

\medskip
\noindent\emph{Step 7.} Hub weights.
The hub pairs survive by Lemma~\ref{lem:restrict}.
For each $p_t$, the triple $\{s_0,p_t,z\}$ has all three
distances greater than one by Step~5, yet
\[
 E(\{p_t,z\},s_0)=\rho^{-\gamma}+R_z^{-\gamma}
 =1+\rho^{-\gamma}/2>1 .
\]
It is therefore a minimal forbidden set. At $s_0$ each
client has weight one and each $p_t$ has weight $1/2$.
Using $J\subseteq N(s_0)$ in the first maximum gives
$\sigma(H)\ge\Delta'_{s_0}\ge r+m/2=(N+r-2)/2$,
proving Theorem~\ref{thm:sigma}(b). \qed

\Needspace{7\baselineskip}
\subsection{Proof of Theorem~\ref{thm:sigma}(c)}\label{sec:boundary}

The count is sharp for $N\le r+1$. At $N=r+2$ there is
one station left over, too few to form a triple with the
hub without using a leaf.

\noindent\emph{Step 8.} Orders $2\le N\le r+1$.
Part~(a) gives $\sigma(H)\le N-1$. Restricting a largest
star to its hub and $N-1$ leaves attains this in
$\Delta'_{s_0}$ by Lemma~\ref{lem:restrict} and
\eqref{eq:sigma:star}, proving~\eqref{eq:small}.

\medskip
\noindent\emph{Step 9.} Order $N=r+2$.
Adding any distinct station to a largest star preserves
its independent leaves and hub pairs, so $\Delta'_{s_0}\ge r$.
Conversely, Step~3 gives $\Delta''_i\le(r+2)/2\le r$.
By~\eqref{eq:count}, exceeding $r$ in the first maximum
requires $J=S-\{i\}=J_1\cup\{x\}$ with $|J_1|=r$.
An edge witnessing $x\in N(i)$ must contain a third
station, necessarily in $J_1$. Its pair with $i$ contradicts
minimality, proving~\eqref{eq:next}.

\medskip
\noindent\emph{Step 10.} Orders $N\ge r+3$.
Parts~(a) and~(b) give~\eqref{eq:large}, whose lower bound
diverges at fixed $\gamma$. This completes
Theorem~\ref{thm:sigma}. \qed

\begin{Remark}\label{rem:gap}
Step~2 allows $N-1$ independent neighbors. Step~7 uses
$N-2$, omitting the station $z$ that creates the triples.
Can the hub retain all $r$ pair neighbors and form a triple
with two further stations when all the other stations are
independent?
\end{Remark}

\Needspace{7\baselineskip}
\subsection{The only possible improvement and the exclusion lemma}\label{sec:exact}

For $N\ge r+3$, improving on Step~7 requires all other
stations to be independent neighbors of $i$, including
$r$ pair neighbors (Section~\ref{sec:exact-proof}).
Normalize to threshold one. The pair neighbors lie in
the closed unit disk about $i$. Call a station outside
this disk \emph{exterior}. The following lemma rules out
a triple through $i$ and two exterior stations $x,y$
(Figure~\ref{fig:exclusion}).

\Needspace{4\baselineskip}
\begin{Lemma}[Exclusion of a forbidden triple]\label{lem:exclude}
Fix $\gamma>0$ and $s_0\in\R^2$. Let $L$ consist of $r=r(\gamma)$
distinct stations $s$ with $0<d(s_0,s)\le1$.
Let $x,y$ be distinct, with $d(s_0,x)>1$ and $d(s_0,y)>1$. At $\beta=1$, if
$L\cup\{x,y\}$ is independent, then $\{s_0,x,y\}$ is independent.
\end{Lemma}

\begin{center}
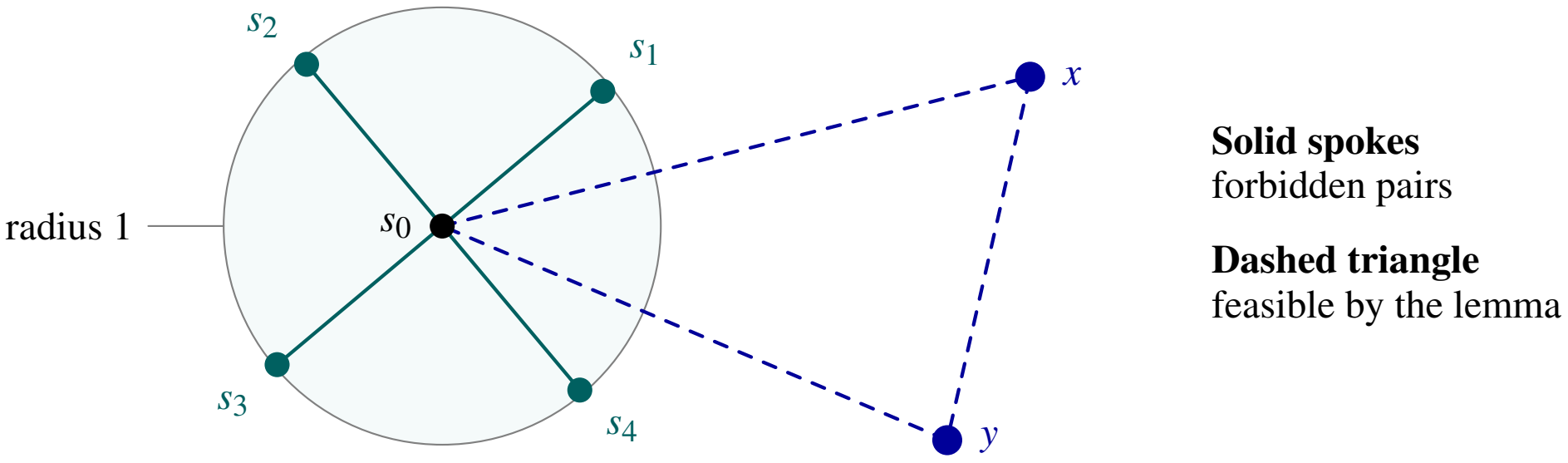

\begin{minipage}{\linewidth}
\centering
\begin{tikzpicture}[scale=1.2,font=\small,line cap=round,line join=round,
  inner/.style={circle,fill=teal!75!black,inner sep=2pt},
  outer/.style={circle,fill=blue!60!black,inner sep=2.4pt}]
 \draw[draw=gray,fill=teal!4] (0,0) circle(1.45);
 \foreach \ang/\rad/\id/\where in {40/1.39/1/above right,130/1.40/2/above left,220/1.43/3/below left,310/1.42/4/below right}{
   \draw[thick,teal!75!black] (0,0)--(\ang:\rad) node[inner,label={\where:$s_{\id}$}]{};
 }
 \draw[blue!60!black,thick,dashed] (0,0)--(3.9,.99) node[outer,label=right:$x$]{}
   --(3.35,-1.42) node[outer,label=right:$y$]{} --cycle;
 \node[circle,fill,inner sep=2pt,label=left:$s_0$] at (0,0){};
 \draw[gray] (-1.45,0)--(-1.95,0) node[left,black]{radius $1$};
 \node[anchor=west,align=left] at (5,0) {
    \textbf{Solid spokes}\\[-1pt]forbidden pairs\\[6pt]
    \textbf{Dashed triangle}\\[-1pt]feasible by the lemma};
\end{tikzpicture}
\captionof{figure}{Suppose $\beta=1$ and $r(\gamma)=4$.
The four clients lie in the punctured closed unit disk about
$s_0$, and $x,y$ lie outside the disk. If $\{s_1,s_2,s_3,s_4,x,y\}$
is feasible, then by Lemma~\ref{lem:exclude} the dashed triple
$\{s_0,x,y\}$ is feasible at all three receivers.}
\label{fig:exclusion}
\end{minipage}
\end{center}

For fixed $\gamma$, write $H_{r,1}$ for the hypergraph
on $\{s_0,x,y\}\cup L$ with exactly the $r$ spokes
$\{s_0,s\}$, $s\in L$, and the triple $\{s_0,x,y\}$.
Excluding $H_{r,1}$ is equivalent to
Theorem~\ref{thm:exact} at all orders. Indeed, in any
realization the nonhub stations could transmit together,
giving the hub row $r+1$ for unit demand on them and
zero at the hub. This exceeds the proposed maximum
$r+1/2$ at $N=r+3$.

Conversely, failure of Lemma~\ref{lem:exclude} would
realize exactly $H_{r,1}$ by restriction. All nonhub
stations would be independent, all pairs of the triple
feasible, and any larger edge through a leaf and the hub
would contain a spoke. Thus excluding $H_{r,1}$ gives
the lemma, which suffices by Section~\ref{sec:exact-proof}.
At $\gamma=4$ this is a seven-station obstruction.
In Step~7 the independent set omits $z$, whereas here
both exterior stations must run with all $r$ clients
(Figures~\ref{fig:construction} and~\ref{fig:exclusion}).

\Needspace{7\baselineskip}
\subsection{Proof of Theorem~\ref{thm:exact} assuming Lemma~\ref{lem:exclude}}\label{sec:exact-proof}

\begin{proof}
Assume Lemma~\ref{lem:exclude}. By Theorem~\ref{thm:sigma}(c)
only the upper bound $U=(N+r-2)/2$ for $N\ge r+3$ remains.
Fix such a network and a station $i$. Step~3 of
Section~\ref{sec:count} gives $\Delta''_i\le N/2\le U$
since $r\ge2$.
For independent $J\subseteq N(i)$, let $J_1$ consist of the
members of $J$ forming a pair edge with $i$. By Step~1 and~\eqref{eq:count},
\[
 \sum_{j\in J}\Delta_{ij}\le (|J|+|J_1|)/2.
\]
The integers $|J|\le N-1$ and $|J_1|\le r$ must both
attain their bounds for the sum to exceed $U$, since a
shortfall of one in either count costs half a unit.
Thus we need only consider $J=N(i)=S-\{i\}$ and $|J_1|=r$.

\emph{No triple through $i$ is an edge.}
Normalize by Lemma~\ref{lem:beta:one} and put $L=J_1$.
By Lemma~\ref{lem:monotone}(d), $L$ lies in the punctured
closed unit disk about $i$ and $J-L$ lies outside it.
Any edge through $i$ larger than a pair must avoid $L$
by minimality. For distinct $x,y\in J-L$, the subset
$L\cup\{x,y\}$ of $J$ is independent. Lemma~\ref{lem:exclude}
therefore makes $\{i,x,y\}$ independent.

\emph{The remaining sum is at most $U$.}
Put $q=|J-L|=N-1-r\ge2$. Each exterior station is a
neighbor, so it shares an edge with $i$. Every such edge
contains at least three exterior stations by the preceding
argument. Thus $q\ge3$ (ruling out $N=r+3$ in this case)
and each exterior weight is at most $1/3$. Hence
\[
 \sum_{j\in J}\Delta_{ij}\le r+q/3\le r+(q-1)/2=U .
\]
This bounds both maxima at every station as required.
\end{proof}

\Needspace{7\baselineskip}
\section{Proof of Lemma~\ref{lem:exclude}}\label{sec:exclude:proof}

\noindent\emph{Proof of Lemma~\ref{lem:exclude}.}
At each exterior receiver $x,y$ we compare the interference
from the clients with that from the hub. At the hub there
is no earlier test to compare with. We instead use the
bounds on the power received by the clients before the
replacement. Section~\ref{sec:receivers} gives the two
inequalities that suffice. We complete the proof in
Section~\ref{sec:pair-sum}.

For two clients the midpoint controls the tradeoff between
their separation and their distance from an exterior station
(Section~\ref{sec:two}). For five clients the angular gaps
are so restricted that a close exterior station would
overload a client (Section~\ref{sec:five}). With three or
four clients we use a weighted circle inequality. Its
weights allow the exterior station to stay at its actual
radius (Section~\ref{sec:middle}).

\begin{figure}[htbp]
\centering
\begin{tikzpicture}[font=\small,>=stealth,
 box/.style={draw=teal!70!black,fill=teal!4,rounded corners=2pt,
  align=center,inner sep=4pt,minimum height=.90cm,text width=3.95cm},
 dep/.style={->,thick,draw=teal!65!black}]
 \node[box] (star) at (0,0) {Star thresholds\\Corollary~\ref{cor:r:complete}};
 \node[box] (move) at (4.6,0) {Radial move\\Lemma~\ref{lem:move}};
 \node[box] (pair) at (9.2,0) {Pair inequality\\Lemma~\ref{lem:pair} (App.~\ref{sec:pair})};
 \node[box] (two) at (0,-1.85) {Two clients\\Section~\ref{sec:two}};
 \node[box] (five) at (4.6,-1.85) {Five clients\\Section~\ref{sec:five}};
 \node[box] (mid) at (9.2,-1.85) {Weighted sum\\Lemma~\ref{lem:weighted}};
 \node[box] (ex) at (4.6,-3.75) {Triple exclusion\\Lemma~\ref{lem:exclude}};
 \node[box] (count) at (0,-5.55) {Count and construction\\Theorem~\ref{thm:sigma}};
 \node[box,fill=blue!6,draw=blue!60!black] (th) at (4.6,-5.55)
   {\textbf{Exact maximum}\\Theorem~\ref{thm:exact}};
 \draw[dep] (star.west) -- ++(-.4,0) |- (count.west);
 \draw[dep] (star) -- (two);
 \draw[dep] (star) -- (five);
 \draw[dep] (star.north) -- ++(0,.42) -| (pair.north);
 \draw[dep] (move) -- (five);
 \draw[dep] (move) -- (mid);
 \draw[dep] (pair) -- (mid);
 \draw[dep] (two) |- (ex);
 \draw[dep] (five) -- (ex);
 \draw[dep] (mid) |- node[pos=.34,right] {$r=3,4$} (ex);
 \draw[dep] (count) -- (th);
 \draw[dep] (ex) -- (th);
\end{tikzpicture}
\caption{The principal dependencies in the proof of
Theorem~\ref{thm:exact}. The star classification selects the
case, and Proposition~\ref{prop:star} bounds the thresholds used
in the estimates. For $r=3$ and $\gamma<2$ the exterior
comparison at exponent two also enters the proof.}
\label{fig:logic}
\end{figure}
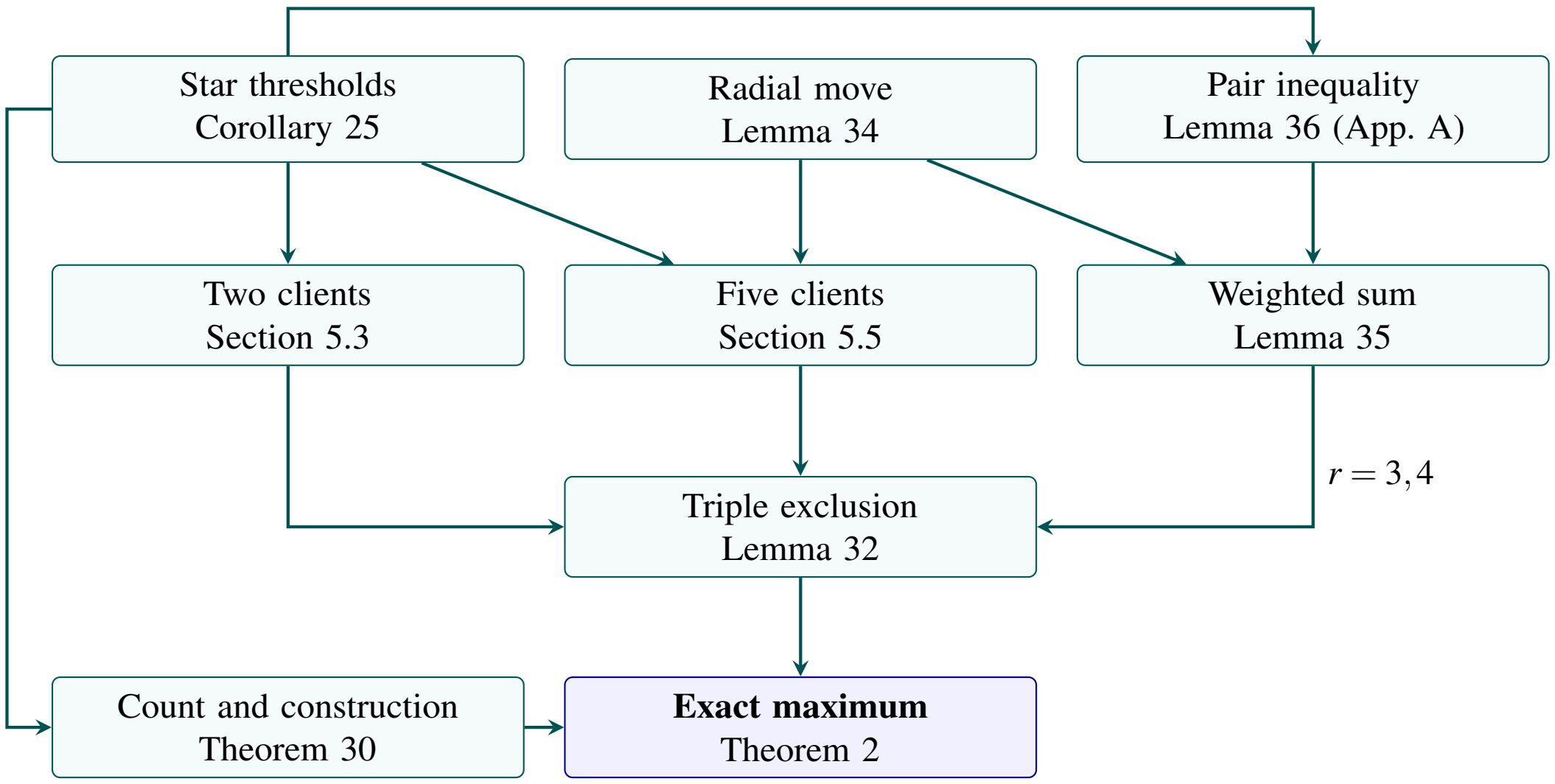

Figure~\ref{fig:logic} shows how the three geometric cases
establish Lemma~\ref{lem:exclude}. Section~\ref{sec:exact-proof}
combines it with the counting bound and construction of
Theorem~\ref{thm:sigma} to prove Theorem~\ref{thm:exact}.

\Needspace{7\baselineskip}
\subsection{Two comparisons for three receivers}\label{sec:receivers}

Take $s_0=(0,0)$ and $\beta=1$ throughout this proof, with
$|L|=r(\gamma)$ and the hypotheses of Lemma~\ref{lem:exclude}
on positions. We will use both the one-station extension
$L\cup\{w\}$ and the two-station extension $L\cup\{x,y\}$.
For each exterior station $w$ with $d(s_0,w)>1$, use
the following notation. The quantities $a_w,B_w,C_L$
are always evaluated at the current exponent.
\[
 R_w=d(s_0,w)>1,\quad a_w=R_w^{-\gamma},\quad B_w=E(L,w),
 \quad C_L=\sum_{s\in L}E(L-\{s\},s).
\]
Here $a_w$ is the interference between the hub and $w$ in
either direction, with $0<a_w<1$. By symmetry, $B_w$ is both
what $w$ receives from the clients and what all the clients
together receive from $w$. The sum $C_L$ counts both directions
of each client pair. We seek
\begin{align}
 B_w&\ge a_w &&\text{if }L\cup\{w\}\text{ is feasible},\label{eq:outside}\\
 a_x+a_y&<1 &&\text{if }L\cup\{x,y\}\text{ is feasible}.\label{eq:inside}
\end{align}
The first compares the clients with the hub as transmitters.
The second tests the hub as a receiver.

\noindent\textbf{Exponent comparison.}
Suppose $L\cup\{w\}$ is feasible and $B_w<a_w$ at
$\gamma$. Both properties persist at any $\gamma'>\gamma$.

\begin{proof}
All distances within the feasible set exceed one. Moreover
$\sum_{s\in L}(R_w/d(w,s))^\gamma=B_w/a_w<1$, so each
base is less than one. Increasing the exponent decreases
both the receiver loads and this ratio.
\end{proof}

To apply a comparison for $r(\gamma')$ clients we also
need $r(\gamma')=|L|$. We use $r(\gamma_3)=2$ and
$r(2)=3$. A violation $a_x+a_y\ge1$ at the hub need
not persist, since both terms decrease.

\noindent\emph{Claim 1.} The two comparisons imply
Lemma~\ref{lem:exclude}.
Suppose $L\cup\{x,y\}$ is feasible. For $(w,v)=(x,y)$
or $(y,x)$, apply~\eqref{eq:outside} to the feasible
subset $L\cup\{w\}$. In the proposed triple,
\[
 E(\{s_0,v\},w)=a_w+d(w,v)^{-\gamma}
 \le B_w+d(w,v)^{-\gamma}<1 .
\]
The last inequality is the original test at $w$.
At $s_0$,~\eqref{eq:inside} gives $a_x+a_y<1$.
Thus all three tests hold. \qed

\medskip
\noindent\emph{Claim 2.} Summed feasibility bounds.
Summing the strict tests at the $r$ clients and dropping
the mutual exterior term at each exterior receiver gives
\begin{equation}\label{eq:feas}
 C_L+B_x+B_y<r,\qquad B_x<1,\qquad B_y<1 .
\end{equation}
Here $\sum_{s\in L}d(w,s)^{-\gamma}=B_w$ by symmetry.
With just one exterior station $w$ the same argument gives
$C_L+B_w<r$ and $B_w<1$. \qed

There is little room to weaken~\eqref{eq:outside}. At the
threshold $\gamma_{r+1}$, for $2\le r\le4$, take a regular
$(r+1)$-gon and regard one vertex as $w$. The other vertices
send it exactly one unit, just as the hub would. This limiting
configuration fails both strict tests, $R_w>1$ and feasibility.
Section~\ref{sec:tight} gives feasible configurations approaching
it. This explains why the next star threshold will enter the
comparison for $r$ clients.

\Needspace{7\baselineskip}
\subsection{Facts about stars used in the proof}\label{sec:star}

Corollary~\ref{cor:r:complete} selects the client count,
with $r(\gamma_k)=k-1$ at each transition. For the
two-client and tangent estimates we use the following
rational bounds, proved independently of the decimal
approximations in Section~\ref{sec:corollary}.

\Needspace{4\baselineskip}
\begin{Proposition}[Rational bounds on the thresholds]\label{prop:star}
The thresholds of Definition~\ref{def:threshold} satisfy
\begin{equation}\label{eq:roots}
 5/4<\gamma_3<13/10,\qquad 5/2<\gamma_4<51/20,\qquad
 4<\gamma_5<49/10 .
\end{equation}
\end{Proposition}
We prove these estimates in Section~\ref{sec:root-bounds}
after recalling the geometric facts needed for the exclusion lemma.

\Needspace{7\baselineskip}
\subsubsection{Projection and averaging}\label{sec:disk-estimates}

For $k\ge2$ independent clients in the closed unit disk
at threshold one, pair distances exceed one by
Lemma~\ref{lem:monotone}(d). No client is the center.
By Lemma~\ref{lem:projection} each projected chord
still exceeds one, so each successive angular gap exceeds
$\pi/3$ and $k\le5$.

The sum estimate in the proof of
Proposition~\ref{prop:necessity} gives $C_L\ge kF_k(\gamma)$.
Summing the client tests as in~\eqref{eq:feas} therefore
gives $B_x+B_y<k(1-F_k(\gamma))$ for a feasible extension
by $x,y$. Projection can decrease an exterior distance,
which requires the separate argument in Section~\ref{sec:radial}.

\Needspace{7\baselineskip}
\subsubsection{Proof of Proposition~\ref{prop:star}}\label{sec:root-bounds}

Terminating decimals in this proof and in
Appendix~\ref{sec:pair} denote exact rationals.
For the triangle and square we clear fractional powers
by raising positive quantities to integer powers. For
the pentagon we bound $F_5$ above by a chord.

\medskip
\noindent\emph{Triangle and square.}
By Lemma~\ref{lem:thresholds}, $3^{\gamma_3}=4$ and $2^{\gamma_4/2}=1+\sqrt2$.
Since $3^5<4^4$ and $3^{13}>4^{10}$, taking positive fourth and
tenth roots gives $3^{5/4}<4<3^{13/10}$. This gives the first interval.

Squaring and taking fortieth powers, respectively, gives
\[
 1.4142^2<2<1.4143^2,\qquad 2^{50}<2.4142^{40}<2.4143^{40}<2^{51}.
\]
Thus $2^{5/4}<1+\sqrt2=2^{\gamma_4/2}<2^{51/40}$, giving
$5/2<\gamma_4<51/20$.

\medskip
\noindent\emph{Pentagon.}
Write $c_\pm=(5\pm\sqrt5)/2$. Each term $c_\pm^{-\gamma/2}$
is convex in $\gamma$ since its second derivative is
$(\log c_\pm)^2c_\pm^{-\gamma/2}/4$. Hence so is $F_5$.
Lemma~\ref{lem:thresholds}(c) gives $\gamma_5>4$,
$F_5(4)=6/5$ and, using $\sqrt5<9/4$,
\[
 F_5(5)^2=(100+8\sqrt5)/125<118/125<(39/40)^2.
\]
The chord on $[4,5]$ gives
\[
 F_5(49/10)\le\tfrac1{10}F_5(4)+\tfrac9{10}F_5(5)
 <\tfrac1{10}\cdot\tfrac65+\tfrac9{10}\cdot\tfrac{39}{40}
 =399/400<1.
\]
Strict decrease proves~\eqref{eq:roots}. For
Appendix~\ref{sec:pair}, $2.2360^2<5<2.2361^2$ also gives
$c_->1.3819$ and $3.6180<c_+<3.6181$. \qed

\Needspace{7\baselineskip}
\subsection{Two clients}\label{sec:two}

Here $L=\{s_1,s_2\}$ and $0<\gamma\le\gamma_3$.
An exterior station can be far from both clients only
at a cost. Moving their midpoint away from the hub
reduces their maximum separation. We first quantify
this tradeoff, then test the exterior receiver at
$\gamma_3$ and the hub at the original exponent.

\Needspace{6\baselineskip}
\phantomsection
\addcontentsline{toc}{subsubsection}{(i) Two midpoint estimates}
\noindent\textbf{(i) Two midpoint estimates.} Write
$\mu=\|s_1+s_2\|/2$ for the distance from the hub to
the client midpoint. Put $D_{12}=d(s_1,s_2)$ and
$\nu=\gamma_3/2$. By $F_3(\gamma_3)=1$ and~\eqref{eq:roots},
$3^\nu=2$ and $5/4<\gamma_3<13/10<4/3$.

\smallskip
\noindent\emph{Client separation.}
Feasibility and the parallelogram identity give
\[
 1<D_{12}^2=2\|s_1\|^2+2\|s_2\|^2-4\mu^2
 \le4(1-\mu^2),
\]
so $0\le\mu<1$.

\smallskip
\noindent\emph{Mean contribution from $w$.}
For $v_j=d(w,s_j)^2$ and any $\omega>0$,
\[
 \frac{v_1^{-\omega/2}+v_2^{-\omega/2}}2
 \ge (R_w^2+1+2R_w\mu)^{-\omega/2}.
\]
Indeed,
\[
 \frac{v_1+v_2}2
 =R_w^2+\frac{\|s_1\|^2+\|s_2\|^2}2-w\cdot(s_1+s_2)
 \le R_w^2+1+2R_w\mu
\]
by Cauchy--Schwarz. Apply Jensen to the convex decreasing
function $v\mapsto v^{-\omega/2}$ and then use this upper
bound on its argument. \qed

\Needspace{7\baselineskip}
\phantomsection
\addcontentsline{toc}{subsubsection}{(ii) Exterior receiver}
\noindent\textbf{(ii) Exterior receiver.} We prove~\eqref{eq:outside}.

Suppose $L\cup\{w\}$ is feasible but $B_w<a_w$.
By Section~\ref{sec:receivers}, both properties hold at
$\gamma_3$. For the rest of part~(ii) evaluate the receiver
tests and $B_w<a_w$ at $\gamma_3$. With $R=R_w$, part~(i)
at $\omega=\gamma_3$ gives
\[
 2(R^2+1+2R\mu)^{-\nu}<R^{-2\nu}.
\]
Since $2=3^\nu$, we have $R^2+1+2R\mu>3R^2$.
Together with part~(i) and $R>1$ this gives
\[
 1/2<\mu_*:=R-1/(2R)<\mu<1 .
\]

This displacement of the midpoint forces the mean energy
at the clients to be at least one. Indeed, by the two
bounds in part~(i) the mean energy at $\gamma_3$ is at least
\[
 \Lambda(\mu)=[4(1-\mu^2)]^{-\nu}
                 +(R^2+1+2R\mu)^{-\nu}.
\]
On $[\mu_*,1)$ the first base is at most three, the
second at least $3R^2$, and $8\mu\ge4$. Thus
\begin{align*}
 \Lambda'(\mu)/\nu
 &=8\mu[4(1-\mu^2)]^{-\nu-1}
     -2R(R^2+1+2R\mu)^{-\nu-1}\\
 &\ge3^{-\nu-1}(4-2R^{-2\nu-1})>0 .
\end{align*}
At $\mu_*$ the bases are
$3R^{-2}-4(R-R^{-1})^2\le3R^{-2}$ and $3R^2$.
Hence $\Lambda(\mu)\ge\Lambda(\mu_*)\ge
(R^{\gamma_3}+R^{-\gamma_3})/2\ge1$ by AM--GM.
This contradicts feasibility and proves~\eqref{eq:outside}.
\qed

\Needspace{7\baselineskip}
\phantomsection
\addcontentsline{toc}{subsubsection}{(iii) Hub}
\noindent\textbf{(iii) Hub.} We prove~\eqref{eq:inside} at the original exponent.

Suppose $L\cup\{x,y\}$ is feasible but $a_x+a_y\ge1$.
Relabel so $\xi=a_x\ge1/2$ and put $\zeta=1-\xi$.
Then $0<\zeta\le\min\{1/2,a_y\}$. The mean energy at
the two clients is
\[
 M=D_{12}^{-\gamma}+(B_x+B_y)/2<1 .
\]
We contradict this inequality in the first two cases.
In the third case we use the receiver test at $x$.

\smallskip
\noindent\emph{Case 1.} $\mu\ge1/2$.
The separation bound in part~(i) gives $1<D_{12}^2\le3$,
so $D_{12}^{-\gamma}\ge3^{-\nu}=1/2$.
Applying part~(ii) to $x,y$ gives $B_x+B_y\ge a_x+a_y\ge1$,
contradicting $M<1$.

\smallskip
For the remaining two cases $\mu<1/2$. We first derive
an estimate used in both.
Put $h_\alpha=\alpha^{1/\gamma_3}$ and
$\mathcal H_\mu(\alpha)=(1+h_\alpha^2+2\mu h_\alpha)^{-\nu}$.
For $0<\alpha\le a_w$, use the mean contribution bound
in part~(i) with $\omega=\gamma$ and $R_w\le\alpha^{-1/\gamma}$.
This gives
\[
 \frac{B_w}{2}
 \ge\alpha(1+\alpha^{2/\gamma}
                  +2\mu\alpha^{1/\gamma})^{-\gamma/2}
 \ge\alpha\mathcal H_\mu(\alpha).
\]
Indeed $R_w^2+1+2R_w\mu$ increases with $R_w$.
After factoring out $\alpha^{-2/\gamma}$, use
$\alpha^{1/\gamma}\le h_\alpha$ and a base at least one.
Apply the bound at levels $\xi,\zeta$ for $x,y$.
Since $D_{12}>1$ and $\gamma\le\gamma_3$, the separation
estimate in part~(i) now gives
\begin{equation}\label{eq:mean2}
 M\ge [4(1-\mu^2)]^{-\nu}
       +\xi\mathcal H_\mu(\xi)+\zeta\mathcal H_\mu(\zeta).
\end{equation}

\medskip
\noindent\emph{Case 2.} $\xi\le4/5$ and $\mu<1/2$.
Since $\zeta\le\xi$, both $h$ values are at most
$h=h_\xi$. As the levels sum to one,~\eqref{eq:mean2} gives
\[
 M\ge A^{-\nu}+C^{-\nu},\qquad
 A=4(1-\mu^2),\quad C=1+h^2+2\mu h .
\]
Since $\gamma_3<2$, $h^2=\xi^{2/\gamma_3}\le\xi\le4/5$.
Consequently
\[
 A+C=5+\tfrac54 h^2-4(\mu-h/4)^2\le6 .
\]
Convexity and decrease of $v^{-\nu}$ give
$M\ge2((A+C)/2)^{-\nu}\ge2\cdot3^{-\nu}=1$,
again impossible.

\medskip
\noindent\emph{Case 3.} $\xi>4/5$ and $\mu<1/2$.
Test $x$ instead. Set $h=h_\xi$. Since $\gamma_3>1$,
concavity and the tangent at one give $h\ge\xi$ and
$1-h\ge\zeta/\gamma_3$. The tangent to $v^{-\nu}$ at
three is $1/2+(\gamma_3/12)(3-v)$. Using
$B_x\ge2\xi\mathcal H_\mu(\xi)$ and $2\mu<1$,
\begin{align*}
 B_x&\ge2\xi(1+h+h^2)^{-\nu}\\
 &\ge \xi+\frac{\xi\gamma_3}{6}(1-h)(2+h)
 \ge \xi+\frac{28}{75}\zeta .
\end{align*}
Also $d(x,y)\le R_x+R_y\le
\xi^{-1/\gamma}+\zeta^{-1/\gamma}$, whence
\[
 d(x,y)^{-\gamma}\ge
 \frac{\zeta}{(1+(\zeta/\xi)^{1/\gamma})^\gamma}
 >\frac{16}{25}\zeta .
\]
Indeed $\zeta/\xi<1/4$ and $\gamma<4/3$, so
\[
 \begin{aligned}
 (\zeta/\xi)^{1/\gamma}&<(1/4)^{3/4}<0.36,\\
 (1+(\zeta/\xi)^{1/\gamma})^\gamma&<1.36^{4/3}<25/16 .
 \end{aligned}
\]
The numerical bounds follow by raising to the fourth
and third powers, respectively, since
$(1/4)^3<0.36^4$ and $1.36^4<(25/16)^3$.
Thus $x$ receives more than $\xi+(76/75)\zeta>1$.
All cases contradict feasibility, proving~\eqref{eq:inside}.
\qed

\Needspace{7\baselineskip}
\subsection{Moving a client to the circle}\label{sec:radial}

The two-client case is complete. For the remaining counts,
Lemma~\ref{lem:projection} controls distances between clients,
but moving a client to the circle can bring it closer to
an exterior station. We will rule this out in the situations
needed in Sections~\ref{sec:five} and~\ref{sec:project}.

Figure~\ref{fig:radial} shows the two distances we compare. We will
derive two necessary conditions for the dashed segment to be shorter
than the solid one, and then show that they are incompatible when
$a_w\ge1/2$.

\Needspace{4\baselineskip}
\begin{Lemma}[Radial move]\label{lem:move}
Let $s_0=0$, $\beta=1$, and let $L$ consist of $r\ge3$ clients
with $0<\|s\|\le1$ for $s\in L$. Suppose $R_w>1$ and
$L\cup\{w\}$ is feasible. For $s\in L$ write
$\varrho_s=d(s_0,s)$ and $\widehat s=s/\varrho_s$. If $d(\widehat s,w)<D=d(s,w)$, then
\begin{equation}\label{eq:move}
 1<D^2<R_w^2-\varrho_s,\qquad
 1+\varrho_s>\left(\frac{r-1}{1-a_w}\right)^{1/\gamma}.
\end{equation}
In particular $a_w\ge1/2$ rules out a decrease.
\end{Lemma}

\begin{center}
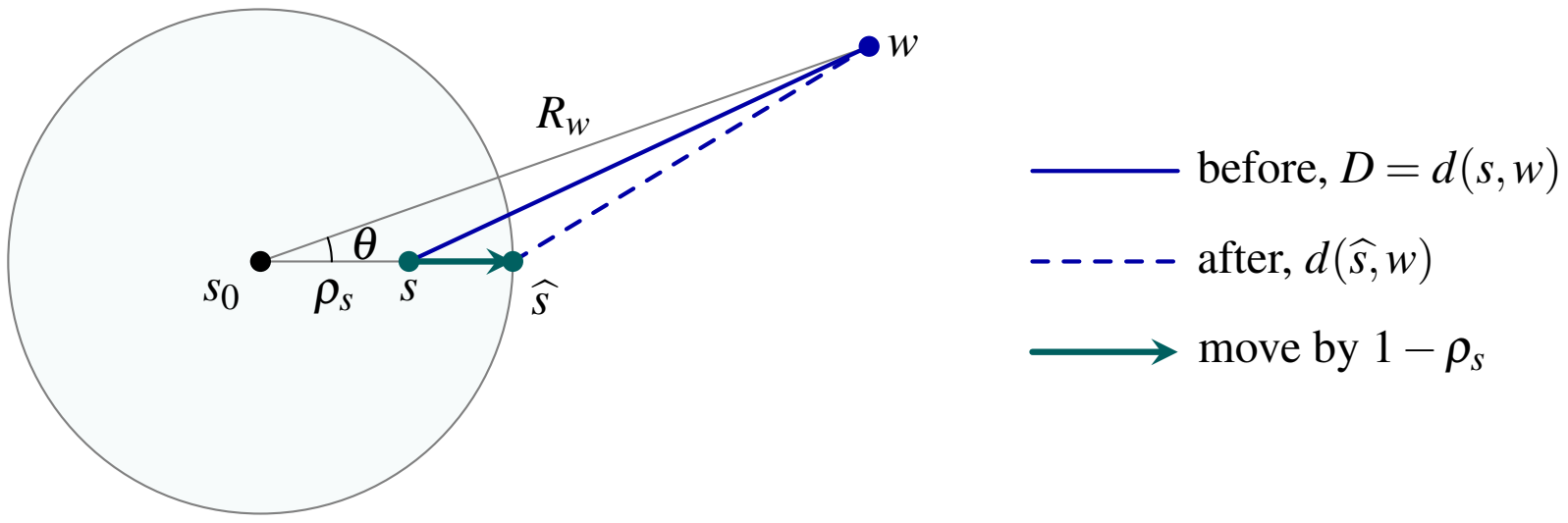

\begin{minipage}{\linewidth}
\centering
\begin{tikzpicture}[font=\small,>=stealth,line cap=round,line join=round]
 \draw[gray,fill=teal!3] (0,0) circle(1.7);
 \coordinate (s) at (1,0);
 \coordinate (hat) at (1.7,0);
 \coordinate (w) at (4.1,1.45);
 \draw[gray] (0,0)--(w) node[midway,above,black] {$R_w$};
 \draw[gray] (0,0)--(s) node[midway,below,black] {$\varrho_s$};
 \draw[teal!75!black,very thick,->] (s)--(hat);
 \draw[thick,blue!65!black] (s)--(w);
 \draw[thick,blue!65!black,dashed] (hat)--(w);
 \draw (0.48,0) arc (0:{atan(1.45/4.1)}:.48);
 \node at (.705,.12) {$\theta$};
 \fill (0,0) circle(2pt) node[below left] {$s_0$};
 \fill[teal!75!black] (s) circle(2pt) node[below,black] {$s$};
 \fill[teal!75!black] (hat) circle(2pt) node[below right,black] {$\widehat s$};
 \fill[blue!65!black] (w) circle(2pt) node[right,black] {$w$};
 \draw[blue!65!black,thick] (5.2,.61)--(6.18,.61) node[right,black] {before, $D=d(s,w)$};
 \draw[blue!65!black,thick,dashed] (5.2,0)--(6.18,0) node[right,black] {after, $d(\widehat s,w)$};
 \draw[teal!75!black,very thick,->] (5.2,-.61)--(6.18,-.61) node[right,black] {move by $1-\varrho_s$};
\end{tikzpicture}
\captionof{figure}{A possible decrease in the distance to $w$ before the energy constraints
are imposed. The angle stays fixed. Other clients are omitted.}
\label{fig:radial}
\end{minipage}
\end{center}

\begin{proof}
With $\theta$ as in Figure~\ref{fig:radial}, a decrease gives
\[
 0>d(\widehat s,w)^2-D^2
 =(1-\varrho_s)(1+\varrho_s-2R_w\cos\theta).
\]
Thus $2R_w\cos\theta>1+\varrho_s$, so feasibility and
the cosine rule give
\[
 1<D^2=R_w^2+\varrho_s^2-2R_w\varrho_s\cos\theta
 <R_w^2-\varrho_s .
\]
Each other client is within $1+\varrho_s$ of $s$.
Since $D<R_w$, the original test at $s$ gives
\[
 1>(r-1)(1+\varrho_s)^{-\gamma}+a_w,
\]
which proves the second inequality in~\eqref{eq:move}.
Together the two bounds imply
\[
 \frac{r-1}{1-a_w}<(1+\varrho_s)^\gamma
 <R_w^{2\gamma}=a_w^{-2}.
\]
If $a_w\ge1/2$, the left side is at least four and the
right side at most four, a contradiction.
\end{proof}

\Needspace{7\baselineskip}
\subsection{Five clients}\label{sec:five}

\noindent\emph{Proof of~\eqref{eq:outside} and~\eqref{eq:inside}
for five clients.} Here $\gamma>\gamma_5>4$.

\noindent\emph{Exterior receiver.}
Each client gap exceeds $\pi/3$ by
Section~\ref{sec:disk-estimates}, hence is less than
$2\pi-4\pi/3=2\pi/3$. Some client $s$ lies at angular
distance $\theta<\pi/3$ from the direction of $w$.
Then
\[
 d(s,w)^2-R_w^2
 =\varrho_s(\varrho_s-2R_w\cos\theta)<0
\]
since $\varrho_s\le1<R_w$. This client alone gives
$B_w>a_w$, proving~\eqref{eq:outside}.

\medskip
\noindent\emph{Center.}
Suppose $L\cup\{w\}$ is feasible and $a_w\ge1/2$.
Then $R_w\le2^{1/\gamma}<6/5$ since $(6/5)^4>2$.
Bernoulli's inequality gives $(1+1/\gamma)^\gamma\ge2$,
hence $R_w\le2^{1/\gamma}\le1+1/\gamma$.
Since $a_w\ge1/2$, Lemma~\ref{lem:move} applied to
each client in the original configuration shows that
no distance to $w$ decreases. By Lemma~\ref{lem:projection}
no client pair distance decreases either. Thus projecting
all clients preserves feasibility.
Each projected distance to $w$ exceeds one, so the cosine
rule gives angular separation greater than $\arccos(R_w/2)$.
The direction of $w$ therefore splits one gap into two
parts exceeding this angle. The four remaining gaps
$\alpha_j$ have mean
\[
 \pi/3<\bar\theta<\frac{2\pi-2\arccos(R_w/2)}4
 \le\pi/3+\frac5{16}(R_w-1)
 \le\pi/3+\frac5{16\gamma},
\]
since $|(\arccos(v/2))'|=1/\sqrt{4-v^2}\le5/8$
on $[1,6/5]$. The chord $2\sin(\theta/2)$ equals one at
$\pi/3$ and has derivative at most one. Projection cannot
increase $C_L$. Count both directions of each of the four
unsplit gaps and apply Jensen's inequality to the convex
function $f_\gamma$ of Lemma~\ref{lem:convex}. This gives
\[
 C_L\ge2\sum_{j=1}^4 f_\gamma(\alpha_j)
 \ge8f_\gamma(\bar\theta)
 \ge8(1+5/(16\gamma))^{-\gamma}
 \ge8(1-5/16)=11/2.
\]
The last bound uses the tangent at zero to
$(1+v)^{-\gamma}$. This contradicts $C_L<5$.
Applying $a_w<1/2$ to $x$ and $y$ proves~\eqref{eq:inside}.
\qed

\Needspace{7\baselineskip}
\subsection{Three or four clients}\label{sec:middle}

Keep the notation of Section~\ref{sec:receivers} and put
$k=r+1$ for $r=3,4$. On the circle Lemma~\ref{lem:energy}
would give total energy at least $kF_k(\gamma)\ge k$.
Moving $w$ onto it may destroy feasibility. Instead add
$B_w/a_w$ to the clients' total $C_L+B_w<r$ at the actual
positions. A lower bound of $k$ on this weighted sum
forces $B_w>a_w$. To test the center we will need the
bound for two exterior stations in turn.

\Needspace{4\baselineskip}
\begin{Lemma}[Weighted sum]\label{lem:weighted}
Let $r=r(\gamma)\in\{3,4\}$, $k=r+1$ and $2\le\gamma\le\gamma_k$.
Take $s_0=0$, $\beta=1$, and let $L$ consist of $r$ clients
with $0<\|s\|\le1$ for $s\in L$.
With the notation of Section~\ref{sec:receivers}, if
$L\cup\{w\}$ is feasible, $R_w>1$ and
$B_w<a_w/(1-a_w)$, then
\begin{equation}\label{eq:weighted}
 C_L+(1+R_w^\gamma) B_w\ge k.
\end{equation}
\end{Lemma}

The factor $1+R_w^\gamma$ counts the contribution of the
pair $\{s,w\}$ once at $s$ and once at $w$ in units of
$a_w=R_w^{-\gamma}$. The hypothesis on $B_w$ is automatic
when $a_w\ge1/2$, since feasibility gives $B_w<1$.
For a more distant $w$ it limits how close a client can be
to $w$. This is the extra information we will need for
radial projection. When $r=4$,
Corollary~\ref{cor:r:complete} and Proposition~\ref{prop:star}
give $\gamma>\gamma_4>5/2$, as required in
Lemma~\ref{lem:pair}. We first deduce the two receiver
comparisons from Lemma~\ref{lem:weighted}, then prove it in
Sections~\ref{sec:project}--\ref{sec:pair-sum}.

\Needspace{7\baselineskip}
\subsubsection{Deducing the receiver tests}\label{sec:compare}

\noindent\emph{Proof of~\eqref{eq:outside} and~\eqref{eq:inside}
for three or four clients assuming Lemma~\ref{lem:weighted}.}
We first treat its exponent range.

\noindent\emph{Exterior receiver.}
If $B_w<a_w$, then $B_w<a_w/(1-a_w)$, so
\[
 r+1\le (C_L+B_w)+B_w/a_w<r+1
\]
by~\eqref{eq:weighted} and feasibility. This proves
\eqref{eq:outside}.

\medskip
\noindent\emph{Center.}
Suppose $L\cup\{x,y\}$ is feasible and $a_x+a_y\ge1$.
Relabel so that $a_x\ge1/2$. By~\eqref{eq:feas},
$B_x<1\le a_x/(1-a_x)$. Applying
Lemma~\ref{lem:weighted} to $L\cup\{x\}$ gives
\[
 B_x/a_x\ge r+1-C_L-B_x>1+B_y .
\]
Thus
\[
 B_y<B_x/a_x-1<(1-a_x)/a_x\le a_y/(1-a_y).
\]
The last step uses $1-a_x\le a_y$. The lemma therefore
applies also to $L\cup\{y\}$ and gives $B_y/a_y>1+B_x$.
Multiplying by $a_x,a_y$ respectively and adding gives
\[
 a_x+a_y < (1-a_y)B_x+(1-a_x)B_y
 <2-a_x-a_y\le1 ,
\]
since $B_x,B_y<1$. This proves~\eqref{eq:inside}.

\medskip
\noindent\emph{Remaining range.}
By~\eqref{eq:roots} and Corollary~\ref{cor:r:complete}
only $r=3$ with $\gamma<2$ remains. By
Section~\ref{sec:receivers}, a violation of
\eqref{eq:outside} would persist at exponent two.
Since $r(2)=3$, this contradicts the case just deduced
from Lemma~\ref{lem:weighted}.
At the original exponent, Section~\ref{sec:disk-estimates}
and Lemma~\ref{lem:Fk:properties}(b) give
$C_L\ge3F_3(\gamma)\ge3F_3(2)=2$.
Hence~\eqref{eq:outside} and~\eqref{eq:feas} give
$a_x+a_y\le B_x+B_y<3-C_L\le1$.
This completes the deduction from Lemma~\ref{lem:weighted}.
\qed

\Needspace{7\baselineskip}
\subsubsection{Projecting the clients}\label{sec:project}

To prove Lemma~\ref{lem:weighted}, we first show that
$d(\widehat s,w)\ge d(s,w)$ for every $s\in L$.
We apply Lemma~\ref{lem:move} to each client in the
original configuration, keeping $w$ fixed.
Suppose projection shortens $D=d(s,w)$ for some client
$s$. Write $a=a_w$, $R=R_w$. Lemma~\ref{lem:move} gives
$0<a<1/2$ and~\eqref{eq:move}. We bound the contribution
of $s$ to $B_w/a$ and show that the other clients supply
the balance needed to contradict $B_w/a<1/(1-a)$. Put
\[
 \kappa=2/\gamma\in(0,1],\quad M_*=(r-1)/(1-a),\quad
 \lambda=\begin{cases}2a,&r=3,\\(2+2a)/3,&r=4.\end{cases}
\]
In both cases $0<\lambda<1$. We need a linear lower
bound for $\sqrt{M_*}-1$ when $M_*<4$. For $r=3$ use
the tangent at $a=1/2$. For $r=4$ the tangent at $a=1/4$
is $(2+4a)/3$. We use the smaller $(2+2a)/3$ so that
$1-\lambda=(1-2a)/3$ in the deficit estimate of Claim~3.

\medskip
\noindent\emph{Claim 1.} $\varrho_s\ge\lambda(2^\kappa-1)$.
By~\eqref{eq:move}, $\varrho_s>M_*^{1/\gamma}-1$,
which suffices if $M_*\ge4$. Otherwise $1<\sqrt{M_*}<2$.
Concavity of $v^\kappa$ on $[1,2]$ gives
\[
 M_*^{1/\gamma}-1\ge(\sqrt{M_*}-1)(2^\kappa-1).
\]
The convex function $\sqrt{r-1}(1-v)^{-1/2}-1$ has tangent
$2v$ at $1/2$ for $r=3$ and $(2+4v)/3$ at $1/4$ for $r=4$.
At $v=a$ this gives $\sqrt{M_*}-1\ge\lambda$. \qed

\medskip
\noindent\emph{Claim 2.} $(R/D)^\gamma>1/(1-\lambda a)$.
For $J(v)=1-(1-v)^\kappa$,
$J''(v)=\kappa(1-\kappa)(1-v)^{\kappa-2}\ge0$ on $[0,1/2]$.
Its chord there and $2a\le(2a)^\kappa$ give
\begin{align*}
 J(\lambda a)&\le 2\lambda a(1-2^{-\kappa})\\
 &\le\lambda a^\kappa(2^\kappa-1)
 \le\varrho_s a^\kappa .
\end{align*}
Since $R^{-2}=a^\kappa$,~\eqref{eq:move} gives
$D^2/R^2<1-\varrho_s a^\kappa\le(1-\lambda a)^\kappa$.
Raise to $-1/\kappa$ to obtain the claim. \qed

\medskip
\noindent\emph{Claim 3.} The other clients cover the deficit.
Put $v=a/(1-a)\in(0,1)$. The deficit is at most
\[
 \frac1{1-a}-\frac1{1-\lambda a}
 \le\frac{a(1-\lambda)}{(1-a)^2}
 =\begin{cases}v(1-v),&r=3,\\ v(1-v)/3,&r=4.\end{cases}
\]
These bounds are at most $1/4$ and $1/12$, respectively.
Each other client $t\in L$ has $d(t,w)\le R+1<2R$ and contributes
more than $2^{-\gamma}$ to $B_w/a$. For $r=3$ their sum
exceeds $2/8=1/4$ since $\gamma\le\gamma_4<3$.
For $r=4$ it exceeds $3/32>1/12$ since $\gamma\le\gamma_5<5$.
With Claim~2 this gives $B_w/a>1/(1-a)$, a contradiction.
\qed

\medskip
\noindent\emph{Claim 4.} It suffices to prove~\eqref{eq:weighted}
on the circle.
Thus no client distance to $w$ decreases. By
Lemma~\ref{lem:projection} no client pair distance decreases
either. Projecting all clients preserves feasibility and
can only lower or preserve $C_L$ and $B_w$, with $R_w$
unchanged. Write $\widehat B_w$ for the new value and $D$
for any projected distance to $w$. Then $D>1$ and
\[
 D^{-\gamma}\le\widehat B_w\le B_w
 <a_w/(1-a_w)=1/(R_w^\gamma-1),
\]
so $D^\gamma>R_w^\gamma-1$. We now write $L$ for the
projected set. \qed

\Needspace{7\baselineskip}
\subsubsection{Common tangents for both types of pairs}\label{sec:angles}

We seek the lower bound $k$ in~\eqref{eq:weighted}.
At exponent $\gamma_k$ the regular $k$-gon gives exactly
$kF_k(\gamma_k)=k$. This suggests using tangents at
$\gamma_k$ for the whole range of $\gamma$. Each client
pair contributes $2D^{-\gamma}$ and a pair involving $w$
contributes $(1+R_w^\gamma)D^{-\gamma}$. We need the
same affine lower bounds in the angle for both weights.

In the exponent range of Lemma~\ref{lem:weighted},
take $\mathcal R=1$ for a client pair and $\mathcal R=R_w$
for a pair involving $w$. For $u\ge1$ define
\[
 D(u,\theta)=\sqrt{1+u^2-2u\cos\theta}.
\]
Write $D=D(\mathcal R,\theta)$. For $D>0$ put
$\mathcal W(\mathcal R,\theta)=(1+\mathcal R^\gamma)/D^\gamma$.
For $j=1,2$ set
\begin{align*}
 \theta_j&=2\pi j/k,& A_j&=2f_{\gamma_k}(\theta_j),\\
 b_j&=\tfrac{\gamma_k}{2}A_j\cot(\theta_j/2),&
 T_j(\theta)&=A_j+b_j(\theta_j-\theta).
\end{align*}
Here $\theta_j$ is the arc to the $j$th successor in a regular
$k$-gon. By the derivative in the proof of Lemma~\ref{lem:convex},
$2f_{\gamma_k}'(\theta_j)=-b_j$, so $T_j$ is tangent to
$2f_{\gamma_k}$ at $\theta_j$ as in Figure~\ref{fig:tangent}. Since $k=4,5$, $0<\theta_j\le\pi$,
so $b_j\ge0$. The difficulty is to retain these same tangents as the
radius changes. We will reduce the test to two endpoint radii.

For each step size the arc lengths have fixed sum, so
the linear corrections to the tangent heights cancel
(Section~\ref{sec:pair-sum}). We prove the following
pair inequality in Appendix~\ref{sec:pair}.

\Needspace{4\baselineskip}
\begin{Lemma}[Pair inequality]\label{lem:pair}
Let $k=4$, $2\le\gamma\le\gamma_4$, or $k=5$, $5/2\le\gamma\le\gamma_5$.
For $\mathcal R\ge1$ and $0\le\theta\le2\pi$, if
\begin{equation}\label{eq:threshold}
 D>1,\qquad D^\gamma>\mathcal R^\gamma-1 ,
\end{equation}
then $\mathcal W(\mathcal R,\theta)\ge T_j(\theta)$ for $j=1,2$.
\end{Lemma}

\begin{center}
\begin{minipage}{\linewidth}
\centering
\begin{tikzpicture}[font=\small,>=stealth,line cap=round,line join=round]
 \begin{scope}[x=.061cm,y=1.72cm]
  \draw[->] (55,0)--(188,0) node[right] {$\theta$};
  \draw[->] (55,0)--(55,2.24);
  \foreach \ang/\lab in {60/{\pi/3},90/{\theta_1=\pi/2},180/{\theta_2=\pi}}{
   \draw[gray!55,densely dotted] (\ang,0)--(\ang,2.05);
   \draw (\ang,0)--(\ang,-.045) node[below,black] {$\lab$};
  }
  \foreach \height in {1,2}{\draw (54,\height)--(55,\height) node[left=2pt] {$\height$};}
  \draw[thick,teal!75!black,domain=60:180,samples=90,smooth]
    plot (\x,{2/(2*sin(\x/2))^\squarePlotExponent});
  \draw[thick,blue!65!black,dashed,domain=60:180,samples=90,smooth]
    plot (\x,{(1+1.25^\squarePlotExponent)/(1+1.25^2-2.5*cos(\x))^(\squarePlotExponent/2)});
  \draw[red!70!black,thick] (60,{\squarePlotHeight+\squarePlotSlope*pi/6})--({90+180*\squarePlotHeight/(\squarePlotSlope*pi)},0);
  \draw[red!70!black,thick] (60,{2^(1-\squarePlotExponent)})--(180,{2^(1-\squarePlotExponent)});
  \fill (90,\squarePlotHeight) circle(1.6pt);
  \fill (180,{2^(1-\squarePlotExponent)}) circle(1.6pt);
  \node[text=black] at (76,.77) {$T_1$};
  \node[text=black] at (157,.18) {$T_2$};
 \end{scope}
 \draw[teal!75!black,thick] (11.9,2.86)--(12.56,2.86) node[right,black] {$2f_{\gamma_4}$};
 \draw[blue!65!black,thick,dashed] (11.9,2.17)--(12.56,2.17) node[right,black] {$\mathcal W(5/4,\theta)$};
 \draw[red!70!black,thick] (11.9,1.48)--(12.56,1.48) node[right,black] {tangents};
\end{tikzpicture}

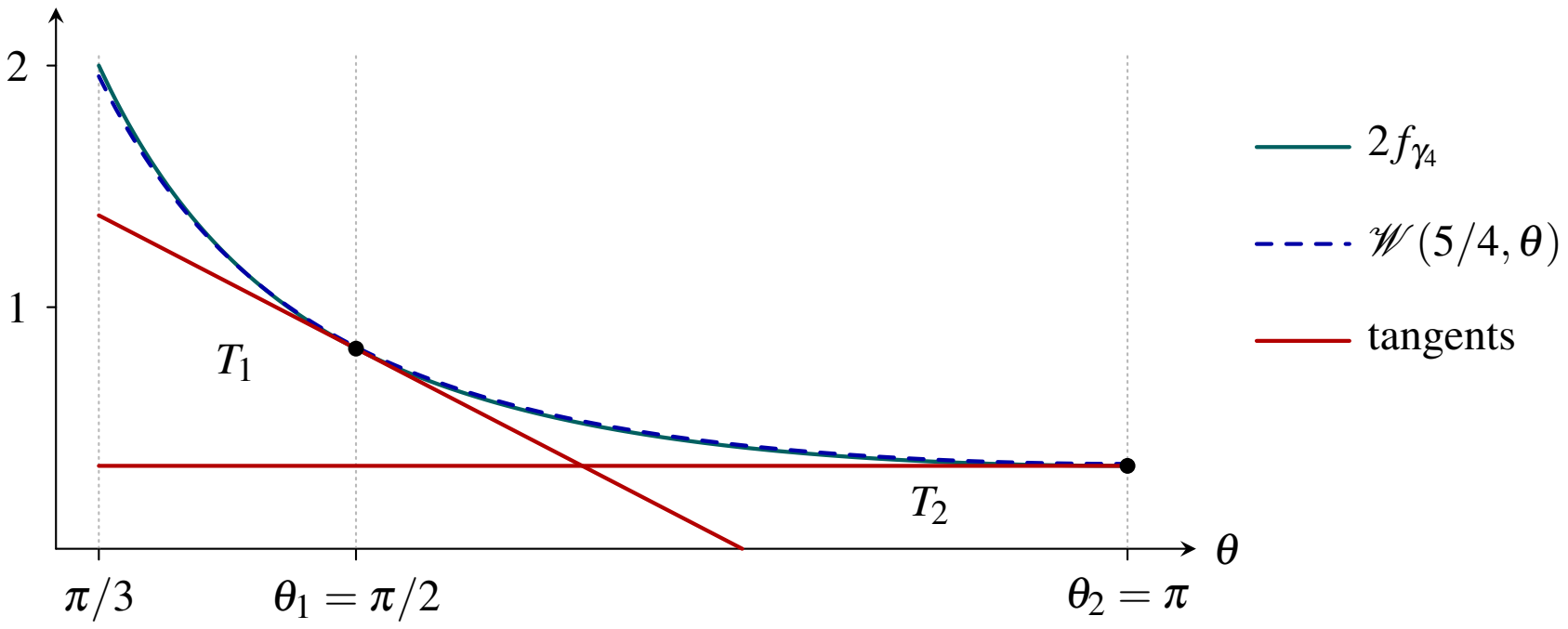
\captionof{figure}{For $k=4$ and $\gamma=\gamma_4$, each tangent touches the
unit-radius curve. The dashed curve uses a larger radius. On this interval
$D^2\ge1+(5/4)^2-5/4>1$ for the dashed curve and $(5/4)^{\gamma_4}<(5/4)^3<2$.}
\label{fig:tangent}
\end{minipage}
\end{center}

\Needspace{7\baselineskip}
\subsubsection{Summing the pair inequality}\label{sec:pair-sum}

\begin{proof}[Proof of Lemma~\ref{lem:weighted} assuming
Lemma~\ref{lem:pair}]
By Section~\ref{sec:project} we may work after projection.
Pairs with $w$ satisfy~\eqref{eq:threshold} by that section.
For client pairs $\mathcal R=1$ and $D>1$, so both
conditions hold as well. Directions are distinct, since
coincidence would give $D^\gamma=(\mathcal R-1)^\gamma
\le\mathcal R^\gamma-1$ by superadditivity of the power
$\gamma\ge2$ on nonnegative numbers.

Index the projected clients and $w$ in cyclic order.
For $j=1,2$ let $\theta_{i,j}$ be the counterclockwise
angle from direction $i$ to its $j$th successor. Let $W_j$
sum $\mathcal W$ over these $k$ arcs. The angles sum to
$2\pi j=k\theta_j$ by~\eqref{eq:delta:sum}, so
Lemma~\ref{lem:pair} gives
\[
 W_j\ge\sum_i T_j(\theta_{i,j})
 =kA_j+b_j\Bigl(k\theta_j-\sum_i\theta_{i,j}\Bigr)=kA_j .
\]
Write $L$ for the projected clients, $S'=L\cup\{w\}$ and
$\binom{S'}{2}$ for the set of unordered pairs in $S'$.
Reversing an arc preserves $\mathcal W$ because
$D$ depends on the angle only through its cosine.
When $k=5$, exactly one orientation of each pair has step
one or two. When $k=4$, step one counts adjacent pairs once
and step two counts opposite pairs twice. Thus, with
$c_4=1/2$ and $c_5=1$,
\begin{align*}
 C_L+(1+R_w^\gamma)B_w
 &=\sum_{\{s,t\}\in\binom{S'}{2}}
    \frac{\|s\|^\gamma+\|t\|^\gamma}{d(s,t)^\gamma}\\
 &=W_1+c_kW_2\\
 &\ge k(A_1+c_kA_2)=kF_k(\gamma_k)=k .
\end{align*}
The same multiplicities give the penultimate equality.
The sum before projection is at least this large.
\end{proof}

\begin{proof}[Completion of Lemma~\ref{lem:exclude}
and Theorem~\ref{thm:exact}]
Appendix~\ref{sec:pair} proves Lemma~\ref{lem:pair},
completing Lemma~\ref{lem:weighted}. Hence
Section~\ref{sec:compare} gives~\eqref{eq:outside}
and~\eqref{eq:inside} for $r=3,4$, including $\gamma<2$
when $r=3$. Sections~\ref{sec:two} and~\ref{sec:five}
cover $r=2,5$. These cases exhaust
Corollary~\ref{cor:r:complete}. Section~\ref{sec:receivers}
now gives Lemma~\ref{lem:exclude}, discharging the assumption
in Section~\ref{sec:exact-proof}.
\end{proof}

	\Needspace{4\baselineskip}
	\begin{Remark}[formal verification]\label{rem:lean}
		The star criterion of Theorem~\ref{thm:main:intro} and the
		exact maximum in Theorem~\ref{thm:exact} have been proved
		in Lean~4 with Mathlib. For every $\gamma>0$, the
		formalization proves that the maxima $u(\gamma)$ and
		$r(\gamma)$ exist and are equal. It also proves the
		threshold test~\eqref{eq:threshold:crit}, the four cases
		in Corollary~\ref{cor:r:complete}, the energy
		inequality~\eqref{eq:energy}, parts~(a) and~(b) of
		Theorem~\ref{thm:sigma} and Lemma~\ref{lem:exclude}.

		For Theorem~\ref{thm:batch-duration}, the formalization
		proves the bounds $\chi_f\le T\le\min\{B,\rho_N\chi_f\}$,
		the sharpness of $\rho_N$ for every $N\ge2$ and the
		necessary conditions for equality when $N$ is odd.
		For the ranges of $N$ and $\gamma$ stated in the theorem,
		it also constructs collinear placements and maximal
		schedules attaining $T=B=\rho_N\chi_f$. The argument in
		Section~\ref{subsec:two-orders} that a fixed priority
		order produces these schedules has not been formalized.

		Claude Fable and Codex separately translated the definitions
		and statements into Lean. Claude Fable proved the eleven
		results in its formulation. Codex proved in Lean that the
		corresponding definitions agree under the stated hypotheses
		and used this agreement to transfer all eleven results to
		its formulation. Some formal proofs differ from the
		arguments given here. The accompanying supplementary
		material contains the Lean sources and build instructions.
	\end{Remark}

\Needspace{7\baselineskip}
\section{Near equality and extremal placements}\label{sec:examples}

We first show how close the exterior comparison can be to
equality. A seven-station example then illustrates the role
of $z$ in the ring construction. Finally we determine the
entire edge list of a second construction. Deleting stations
from it gives the realizability criterion in
Corollary~\ref{cor:prescribed}.

\Needspace{7\baselineskip}
\subsection{Near equality at the exterior receiver}\label{sec:tight}

\begin{Example}[Near equality at every threshold]\label{ex:tight}
For $k=3,4,5$ there are feasible extensions of $r=k-1$
clients by one exterior station $w$ with $\gamma$ approaching
$\gamma_k$ from below and $B_w-a_w\to0$.
\end{Example}
\begin{proof}
Start at $\gamma_k$ with $\cU_k$. Leave $k-1$ clients fixed
and move $(1,0)$ to $w=(1+1/j,0)$, $j\ge1$.
Each squared distance to a fixed vertex has derivative
$2R_w-2\cos\theta>0$ for $R_w\ge1$ since directions
differ. At every receiver at least one term decreases
and none increases. Thus all energies, originally one,
become strictly less than one.

For each $j$, continuity of the finitely many tests
allows us to choose a positive exponent
$\gamma^{(j)}\in(\gamma_k-1/j,\gamma_k)$ preserving
feasibility. For $k>3$ also require
$\gamma^{(j)}>\gamma_{k-1}$. Then
$r(\gamma^{(j)})=k-1$ by Corollary~\ref{cor:r:complete}.
As $j\to\infty$, $R_w\to1$ and $\gamma^{(j)}\to\gamma_k$,
so $B_w$ and $a_w$ both tend to one.
\end{proof}

\Needspace{7\baselineskip}
\subsection{A seven-station example}\label{sec:seven}

For $\gamma=4$ we have $r=4$. Thus seven is the first order at
which the degree can exceed the largest star value. We use the
ring construction with just one distant station and put $z$ on
the ray of a client. The extra pair this creates will explain
why the independent set omits $z$.

\Needspace{4\baselineskip}
\begin{Example}\label{ex:seven}
Take $\gamma=4$, $\beta=1$, $s_0=(0,0)$,
$L=\mathcal U_4=\{s_1,s_2,s_3,s_4\}$ in counterclockwise order from
$s_1=(1,0)$, $P=\{p_1\}$ with $p_1=(10,0)$ and
$z=(R,0)$ with $R=(20000/19999)^{1/4}$. Then
\begin{align*}
 \mathcal E&=\{\{s_0,s\}:s\in L\}\\
 &\quad{}\cup\big\{\{s_1,z\},\{s_0,p_1,z\}\big\},\\
 \sigma(H)&=\Sigma_4(7)=9/2 .
\end{align*}
\end{Example}

\begin{proof}
Use Steps~5--7 of Section~\ref{sec:ring} with $m=1$,
$\rho=10$ and $R=(1-10^{-4}/2)^{-1/4}$.
Here $F_4(4)=9/16$, $\varepsilon=7/16$ and $C_1=0$,
so~\eqref{eq:radius} holds by $8^4>2$ and
$9^4>\max\{16/7,4\}$. This gives the hub pairs and
the triple. Also $\{s_1,z\}$ is an edge since $0<R-1<1$.

No further edge can contain $s_0$. It would have to
avoid all clients and lie in the listed minimal triple.
Without $s_0$, a set avoiding $\{s_1,z\}$ lies in
$L\cup P$ or $(L-\{s_1\})\cup\{z,p_1\}$. The first is
feasible by Step~6. In the second, replacing $s_1$ by $z$
increases the three distances to the remaining clients,
and every distance to $p_1$ exceeds eight. Each of the four
inner receivers gets at most $9/16+8^{-4}<1$ and $p_1$
gets at most $4\cdot8^{-4}<1$. This proves completeness.

Since $r(4)=4$, Step~7 and Theorem~\ref{thm:exact} give
$9/2\le\Delta'_{s_0}\le\sigma(H)\le\Sigma_4(7)=9/2$.
\end{proof}

\Needspace{7\baselineskip}
\subsection{Attainment of the two separate maxima}\label{sec:attain}

We now maximize $\Delta'$ and $\Delta''$ separately at the same
$\gamma,N$, allowing the placement to vary. We give a construction with a complete edge list
so that we can also determine what survives deletion of the
clients.

\Needspace{4\baselineskip}
\begin{Corollary}\label{cor:local}
For $\gamma>0$ and $N\ge2$, over the same networks as in
Definition~\ref{def:Sigma}, the separate maxima of $\Delta'$ and $\Delta''$
are $\Sigma_\gamma(N)$ and $N/2$, respectively.
\end{Corollary}
\noindent\emph{Proof of Corollary~\ref{cor:local}.}
Write $r=r(\gamma)$. We have $\Delta'\le\sigma(H)\le\Sigma_\gamma(N)$.
For $N\le r+1$, $N=r+2$ and $N\ge r+3$, respectively,
Steps~8, 9 and~7 of Section~\ref{sec:sigma} attain
$\Sigma_\gamma(N)$ at the hub in $\Delta'$.
Step~3 gives $\Delta''\le N/2$.

It remains to attain $N/2$ in $\Delta''$. Claims~1--4
give a construction with a complete edge list. Claim~5
deletes the clients to obtain the required line. The same
edge list will also prove Corollary~\ref{cor:prescribed}.

\Needspace{7\baselineskip}
\subsubsection{A realization with a prescribed edge list}

For a complete edge list, shrink the regular star and
place the distant stations on one ray. Put $s_0=0$,
$\beta=1$, $k=\min\{N-1,r\}$ and
\[
 \varrho=\left(\frac{1+F_k(\gamma)}2\right)^{1/\gamma},
 \qquad L=\{s_j=\varrho u_j:1\le j\le k\},
\]
where $\cU_k=\{u_1,\ldots,u_k\}$ starts at $(1,0)$.

\noindent\emph{Claim 1.} The star alone attains $\Delta'=k$
for $N=k+1$.
By restriction of a largest star and Theorem~\ref{thm:main:intro},
$F_k(\gamma)<1$. Thus $0<\varrho<1$ and the energy at each
client from the others is $2F_k(\gamma)/(1+F_k(\gamma))<1$.
The star test gives $K_{1,k}$, with local values $(k,1)$
at the hub and $(1,1)$ at each leaf. \qed

\medskip
For $N\ge r+2$ we have $k=r$. Put $z$ on the ray of $s_1$
so it can replace $s_1$ but conflicts with it. When $P$
is nonempty even its farthest station must complete a
forbidden triple with $s_0,z$. For $m=N-r-2\ge0$ put
\begin{align*}
 \varepsilon&=\frac{1-F_k(\gamma)}{1+F_k(\gamma)},\\
 \rho_{\rm line}&=2+(2N/\varepsilon)^{1/\gamma},\\
 P&=\{p_j=(-j\rho_{\rm line},0):1\le j\le m\}.
\end{align*}
The clients have radius $\varrho$ and consecutive sites
on the negative ray have spacing $\rho_{\rm line}$.
Here the forbidden radius is one. Write $R$ for the
distance to the auxiliary station and put $z=(R,0)$ with
\[
 R=1+\begin{cases}
 \varrho/2,&m=0,\\
 \min\{\varrho/2,\ (1-\tfrac12(m\rho_{\rm line})^{-\gamma})^{-1/\gamma}-1\},&m\ge1 .
 \end{cases}
\]
All distances from $s_0$ to $P$ exceed two, and
$1<R\le1+\varrho/2$ since $0<(m\rho_{\rm line})^{-\gamma}<1$ when $m\ge1$.

\noindent\emph{Claim 2.} The following sets are edges.
\begin{equation}\label{eq:edges}
 \{s_0,s_j\}\ (1\le j\le r),\qquad \{z,s_1\},\qquad
 \{s_0,z,p_j\}\ (1\le j\le m).
\end{equation}
The hub pairs persist by restriction and
$0<R-\varrho\le1-\varrho/2<1$. For each $p_j$ present,
the three distances $R,j\rho_{\rm line},R+j\rho_{\rm line}$
exceed one. Yet by the choice of $R$,
\[
 E(\{z,p_j\},s_0)=R^{-\gamma}+(j\rho_{\rm line})^{-\gamma}
 \ge1+\tfrac12(m\rho_{\rm line})^{-\gamma}>1,
\]
proving minimality. \qed

\medskip
\noindent\emph{Claim 3.} The list is complete.
According as a set contains neither of $s_0,z$, only $z$,
only $s_0$ or both, avoiding~\eqref{eq:edges} forces
containment in the respective set
\[
 L\cup P,\quad (L-\{s_1\})\cup\{z\}\cup P,\quad
 \{s_0\}\cup P,\quad \{s_0,z\}.
\]
The last is feasible since $R>1$. Before adding $P$, the
first three have energies at most $1-\varepsilon$ by
Claim~1, since moving $s_1$ out to $z$ increases squared
distances to other clients
($2v-2\varrho\cos\theta\ge0$ for $v\ge\varrho$).
Every distance involving $P$ exceeds $\rho_{\rm line}-2$
by spacing and $R<2$. The added energy at each old
receiver and total energy at each new one are less than
$N(\rho_{\rm line}-2)^{-\gamma}=\varepsilon/2$.
Thus all four sets are feasible, including when $m=0$.
\qed

\medskip
\Needspace{15\baselineskip}
\noindent\emph{Claim 4.} The two local values are as follows, with the last row present
only for $m\ge1$.
\[
 \begin{array}{lcc}
 \toprule
 i&\Delta'_i&\Delta''_i\\ \midrule
 s_0&r+m/2&1+m/2\\
 z&1+m/2&1+m/2\\
 s_1&2&1\\
 s_j\ (2\le j\le r)&1&1\\
 p_j&1&3/2\\
 \bottomrule
 \end{array}
\]

\noindent\emph{Proof.}
By~\eqref{eq:edges}, $s_0,z$ have $r,1$ pair neighbors,
respectively. In $\Delta'_i$ use all of them with $P$
by Claim~3. For $m\ge1$, adding the other endpoint would
gain $1/2$ but lose $s_1$ of weight one. In $\Delta''_i$
pair neighbors are excluded. Taking $P$ gives $1+m/2$,
while taking the other endpoint when $m\ge1$ excludes
$P$ and gives $3/2\le1+m/2$. When $m=0$ the endpoints
are nonneighbors and $\Delta''_i=1$.

At $s_1$ the independent pair $s_0,z$ gives $(2,1)$,
and each remaining client sees only $s_0$, giving $(1,1)$.
Each $p_j$ sees two half weights, usable together only
without $p_j$, giving $(1,3/2)$. Thus for $r\ge2$,
$\Delta'=r+m/2=(N+r-2)/2$ and $\Delta''=1+m/2$.
\qed

\Needspace{7\baselineskip}
\subsubsection{Concluding Corollary~\ref{cor:local} on a line}

\noindent\emph{Claim 5.} A line attains $\Delta''=N/2$.
For target order $N\ge2$, start with $N_0=N+r$ stations
in the preceding construction. Thus $m=N_0-r-2=N-2$
and $\rho_{\rm line}=2+(2N_0/\varepsilon)^{1/\gamma}$.
Delete the $r$ clients. By Lemma~\ref{lem:restrict} the
$N$ collinear stations $s_0,z,p_1,\ldots,p_m$ retain
precisely the triples $\{s_0,z,p_j\}$. For $m=0$ both
stations are isolated and $(\Delta',\Delta'')=(0,1)$.
Otherwise each $p_j$ has weight $1/2$ at $s_0$, and
$\{s_0\}\cup P$ is independent. Hence
\[
 N/2=1+m/2\le\Delta''_{s_0}\le\Delta''\le N/2
\]
by Step~3 of Section~\ref{sec:sigma}. This completes
Corollary~\ref{cor:local}. \qed

For $m\ge1$ all $m+1$ neighbors of either endpoint can be
used together without it, while each $p_j$ has just two
half-weight neighbors. Thus $\Delta'=(m+1)/2$.
For every $N\ge2$ the line has $s(H)=0$ yet
$\sigma(H)=N/2$, already $11/2$ at $N=11$ for every
$\gamma>0$.

\subsubsection{Which interference patterns can be realized?}
We now ask which lists of pair and triple constraints can
be implemented by placing the stations. The same exclusion
lemma that gives the exact maximum decides this question
for the following family.

Suppose a hub $h$ conflicts individually with $k$ stations
$s_1,\ldots,s_k$. There is also a station $z$ and a group
of $m$ further stations $p_1,\ldots,p_m$. The hub can
transmit with $z$ alone or with all the $p_j$ together,
but simultaneous transmission by $h$, $z$ and any one
of the $p_j$ is forbidden. We require that all stations
other than the hub be able to transmit together.

For integers $k\ge0$ and $m\ge1$, take the distinct
vertices $h,z$, $s_1,\ldots,s_k$ and $p_1,\ldots,p_m$.
Let $H_{k,m}$ have these vertices and exactly the edges
\[
 \{h,s_i\}\quad(1\le i\le k),\qquad
 \{h,z,p_j\}\quad(1\le j\le m).
\]
In the terminology of \cite[Corollary~9]{Ganesan:TIT:2021},
a $\beta$-star is a family of edges in which every two
distinct edges intersect in the same singleton. The name
is independent of the reception threshold. For $k\ge1$,
$H_{k,1}$ is such a star with common vertex $h$ and
known interference degree $k+1$. For $m>1$ two triples
share both $h$ and $z$.

\begin{Corollary}\label{cor:prescribed}
For every $\gamma>0$ and all integers $k\ge0$, $m\ge1$,
the hypergraph $H_{k,m}$ is realizable at exponent
$\gamma$ if and only if
\[
 k\le r(\gamma)-1.
\]
\end{Corollary}

\begin{proof}
Write $r=r(\gamma)$. For $k\ge r$, restrict to $h$,
any $r$ leaves, $z$ and $p_1$. After normalization the
leaves are in the unit disk about $h$, while $z,p_1$
are outside. All nonhub stations are feasible together.
Lemma~\ref{lem:exclude} therefore implies that
$\{h,z,p_1\}$ is feasible, a contradiction.

Conversely, start with the realization of~\eqref{eq:edges}
on $r+m+2$ stations. Delete $s_1$, which removes both
its spoke and the pair $\{z,s_1\}$. By
Lemma~\ref{lem:restrict}, the resulting hypergraph is
$H_{r-1,m}$ after relabeling. Further leaf deletions
give every $H_{k,m}$ with $k<r$.
\end{proof}

Section~\ref{sec:exact} showed why excluding $H_{r,1}$
suffices for Theorem~\ref{thm:exact} at every order.

With one fewer leaf, $H_{r-1,m}$ has $s(H_{r-1,m})=r-1$ and
$N=r+m+1$. All nonhub stations together give the hub
\[
 (r-1)+(m+1)/2=(N+r-2)/2=\Sigma_\gamma(N).
\]
At $\gamma=4$ at most three spokes are possible for
any $m\ge1$. In $H_{3,5}$ the nine nonhub stations
with unit demand can all transmit together. With the
hub idle its row gives $3+6/2=6=\Sigma_4(10)$ even
without a four-leaf star.

\Needspace{7\baselineskip}
\section{Scheduling and station placement}\label{sec:implications}

The two extremal results answer different design questions.
Given the number of stations, Theorem~\ref{thm:exact} bounds
the loss in using a sufficient scheduling test. Given a disk
of the pairwise conflict radius, Theorem~\ref{thm:main:intro}
decides how many stations one can place in it for simultaneous
service. We first give explicit demands that attain the
worst ratio.

\Needspace{7\baselineskip}
\subsection{The row bound and the duration of maximal schedules}\label{sec:schedule}

\Needspace{4\baselineskip}
\begin{Remark}[The exact factor]\label{rem:schedule}
Fix $\gamma>0$ and $N\ge2$. For every network of that order and exponent,
every $\beta>0$, and every nonzero nonnegative demand vector,
\[
 1\le\frac{B(H,\tau)}{\chi_f(H,\tau)}\le\sigma(H)\le\Sigma_\gamma(N).
\]
For each fixed network some nonzero nonnegative demand
vector satisfies $B(H,\tau)/\chi_f(H,\tau)=\sigma(H)$.
For each $\gamma,N$, some placement and demand attain
$\Sigma_\gamma(N)$ even at a prescribed $\beta>0$.
For $\mathcal P=\{\tau\ge0:\chi_f(H,\tau)\le1\}$ and
$\mathcal P_D=\{\tau\ge0:B(H,\tau)\le1\}$ this gives
\[
 \frac{1}{\sigma(H)}\mathcal P\subseteq\mathcal P_D
 \subseteq\mathcal P .
\]
The first scaling factor is best possible by homogeneity.
\end{Remark}

\begin{proof}[Proof of Remark~\ref{rem:schedule}]
Write $b_i(\tau)$ for row $i$ of~\eqref{eq:B}.
Section~\ref{subsec:sigma} gives $\chi_f\le B$ and
$B\le\sigma(H)\chi_f$ by~\eqref{eq:eta}. The last
inequality in the statement follows from
Definition~\ref{def:Sigma}, and scaling gives the inclusions.

Consider the indicator witness in the proof of
\cite[Theorem~8]{Ganesan:TIT:2021}. Choose $i,J$ attaining
$\sigma(H)$ in Definition~\ref{def:degree}. Use $I=J$ for
$\Delta'_i$ or $I=J\cup\{i\}$ for $\Delta''_i$. Then
$I$ is independent and $b_i(\mathbf1_I)=\sigma(H)\ge1$,
so $I$ is nonempty. Under demand $\mathbf1_I$, every
unfinished set is independent. Maximality serves it in full
almost everywhere. Thus every maximal schedule has
$T=\chi_f=1$ while $B=\sigma(H)$. This proves sharpness
of the first scaling factor and applies to every hypergraph
of Definition~\ref{def:degree}.

Choose a maximizing placement in Definition~\ref{def:Sigma}.
After normalization by Lemma~\ref{lem:beta:one}, dilation
by $\beta^{-1/\gamma}$ multiplies all energies by $\beta$.
The same hypergraph and indicator work at prescribed $\beta$.
\end{proof}

The row bound allows for all choices of maximal sets.
How long can a particular maximal schedule take? We use
the fixed batch convention of Section~\ref{subsec:sigma}.

\begin{Theorem}[Duration of a maximal schedule]\label{thm:batch-duration}
For $N\ge2$, put $n=N-1$ and
\[
 \rho_N:=1+\frac{\lfloor n^2/4\rfloor}{n}
 =\begin{cases}
   (N+3)/4, & N\text{ odd},\\[2pt]
   (N+3)/4-1/(4(N-1)), & N\text{ even}.
 \end{cases}
\]
For every hypergraph as in Definition~\ref{def:degree}
on $N$ vertices, every nonzero nonnegative demand vector
and every maximal schedule,
\[
 \chi_f\le T\le\min\{B,\rho_N\chi_f\}.
\]
The factor $\rho_N$ is best possible for every $N$.
A collinear placement and a fixed priority order attain
both upper bounds on the same batch for odd $N$ at every
$\gamma>0$ and for even $N$ at every $\gamma\ge2$
(Section~\ref{subsec:two-orders}).

Suppose $N$ is odd and $T=\rho_N\chi_f$. After scaling
$\chi_f$ to one, one vertex has demand one and all others
have demand $1/2$. In every optimum giving exact service,
each set used for positive time contains the unit-demand
vertex and has size $(N+1)/2$.
\end{Theorem}
\begin{proof}
For every $t<T$, maximality and feasibility of singletons give
\[
 t\le\int_0^t |A(u)|\,du\le\sum_i\tau(i).
\]
Thus $T$ is finite. Cumulative service is continuous and
there are finitely many stations, so some $i$ finishes last.
Almost everywhere before $T$, it runs or is blocked.
Integrating the row inequality for blocking sets in
Section~\ref{subsec:sigma} gives
$T\le b_i(\tau)\le B$. Optimality gives $\chi_f\le T$.

Scale $\chi_f$ to one. Write $T$ for rescaled time and
$x_i\in[0,1]$ for rescaled demands. For any independent $I$,
\[
 T\le\max_{i\in I}x_i+\sum_{i\notin I}x_i ,
\]
with empty maximum zero. Let $U_I$ be the times in $[0,T)$
when $A(u)\subseteq I$. Its complement has measure at most
$\sum_{i\notin I}x_i$. Almost everywhere on $U_I$ some
station runs and maximality serves every unfinished member
of $I$. If $I$ has no work, then $|U_I|=0$. Otherwise
choose a last finisher $i_0$ in $I$. After it finishes,
$A(u)\subseteq I$ would imply $A(u)=\varnothing$,
which occurs only on a null set before $T$. Thus $i_0$
runs almost everywhere on $U_I$, giving
$|U_I|\le x_{i_0}\le\max_{i\in I}x_i$.

In an optimum with excess service removed, select an
independent set $I$ with probability equal to the time
for which it is active. These times sum to one. Since
station $i$ receives exactly $x_i$ units of service,
$\Pr(i\in I)=x_i$. Choose $j$ with $x_j=M=\max_i x_i$.
Averaging the independent-set inequality gives
\begin{align*}
 T&\le M+\sum_i x_i(1-x_i)\\
  &=1-(1-M)^2+\frac{N-1}{4}
      -\sum_{i\ne j}(x_i-1/2)^2\\
  &\le (N+3)/4 .
\end{align*}
Equality in the final bound requires $x_j=1$ and
$x_i=1/2$ for $i\ne j$. Every set $I$ used for positive
time in the optimum then contains $j$. Its individual
bound must be tight, since the nonnegative slacks average
to zero. Thus
\[
 (N+3)/4=T=1+(N-|I|)/2 .
\]
Hence $|I|=(N+1)/2$ and $N$ is odd.
Rescaling gives the asserted bound and equality conditions
for odd $N$.

\medskip
\noindent\emph{Even orders.}
For even $N$, $n=N-1$ is odd. Keep the normalization
and random optimal state $I$, and put $U=V\setminus\{j\}$.
Since idle time could be deleted, each sampled $I$ is
nonempty. Remove a member of largest demand, preferring
$j$ in a tie, leaving $A\subseteq U$.
For $i\in U$ write $y_i=\Pr(i\in A)$. Then $y_i\le x_i$
and $\sum_{i\in U}(x_i-y_i)=1-M$, since the removed member
belongs to $U$ exactly when $j\notin I$.
The independent-set bound gives
\[
 \begin{aligned}
 T&\le\max_{i\in I}x_i+\sum_{i\notin I}x_i
    =M+\sum_{i\in U\setminus A}x_i\\
  &\le 1+C(A),\qquad C(A)=\sum_{i\in U\setminus A}y_i .
 \end{aligned}
\]
Both expressions on the first line equal
$\sum_{i\in V\setminus A}x_i$. The last step uses
$\sum_{i\in U\setminus A}(x_i-y_i)\le 1-M$.
It suffices to find one $A$ of positive probability with
$C(A)\le\lfloor n^2/4\rfloor/n$. For $n=1$, the full
set works if it occurs, and otherwise the sole marginal
is zero.

Let $n=2m-1\ge3$, $h=m-1$, $a=h/(2n)$ and
$c=\lfloor n^2/4\rfloor/n=mh/n=h/2+a$.
Suppose every supported $A$ has $C(A)>c$.
We bound $\mathbb E C-c$ from above using a supported
set of size $m$ and from below using the shortfall
$m-|A|$.
Set $e_i=y_i-1/2$, $e(B)=\sum_{i\in B}e_i$ and $s=e(U)$.
Since $\mathbb E C=\sum_i y_i(1-y_i)$,
\[
 0<\mathbb E C-c=1/(4n)-\sum_i e_i^2,
 \qquad \sum_i|e_i|<1/2
\]
by Cauchy--Schwarz. Thus $|A|\le m$, since otherwise
$C(A)<(h-1)/2+1/2<c$. As $\mathbb E|A|=n/2+s>m-1$,
some $A_0$ has size $m$. Set $t=e(U\setminus A_0)$.
Since $h/2+t=C(A_0)>c$, we have $t>a$. Also
$2t-s=e(U\setminus A_0)-e(A_0)\le\sum_i|e_i|<1/2$.
Thus $-1/(2n)=2a-1/2<s<1/2$.
Cauchy--Schwarz on the two parts gives
\[
 \sum_i e_i^2\ge t^2/h+(s-t)^2/m
 >a^2/h+(s-a)^2/m ,
\]
since the quadratic has its minimum at $hs/n<a$.
Put $P=(1/2-s)(s+1/(2n))>0$. Substitution gives
\[
 \begin{aligned}
 \mathbb E C-c
 &<\frac1{4n}-\frac{a^2}{h}-\frac{(s-a)^2}{m}\\
 &=\frac1m\left[\frac{m^2}{4n^2}-(s-a)^2\right]
 =\frac Pm .
 \end{aligned}
\]

On the other hand, write $k=m-|A|\ge0$.
For $k\ge1$, $2e(U\setminus A)-s>-1/2$, so
\[
 \begin{aligned}
 C(A)-c&=k/2+e(U\setminus A)-a\\
 &>(k-1)/2+(s+1/(2n))/2\\
 &\ge k(s+1/(2n))/2 ,
 \end{aligned}
\]
using $s+1/(2n)<1$. The last lower bound holds also at
$k=0$ by assumption. Since $\mathbb E k=1/2-s$,
averaging gives $P/2\le\mathbb E C-c<P/m\le P/2$
for $m\ge2$, a contradiction.
Thus some supported $A$ has $C(A)\le c$,
giving $T\le1+c=\rho_N$ in normalized time. This completes
the upper bound. Section~\ref{subsec:two-orders} proves
sharpness.
\end{proof}

\Needspace{7\baselineskip}
\subsection{Sharpness of the row bound on stars}\label{subsec:stars}

\begin{Corollary}\label{cor:stars}
Every star $K_{1,k}$ realizable at $\gamma$ satisfies
\[
 \eta(K_{1,k})=k\le r(\gamma),\qquad
 \rho_{\rm max}(K_{1,k})=1 .
\]
The largest row factor is attained by $\cU_{r(\gamma)}$
with its center at threshold one. It equals five precisely
for $\gamma>\gamma_5$.
\end{Corollary}
\begin{proof}
The row claim follows from~\eqref{eq:eta},
\eqref{eq:sigma:star}, Theorem~\ref{thm:main:intro} and
Corollary~\ref{cor:r:complete}. Unit demands on the leaves
and zero at the hub give $B=k$ and $\chi_f=1$.

For any batch let $a$ be the hub demand and $b$ the largest
leaf demand. The hub and a leaf of demand $b$ cannot overlap,
so $\chi_f\ge a+b$. With $I$ the leaves, the independent-set
bound in the proof of Theorem~\ref{thm:batch-duration}
gives $T\le b+a$ in the original units. Hence $T=\chi_f=a+b$.
\end{proof}

\Needspace{7\baselineskip}
\subsection{A linear overestimate with simultaneous service}\label{subsec:noconstant}

\Needspace{4\baselineskip}
\begin{Remark}[An attaining demand on the ring]\label{rem:pessimistic}
In the construction of Steps~4--7 in Section~\ref{sec:ring},
give unit demand to every member of $J=L\cup P$ and zero
demand to $s_0$ and $z$. Then $s(H)=r$ and every maximal
schedule satisfies
\[
 T=\chi_f(H,\tau)=1,\qquad B(H,\tau)=r+m/2=\Sigma_\gamma(N).
\]
\end{Remark}

\begin{proof}
The original star survives by restriction, so $s(H)=r$
by~\eqref{eq:unit-neighbors} and Step~1. By Step~6,
$J$ is independent. Thus all unfinished stations must run
together almost everywhere, and every maximal schedule
takes one unit, optimal by any unit demand. Step~7 gives
the hub row $r+m/2$, already the upper bound by
Remark~\ref{rem:schedule} and Theorem~\ref{thm:exact}.
\end{proof}

\medskip\noindent\emph{Strictly positive demands.}
In Remark~\ref{rem:pessimistic} keep unit demand on
$L\cup P$ and give both $s_0$ and $z$ demand $e>0$.
Serve $L\cup P$ for one unit and then $\{s_0,z\}$ for
$e$ units. The latter pair is feasible since $R_z>1$.
A leaf and the hub cannot overlap, so $\chi_f=1+e$.

For $I=L\cup P$, the independent-set bound in the proof
of Theorem~\ref{thm:batch-duration}, in the original time units,
gives $T\le\max_{i\in I}\tau(i)+\sum_{i\notin I}\tau(i)
=1+2e$ for every maximal schedule.

For $N\ge r+3$, Step~7 gives the hub row
$r+m/2+3e/2$, since $z$ also has weight $1/2$. Hence
\[
 \frac{\Sigma_\gamma(N)+3e/2}{1+e}
 \le\frac{B(H,\tau)}{\chi_f(H,\tau)}
 \le\Sigma_\gamma(N).
\]
Thus the supremum over strictly positive demands on this
placement is still $\Sigma_\gamma(N)$. At $\gamma=4$,
$N=10$ and $e=1/10$, the row bound is at least $123/20$,
yet every maximal schedule finishes by $6/5$. The optimum
is $11/10$, so the row ratio is at least $123/22>5$.

More generally, put $\Sigma=\Sigma_\gamma(N)$. In an
optimum with excess service removed, row $i$ accrues
at most $\Sigma$ per unit time while $i$ is absent and
at most $N/2$ while $i$ is active, by Step~3 of
Section~\ref{sec:count}. Since $\Sigma\ge N/2$, maximizing
over rows yields
\[
 B(H,\tau)\le\Sigma\chi_f(H,\tau)
       -(\Sigma-N/2)\min_i\tau(i).
\]
Thus if $\Sigma>N/2$, no strictly positive demand vector
attains the extremal ratio.

By Theorem~\ref{thm:exact} the first order exceeding $r$
is $r+3$. In Example~\ref{ex:seven}, the demand of
Remark~\ref{rem:pessimistic} therefore gives ratio $9/2$.

The first order exceeding the unit disk bound of five
\cite[Corollary~14]{Ganesan:WN:2014} is $13-r$, since
$\Sigma_\gamma(N)$ is nondecreasing and
\[
 \Sigma_\gamma(12-r)=5,\qquad \Sigma_\gamma(13-r)=11/2 .
\]
This gives $11,10,9,8$ stations for $r=2,3,4,5$ respectively,
including nine at $\gamma=4$. The line in
Section~\ref{sec:attain} attains $11/2$ on eleven stations
for every $\gamma>0$ even with all pairs feasible.

\subsubsection{An exact admission algorithm for triples sharing a pair}
On the line obtained by deleting the clients in
Section~\ref{sec:attain}, the only edges are
\[
 \{s_0,z,p_j\},\qquad 1\le j\le m=N-2,\quad m\ge1 .
\]
All stations in $P=\{p_1,\ldots,p_m\}$ can use the same
airtime whenever at most one of $s_0,z$ is active.
The row at $s_0$ charges half the sum of their demands.
An exact algorithm needs only their largest demand and
the two endpoint demands. A network controller can use
these three quantities, updated to include a new airtime
request, to decide whether to admit the request without
extending the frame. The proof below also gives an
explicit schedule whenever admission is possible.

\begin{Proposition}[Exact admission on a line]
\label{prop:exact-admission}
Let $H$ be the hypergraph described above and let
$\tau$ be any nonnegative demand vector. Put
\[
 a=\tau(s_0),\qquad b=\tau(z),\qquad
 c=\max_{1\le j\le m}\tau(p_j).
\]
Then
\[
 \boxed{\displaystyle
 \chi_f(H,\tau)=\max\left\{a,b,c,\frac{a+b+c}{2}\right\}.}
\]
Consequently, all requests can be accommodated within
a frame of duration $t$ if and only if
\[
 a\le t,\qquad b\le t,\qquad c\le t,\qquad
 a+b+c\le2t.
\]
\end{Proposition}

\begin{proof}
In a frame of length $t$ each demand is at most $t$.
A $p_j$ with demand $c$ forms a forbidden triple with
$s_0,z$, so at most two of the three can run together
and $a+b+c\le2t$.

Conversely, under these inequalities run $s_0$ in $[0,a)$
and $z$ in $[t-b,t)$. Outside their overlap each $p_j$
has available time
\[
 t-\max\{0,a+b-t\}=\min\{t,2t-a-b\}\ge c .
\]
All $p_j$ may use this time together, splitting intervals
as needed. No listed triple is active. The least such
$t$ is the displayed optimum.
\end{proof}

\medskip
\noindent\textbf{Worst completion time for the same input.}
Sort $a,b,c$ as $u\ge v\ge w$. Over all maximal schedules
for these demands,
\[
 \max T=u+w .
\]
Indeed, whenever any member of $P$ runs, maximality serves
all unfinished members of $P$. Thus $P$ acts as one job
of length $c$. Together with the two endpoints there are
three jobs, any two of which can run together. While at
least two remain, exactly two run almost everywhere.

A job of length $d$ finishing last waits only while both
other jobs run. Its waiting time is at most the smaller
of their lengths, giving $T\le u+w$ whichever job is last.
For equality, run the two shorter jobs together for $w$
units. Then run the longest job for $u$ units, serving
the middle job alongside it for the first $v-w$ units.
Since $0\le v-w\le u$, this schedule is maximal and takes
$u+w$. Intervals of zero length may be omitted.

By Proposition~\ref{prop:exact-admission},
$\chi_f\ge\max\{u,(u+2w)/2\}$. Using the first term for
$u\ge2w$ and the second otherwise gives $T/\chi_f\le3/2$
for nonzero batches. The loads $(2,1,1)$ attain equality.
For unit demands the worst ratio is $4/3$. Since
$\chi_f=3/2$ and the endpoint rows give $B=(N+1)/2$,
the row ratio $(N+1)/3$ grows without bound.

\Needspace{7\baselineskip}
\subsection{A feasibility test for station placement}\label{subsec:placement}

Recall the forbidden radius $R=\beta^{-1/\gamma}$ from
Section~\ref{sec:star-test}. How many stations in a closed
disk of radius $R$ can transmit simultaneously?

	\Needspace{4\baselineskip}
	\begin{Corollary}\label{cor:placement}
		Let $\gamma,\beta>0$, $k\ge 2$ and $s_0\in\R^2$, and let $R=\beta^{-1/\gamma}$.
		There exists a set $W$ of $k$ distinct points in the closed disk of radius $R$
		centered at $s_0$ such that $E(W-\{w\},w)<\beta$ for every $w\in W$ if and only
		if $F_k(\gamma)<1$, i.e.\ if and only if $k\le r(\gamma)$.  When this holds, $k$
		points placed uniformly on the circle of radius $R$ centered at $s_0$ form such
		a set, and in every such set all pairwise distances exceed $R$.
	\end{Corollary}

\begin{proof}
In a feasible $W$ each pair distance exceeds $R$ because
$R^{-\gamma}=\beta$. Thus $s_0\notin W$ for $k\ge2$.
Adjoining $s_0$ gives $K_{1,k}$ by the star test.
Conversely every $k\le r(\gamma)$ gives a realizable
star by restriction, hence $F_k(\gamma)<1$ by
Theorem~\ref{thm:main:intro}. Under this inequality the
regular placement at radius $R$ has energy
$\beta F_k(\gamma)<\beta$ at every vertex.
\end{proof}
A network planner wishing to deploy as many stations
as possible within the prescribed disk, subject to
simultaneous transmission on the same channel, can
therefore deploy $r(\gamma)$ stations at equal intervals
around its boundary. No placement within the disk can
accommodate more. Prescribed coordinates still require
the individual energy tests.

\Needspace{22\baselineskip}
\subsection{Two maximal schedules for the same demands}
\label{subsec:two-orders}

We now compare two fixed priority orders on a different
collinear network. In a unit disk graph $T/\chi_f\le5$
by Theorem~\ref{thm:batch-duration} and
\cite[Corollary~14]{Ganesan:WN:2014}. On the line below
the ratio can grow linearly. On $K_{m,m}$ minus a perfect
matching, Johnson's interleaved order
\cite[p.~274, Fig.~4 and following text]{Johnson:1974:Approx}
can use $m$ colors when two suffice. Here every pair is
feasible, but a designated pair blocks any third station.
For odd $N$, the forbidden triples, relative demands and
both orders are those of Garey and Graham
\cite[Example~3]{Garey:Graham:1975}. We realize their
instance on a line for every $\gamma>0$. The slower order
attains both upper bounds in Theorem~\ref{thm:batch-duration}.

Fix $\gamma>0$ and $\beta=1$. Identify $t$ with $(t,0)$.
For $N=2m$ with $m\ge2$ or $N=2m+1$ with $m\ge1$, place
unit-demand pairs at $a_j=jD$, $b_j=jD+q$ for $0\le j<m$, where
\[
 D=2+m^{1/\gamma},\qquad 1<q<2,\qquad
 1-q^{-\gamma}<(mD)^{-\gamma}.
\]
Such $q$ exists by continuity at one. For odd $N$ add
$v=mD$ with demand two. A designated pair is feasible
with margin $1-q^{-\gamma}<(mD)^{-\gamma}<m^{-(\gamma+1)}$.
Any third station is within $mD$ of $a_j$, so adding it
to $\{a_j,b_j\}$ overloads $a_j$. A set taking at most
one station per pair, possibly with $v$, has all distances
greater than $D-2$. Each receiver sees at most $m$ others
contributing less than $1/m$ each.

Thus the only edges are triples consisting of a designated
pair and any third station. Even the full weight matrix
does not determine feasibility. For $N=6$ every two
stations share a triple, so every off-diagonal weight
is $1/2$. The set $\{a_0,a_1,a_2\}$ is feasible.
Interchanging the locations of $a_1$ and $b_0$ makes
that same labeled set forbidden without changing a weight.

Scan the unfinished stations in the order $v$ (if present),
then all $a_j$, then all $b_j$, adding each station whenever
feasible. Repeat after each completion. This serves all
$a_j$ for one unit and then all $b_j$ for one, including
$v$ throughout when present. Both sets are
maximal. This is optimal for even $N$ since every feasible
set has size at most $m$ and total demand is $2m$.
For odd $N$ the demand at $v$ proves optimality.

Instead scan the unfinished stations after each completion,
starting at time zero, in the fixed order
$a_0,b_0,\ldots,\allowbreak a_{m-1},b_{m-1}$ followed by $v$ if present.
Add each station whenever feasible. The pairs run successively,
then $v$ runs alone if present. Thus
\[
 \frac{T}{\chi_f}=
 \begin{cases}
 m/2=N/4,&N=2m,\\
 (m+2)/2=(N+3)/4,&N=2m+1 .
 \end{cases}
\]
For odd $N$ the row at $v$ has its own demand two
and $2m$ unit demands of weight $1/2$. Each other row
has value $1+(2m+1)/2$. Thus the interleaved order gives
\[
 T=B=m+2=\frac{N+3}{4}\chi_f
\]
for every odd $N\ge3$, attaining both bounds in
Theorem~\ref{thm:batch-duration} simultaneously.

\medskip
\noindent\textbf{An even-order example for every $\gamma>0$.}
Write $N=2\ell+4$ with $\ell\ge0$. Use $\ell$ pairs,
one group of three and a singleton $v$. At $\beta=1$ set
\[
 h=2^{1/\gamma},\quad D=4h+(4N)^{1/\gamma},\quad
 U=(\ell+2)D .
\]
Choose $0<t<\min\{U^{-\gamma},1-2^{-\gamma}\}$ and
$q=(1-t)^{-1/\gamma}<2$. Start the groups in order at
$0,D,\ldots,(\ell+1)D$ on a line. Extend each pair to
the right by $q$ and space the three stations by $hq$.

A full pair or full group of three is feasible alone.
Its largest load is $1-t$, attained in the latter group
at the middle station. Adding any outsider contributes
at least $U^{-\gamma}>t$ there or at a pair member.
With only proper subsets of the nonsingleton groups,
each internal load is at most $(1-t)/2$. Intergroup
distances exceed $(4N)^{1/\gamma}$, so the external
load is less than $1/4$. In particular every pair of
stations is feasible.

Give each member of a pair demand $1/2$, each member
of the group of three demand $2/3$ and $v$ demand one.
Run $v$ continuously for one unit, switch the pairs at
half time and omit a different member of the group of
three in each third. This is optimal by the demand at $v$.
Scanning the groups consecutively in the stated order
after each completion, starting at zero, serves each
full group alone and $v$ last. Thus
$T/\chi_f=\ell/2+2/3+1=N/4+2/3$.
At $N=4$ this equals $5/3=\rho_4$. For even $N\ge6$ we
do not settle collinear sharpness throughout $0<\gamma<2$.

\medskip
\noindent\textbf{Sharpness at even orders for $\gamma\ge2$.}
Fix $N=2m\ge4$, $n=2m-1$ and $\beta=1$.
Choose $q>1$ close enough to one that
$1-q^{-\gamma}<(2mq)^{-\gamma}$, possible by continuity.
Place $u_i=(i-1)q$ for $1\le i\le n$ and $v=2mq$ on a line.
Give $v$ demand one and give each $u_i$ demand $(m-1)/n$
for odd $i$ and $m/n$ for even $i$.

Every pair is feasible. Any consecutive pair $u_i,u_{i+1}$
blocks every third station by the diameter bound $2mq$.
With $v$ and either parity class the gaps are at least
$2q$. Each receiver sees at most
\[
 2\sum_{\ell\ge1}(2q\ell)^{-\gamma}
 \le(2q^2)^{-1}\sum_{\ell\ge1}\ell^{-2}<1 ,
\]
since $\sum_{\ell\ge1}\ell^{-2}<1+\int_1^\infty t^{-2}\,dt=2$.
Run $v$ with the odd class for $(m-1)/n$ and then with the
even class for $m/n$. Thus $\chi_f=1$ by the demand at $v$.

Scan in order $u_1,\ldots,u_n,v$ from time zero and after
each completion. For $i=1,\ldots,m-1$ the scan serves
\[
 \begin{array}{ll}
 \{u_{2i-1},u_{2i}\} & \text{for }(m-i)/n,\\
 \{u_{2i},u_{2i+1}\} & \text{for }i/n .
 \end{array}
\]
Indeed $u_{2i-1}$ has already received $(i-1)/n$, initially
zero. Its remaining demand is $(m-i)/n$, leaving $i/n$ at
$u_{2i}$. The next odd station can run for that long, with
the last pair finishing together. Finally $v$ runs alone
for one unit. Thus
\[
 T=1+m(m-1)/n=1+\lfloor n^2/4\rfloor/n=\rho_N.
\]
Every $u_i$ belongs to a consecutive pair that forms a
minimal forbidden triple with $v$, so $\Delta_{vu_i}=1/2$.
Every pair is feasible, hence all off-diagonal weights
are at most $1/2$. The row at any station $i$
is therefore at most $(\sum_j\tau(j)+\tau(i))/2$.
The row at $v$ attains this bound and $\tau(v)$ is
largest, so
\[
 B=\frac12\Bigl(\sum_j\tau(j)+\tau(v)\Bigr)
   =1+\frac{m(m-1)}{n}=T.
\]
For $N=2$, two isolated stations with unit demands give
$B=T=\chi_f=1$. Together with the odd-order construction
this proves simultaneous sharpness in
Theorem~\ref{thm:batch-duration} at every order.

\Needspace{7\baselineskip}
\section{Concluding remarks}\label{sec:conclusion}

At $\gamma=4$ only four stations can transmit together
in a disk of one conflict radius
(Corollary~\ref{cor:placement}). As noted after
Corollary~18 in \cite{Ganesan:TMC:2025}, this leaves
the maximum interference degree open.
Theorem~\ref{thm:exact} gives $\Sigma_4(N)=N/2+1$
for $N\ge6$.

In Section~\ref{sec:ring}, as $\rho$ grows and $z$
approaches the unit circle, each $p_t$ contributes
$\rho^{-\gamma}\to0$ at the hub. Its triple with $z$
and the hub still gives weight $1/2$, even with $z$ idle.
Bounding edge size alone cannot prevent linear growth.
The line in Section~\ref{sec:attain} has only triples
and degree $N/2$ for $N\ge3$. This motivates a distance
restriction. Li and Negi \cite[eqs.~(2)--(4)]{Li:Negi:2012}
approximate cumulative interference by restricting
attention to a local set of transmitting links.

\subsection*{When does local information suffice?}
\begin{Proposition}[Locality under a uniform margin]\label{prop:locality}
Let $H$ be generated by a nonempty finite network
$\langle S,\gamma,\beta\rangle$. Put $R=\beta^{-1/\gamma}$
and $\operatorname{diam}(e)=\max_{u,v\in e}d(u,v)$.
For $c\ge1$ let $H_c$ have vertex set $S$ and retain
exactly the edges $e$ of $H$ with
$\operatorname{diam}(e)\le cR$. Then
\[
 \sigma(H_c)\le1+(2c+1)^2 .
\]
Suppose also that in every feasible set each member receives
at most $(1-\delta)\beta$, where $0<\delta\le1$. Then for
$c=2\delta^{-1/\gamma}$ we have $H_c=H$ and
\[
 \sigma(H)\le1+(4\delta^{-1/\gamma}+1)^2 .
\]
\end{Proposition}
\begin{proof}
Fix a station $i$ and a set $J$ of its neighbors independent
in $H_c$. Every member lies within $cR$ of $i$. All forbidden
pairs remain, so members of $J$ have mutual distances greater
than $R$. Disjoint disks of radius $R/2$ about them fit in
a disk of radius $(c+1/2)R$ about $i$. Comparing areas gives
$|J|\le(2c+1)^2$. Each weight is at most one and the second
maximum allows one additional unit.

Now choose a receiver getting at least $\beta$ in a minimal
forbidden set. Removing any other station restores feasibility,
so that station contributes at least $\delta\beta$ there.
All members are therefore within $R\delta^{-1/\gamma}$ of
the receiver. The diameter bound and the first assertion
give the result.
\end{proof}

\noindent\emph{A sharper count.}
Put $A=(2c+1)^2$. In the packing argument at most five
members of $J$ have weight one. They lie within $R$ of
$i$, and among six such points two would subtend an
angle at most $\pi/3$ and be at distance at most $R$.
All remaining weights are at most $1/2$. Thus for $H_c$
we have $\Delta'\le(A+5)/2$ and $\Delta''\le1+A/2$.
Under the margin assumption, take $c=2\delta^{-1/\gamma}$.
Then $H_c=H$, so Step~1 of Section~\ref{sec:count} replaces
five by $r(\gamma)$. Since $r(\gamma)\ge2$,
\[
 \sigma(H)\le \frac{(4\delta^{-1/\gamma}+1)^2+r(\gamma)}2 .
\]

Positions and demands within $2R\delta^{-1/\gamma}$ now
suffice for the exact row at each station, given the model
and $\delta$. This disk contains every incident edge, and
restriction preserves them by Lemma~\ref{lem:restrict}.
For $\gamma=4$ and $\delta=6.25\%$ the radius is $4R$.

\noindent\emph{Why a margin matters.}
In Section~\ref{sec:ring} the feasible pair $\{s_0,z\}$
has relative margin $\rho^{-\gamma}/2\to0$. For fixed
$c\ge1$ take $\rho>c$ satisfying~\eqref{eq:radius}.
A triple from Step~7 is now independent in $H_c$, since
its diameter exceeds $cR$ and every proper subset is feasible.
Its three unit demands fit a unit frame in $H_c$. In $H$
at most two can be served at once, requiring at least
$3/2$ units. Thus feasibility in $H_c$ alone is insufficient.

Common additive noise $0\le\nu<\beta$ replaces the
threshold by $\beta-\nu$, leaving both extremal formulas
unchanged for equal powers in the plane.

\subsection*{What remains when every pair is feasible?}
At fixed $\gamma>0$ the worst ratios to the optimum are
$N/2+O(1)$ for the weighted row bound and $N/4+O(1)$
for the duration of maximal scheduling. Both leading terms
persist when every pair is feasible.

In fact, under this restriction the maximum interference
degree is exactly $N/2$ for every $N\ge2$. Each weight is
at most $1/2$, so $\Delta'\le(N-1)/2$, and Step~3 of
Section~\ref{sec:count} gives $\Delta''\le N/2$.
The line with a common pair in every triple attains $N/2$
(Section~\ref{sec:attain}). On the line with designated
pairs (Section~\ref{subsec:two-orders}), one priority
order is optimal and another gives $T/\chi_f=N/4$ for
even $N\ge4$ and $(N+3)/4$ for odd $N\ge3$.
A fixed positive relative margin in every feasible set
bounds both ratios independently of $N$ by
Proposition~\ref{prop:locality} and
Theorem~\ref{thm:batch-duration}.

The last half unit in Theorem~\ref{thm:exact} decides
a concrete network design question. Take seven stations
at $\gamma=4$ and require the six nonhub stations to be
feasible together. Let each of the six request one unit
of airtime and leave the hub $h$ idle. Four spokes and
one minimal forbidden triple $\{h,z,p_1\}$ would give
a hub row of $4+2/2=5$.
Lemma~\ref{lem:exclude} rules out this design.

Replace the fourth spoke by a second triple
$\{h,z,p_2\}$, using the fourth leaf as $p_2$.
Corollary~\ref{cor:prescribed} shows that this design
is realizable and attains $3+3/2=9/2=\Sigma_4(7)$.
The same argument gives a sharp design rule for every
$\gamma>0$. Under the joint feasibility requirement,
the first triple reduces the maximum number of spokes
from $r(\gamma)$ to $r(\gamma)-1$. Any number of further
triples sharing $h$ and $z$ leaves this maximum unchanged.

\appendix

\Needspace{7\baselineskip}
\section{Proof of Lemma~\ref{lem:pair} (pair inequality)}\label{sec:pair}

Use the notation of Section~\ref{sec:angles} and the
hypotheses of Lemma~\ref{lem:pair}. Claims~1--2 bound the
tangent heights and slopes. At a fixed angle we enclose
the radius under test in a closed interval starting at one.
We minimize $\mathcal W$ on this comparison interval,
whose endpoints need not satisfy~\eqref{eq:threshold}.
Claims~3--6 reduce the proof to the endpoints. Claims~7--9
leave only the first tangent to check at the upper endpoint.
Claims~10--12 reduce that test to four rational comparisons,
verified in Claims~13--15.

Coincident directions give
$D^\gamma=(\mathcal R-1)^\gamma\le\mathcal R^\gamma-1$
since $\mathcal R^\gamma-(\mathcal R-1)^\gamma$ starts
at one and increases. This violates~\eqref{eq:threshold}.
Reflecting $\theta>\pi$ to $2\pi-\theta$ preserves
$\mathcal W$ and can only increase $T_j$ since $b_j\ge0$.
It therefore suffices to treat $0<\theta\le\pi$.

\Needspace{7\baselineskip}
\subsection{Bounds for the two tangents}

\noindent\emph{Claim 1.} $3.1<\pi<22/7$ and
$\pi/(2\sqrt2)<10/9$.
Since $\sin v<v$ for $v>0$,
$\pi>12\sin(\pi/12)=3(\sqrt6-\sqrt2)>3.1$
by squaring and using $\sqrt3<1.733$. For the upper
bound integrate the identity
\[
 \frac{v^4(1-v)^4}{1+v^2}
 =v^6-4v^5+5v^4-4v^2+4-\frac4{1+v^2}
\]
on $[0,1]$. It gives
\[
 22/7-\pi>\tfrac12\int_0^1v^4(1-v)^4\,dv
 =1/1260
\]
by expansion. Now $(22/7-1/1260)^2<800/81$ gives the
last assertion. \qed

\medskip
\Needspace{4\baselineskip}
\noindent\emph{Claim 2.} The following upper bounds are strict.
\begin{equation}\label{eq:constants}
 \begin{array}{c|ccc}
 k&A_1& b_1&T_2(0)\\ \hline
 4&<0.83&<1.06&<1\\
 5&<0.92&<3.15&<1
 \end{array}
 \qquad 0\le b_2<3.15 .
\end{equation}

\noindent\emph{Proof.}
For $k=4$, Lemma~\ref{lem:thresholds}(b) gives
$A_1=2(\sqrt2-1)<0.83$. Thus $b_1<(51/40)0.83<1.06$
by~\eqref{eq:roots}. Since $\theta_2=\pi$, $b_2=0$ and
$T_2(0)=2^{1-\gamma_4}<1$.

For $k=5$, use $c_\pm$ from the proof of
Proposition~\ref{prop:star}. By~\eqref{eq:roots},
\[
 0.08<2/3.6181^{5/2}<A_2=2c_+^{-\gamma_5/2}
 <2/3.6180^2<0.16,
\]
where $3.6181^5<25^2$. Thus $A_1=1-A_2<0.92$.
The squared cotangents $4/c_\pm-1$ give
\[
 \cot^2(\pi/5)<4/1.3819-1<1.38^2,\qquad
 \cot^2(2\pi/5)<4/3.6180-1<1/9 .
\]
Both cotangents are positive. Hence
$b_1<2.45\cdot0.92\cdot1.38<3.15$,
$b_2<2.45\cdot0.16/3<3.15$, and by Claim~1,
\[
 T_2(0)<0.16(1+2.45\cdot(4\pi/5)/3)<1 .
\]
This proves~\eqref{eq:constants}. \qed

\Needspace{7\baselineskip}
\subsection{The first endpoint and the variation with radius}

\noindent\emph{Claim 3.} At radius one,
$\mathcal W(1,\theta)\ge T_j(\theta)$ for both $j$.
We include angles where this endpoint fails~\eqref{eq:threshold}.
For $\pi/3\le\theta\le\pi$ the chord is at least one and
$\gamma\le\gamma_k$, so
$2f_\gamma(\theta)\ge2f_{\gamma_k}(\theta)\ge T_j(\theta)$.
For $0<\theta<\pi/3$ the chord is shorter than one.
Since $\gamma\ge2$, the tangent to $2f_2$ at $\pi/3$ gives
\[
 2f_\gamma(\theta)\ge2f_2(\theta)
 \ge2+2\sqrt3(\pi/3-\theta)\ge T_j(\theta).
\]
Indeed $T_j(\pi/3)\le2f_{\gamma_k}(\pi/3)=2$ and
$b_j<3.15<2\sqrt3$ by Claim~2. \qed

\medskip
\noindent\emph{Claim 4.} The radial derivative has the sign
of $K(\mathcal R)-\cos\theta$ for $\mathcal R>1$, where
\[
 K(u)=\frac{u^{\gamma-1}-u}{u^\gamma-1}.
\]
Indeed, setting $u=\mathcal R$ at fixed angle,
\[
 \frac1\gamma\partial_u\log\mathcal W
 =\frac{u^{\gamma-1}}{1+u^\gamma}-\frac{u-\cos\theta}{D^2}
 =\frac{(u^\gamma-1)(K(u)-\cos\theta)}
 {(1+u^\gamma)D^2}.
\]
All factors outside the sign test are positive. \qed

\medskip
\noindent\emph{Claim 5.} $K$ is nonnegative and nonincreasing.
It vanishes for $\gamma=2$. For $\gamma>2$, set $v=\log u$,
$p=(\gamma-2)/2$ and $q=\gamma/2$. Then
\[
 K=\frac{\sinh(pv)}{\sinh(qv)}>0,\qquad
 v\frac{d}{dv}\log K=pv\coth(pv)-qv\coth(qv)<0 .
\]
Indeed $0<pv<qv$, and $(t\coth t)'$ has the sign of
$\sinh t\cosh t-t$ for $t>0$. This last expression
vanishes at zero and has derivative $2\sinh^2t>0$. \qed

\medskip
\noindent\emph{Claim 6.} Fix $0<\theta\le\pi$. For every
finite $U\ge1$ the minimum of $\mathcal W(u,\theta)$
on $[1,U]$ occurs at an endpoint.

Indeed $D>0$ throughout, so the function is continuous.
For $1<u<U$, if $K(u)\ge\cos\theta$, Claims~4 and~5
give a nonnegative derivative on $(1,u)$. Otherwise
the derivative is negative on $(u,U)$. In either case
one endpoint value is at most the value at $u$.
For $\cos\theta\le0$ the minimum is at one, so Claim~3
suffices. For $\cos\theta>0$ Claim~8 will supply an
upper endpoint $U>\mathcal R$. \qed

\Needspace{7\baselineskip}
\subsection{The other endpoint}

Suppose $\cos\theta>0$ and put $\delta=1/\gamma\in(0,1/2]$.
To find the radius of equality in the second constraint
of~\eqref{eq:threshold}, set, for $0<\alpha\le1/2$,
\[
 J_\delta(\alpha)=1-(1-\alpha)^{2\delta},\qquad
 \Phi_\delta(\alpha)=
 \frac{\alpha^{2\delta}+J_\delta(\alpha)}{2\alpha^\delta}.
\]

\noindent\emph{Claim 7.} $\Phi_\delta$ increases strictly
from limit zero to $2^{\delta-1}$.
Since $2\delta\le1$, $J_\delta$ is convex and vanishes at
zero. Hence its positive secant slopes $J_\delta(\alpha)/\alpha$
are nondecreasing with limit $2\delta$ at zero.
Thus
\[
 2\Phi_\delta(\alpha)=\alpha^\delta+
 \alpha^{1-\delta}J_\delta(\alpha)/\alpha
\]
increases strictly from zero. Substitute $\alpha=1/2$
for the upper value. \qed

\medskip
\noindent\emph{Claim 8.} There is a unique $\alpha_*\in(0,1/2)$
with $\Phi_\delta(\alpha_*)=\cos\theta$, and
$\mathcal R_*=\alpha_*^{-\delta}>\mathcal R$.
For $\mathcal R\le2^\delta$, $D>1$ implies
$\cos\theta<\mathcal R/2\le\Phi_\delta(1/2)$.
For $\mathcal R\ge2^\delta$ use the following equivalence.
For any $u\ge2^\delta$ set $\alpha=u^{-\gamma}$. Dividing
$D(u,\theta)^2$ by $u^2$ gives
\begin{align*}
 D(u,\theta)^\gamma>u^\gamma-1
 &\iff 1+\alpha^{2\delta}-2\alpha^\delta\cos\theta
          >(1-\alpha)^{2\delta}\\
 &\iff \cos\theta<\Phi_\delta(\alpha).
\end{align*}
At $u=\mathcal R$ the hypothesis therefore gives
$\cos\theta<\Phi_\delta(\mathcal R^{-\gamma})$.
In both ranges continuity and Claim~7 yield a unique
$\alpha_*<\min\{1/2,\mathcal R^{-\gamma}\}$ as required.
\qed

\medskip
\noindent\emph{Claim 9.} Only the first tangent remains.
Take $U=\mathcal R_*$ in Claim~6. At $u=\mathcal R_*$
the equality version of the equivalence in Claim~8 gives
$D(\mathcal R_*,\theta)^\gamma=\mathcal R_*^\gamma-1>0$.
Although this endpoint fails~\eqref{eq:threshold}, Claim~2
gives
\[
 \mathcal W(\mathcal R_*,\theta)
 =\frac{1+\alpha_*}{1-\alpha_*}>1>T_2(0)\ge T_2(\theta).
\]
Since $\theta=\arccos\Phi_\delta(\alpha_*)$, Claims~3 and~6
reduce the proof to
\begin{equation}\label{eq:endpoint}
 T_1(\arccos\Phi_\delta(\alpha))\le\frac{1+\alpha}{1-\alpha}
 \qquad(0<\alpha\le1/2). \quad\qed
\end{equation}

\Needspace{7\baselineskip}
\subsection{Reducing the exponent to four rational choices}

\noindent\emph{Claim 10.} At fixed $\alpha\in(0,1/2]$,
$\Phi_\delta(\alpha)$ is convex in $\delta$.
Put $V_*=(1-\alpha)^2/\alpha$. Since
$\alpha\le V_*\le1/\alpha$, $|\log V_*|\le-\log\alpha$.
Differentiating $2\Phi_\delta=\alpha^\delta+
\alpha^{-\delta}-V_*^\delta$ twice yields
\[
 2\partial_\delta^2\Phi_\delta
 =(\log\alpha)^2(\alpha^\delta+\alpha^{-\delta})
  -(\log V_*)^2 V_*^\delta
 \ge(\log\alpha)^2\alpha^\delta>0 .
\]
Lemma~\ref{lem:pair} and~\eqref{eq:roots} put $\delta$
in $[3/8,1/2]$ for $k=4$ and $[1/5,2/5]$ for $k=5$,
since $3/8<20/51$ and $1/5<10/49$. Convexity bounds
$\Phi_\delta$ by the larger endpoint value. \qed

\medskip
\noindent\emph{Claim 11.} For either endpoint $\delta'$,
\[
 \Phi_{\delta'}(\alpha)\le\Psi_{\delta'}(\alpha)
 :=\tfrac12\alpha^{\delta'}+
 (1-2^{-2\delta'})\alpha^{1-\delta'} .
\]
Indeed, in Claim~7 use the secant bound
$J_{\delta'}(\alpha)/\alpha\le2J_{\delta'}(1/2)
=2(1-2^{-2\delta'})$. \qed

\medskip
\Needspace{4\baselineskip}
\noindent\emph{Claim 12.} It suffices to verify, for both choices of $\delta'$ at each $k$,
\begin{equation}\label{eq:affine}
 \mathfrak a_k+\mathfrak b_k\Psi_{\delta'}(\alpha)\le\frac{1+\alpha}{1-\alpha},
 \qquad
 \begin{array}{c|rr}
 k&\mathfrak a_k&\mathfrak b_k\\\hline
 4&0.83&1.06\cdot10/9\\
 5&-0.0565&3.5
 \end{array}
\end{equation}

\noindent\emph{Proof of Claim~12.}
We must bound $T_1(\arccos\Phi_\delta(\alpha))$ from above.
First we bound the inverse sine, using
$\arccos v=\pi/2-\arcsin v$.
 Claim~7 gives $0\le\Phi_\delta\le2^{\delta-1}\le1/\sqrt2$.
On this interval $(\arcsin v)'=1/\sqrt{1-v^2}$ and
$(\arcsin v)''=v(1-v^2)^{-3/2}\ge0$. The chord from zero to $1/\sqrt2$
has slope $(\pi/4)\sqrt2=\pi/(2\sqrt2)<10/9$ by Claim~1.
Hence $\arcsin v\le(10/9)v$.

Write $\theta=\arccos\Phi_\delta(\alpha)$. If $\theta\ge\theta_1$,
$b_1\ge0$ gives $T_1(\theta)\le A_1<1<(1+\alpha)/(1-\alpha)$,
so~\eqref{eq:endpoint} already holds. Otherwise
\[
 0<\theta_1-\theta=\arcsin\Phi_\delta(\alpha)-(\pi/2-\theta_1).
\]
For $k=4$ the subtracted term is zero, so $A_1<0.83$ and $b_1<1.06$ give
$T_1(\theta)\le0.83+(1.06\cdot10/9)\Phi_\delta(\alpha)$.
For $k=5$ the subtracted term is $\pi/10>0.31$.
First replace $b_1$ by $3.15$ in the product with the \emph{positive}
difference, then bound the difference above. The result is
\[
 T_1(\theta)\le 0.92+3.15\big((10/9)\Phi_\delta(\alpha)-0.31\big)
             =-0.0565+3.5\Phi_\delta(\alpha).
\]
Both coefficients of $\Phi_\delta$ are positive. By Claims~10 and~11
we can use the larger of the two bounds $\Psi_{\delta'}(\alpha)$.
If~\eqref{eq:affine} holds for each endpoint, it holds with that
larger bound, regardless of which endpoint gives it for this $\alpha$.
This proves the claimed reduction. \qed

\Needspace{7\baselineskip}
\subsection{The four rational comparisons}\label{sec:rational}

For each endpoint in~\eqref{eq:affine}, use one tangent
point $v$ for both concave powers. Claim~14 chooses $v$
so the quadratic in Claim~15 has negative discriminant.

\noindent\emph{Claim 13.} If $v>0$, $\ell\ge v^{\delta'}/2$
and $h\ge(1-2^{-2\delta'})v^{1-\delta'}$, the left side
of~\eqref{eq:affine} is at most $X+Y\alpha$ whenever
\begin{align*}
 X&\ge X_0:=\mathfrak a_k+
 \mathfrak b_k((1-\delta')\ell+\delta'h),\\
 Y&\ge Y_0:=\mathfrak b_k(\delta'\ell+(1-\delta')h)/v .
\end{align*}
Indeed, for $0<\omega<1$ concavity gives
$\alpha^\omega\le v^\omega(1-\omega+\omega\alpha/v)$.
Taking $\omega=\delta',1-\delta'$ gives
\[
 \Psi_{\delta'}(\alpha)
 \le\ell(1-\delta'+\delta'\alpha/v)
 +h(\delta'+(1-\delta')\alpha/v).
\]
Both factors are positive. Multiplying by $\mathfrak b_k>0$,
adding $\mathfrak a_k$ and collecting coefficients gives
$X_0+Y_0\alpha\le X+Y\alpha$. \qed

\medskip
\Needspace{12\baselineskip}
\noindent\emph{Claim 14.} For $Z=4Y(1-X)-(1+X-Y)^2$, the following rows
satisfy the bounds in Claim~13 and have $Y,Z>0$.
\[
\begin{array}{cccccccc}
\toprule
 k&\delta'&v&\ell&h&X&Y&Z\\
\midrule
 4&1/2&1/16&0.1250&0.1250&0.978&2.356&0.064444\\
 4&3/8&1/16&0.1768&0.0717&0.992&2.094&0.056604\\
 5&2/5&1/5 &0.2627&0.1621&0.723&3.541&0.618304\\
 5&1/5&1/8 &0.3299&0.0459&0.900&2.876&0.197824\\
\bottomrule
\end{array}
\]

\noindent\emph{Proof of Claim~14.}
We clear the fractional powers to check the bounds on $\ell,h$
at the chosen $v$. We then subtract the exact coefficients of
Claim~13 to check the direction of rounding. The signs of $Y,Z$
follow directly from the displayed rational entries.
Write $\delta'=p_*/q_*$ in lowest terms.
Use the following lower bounds $d_*$ for $2^{-2\delta'}$. The last two
columns are the exact excesses over the two expressions of Claim~13.
\[
\begin{array}{cccccc}
\toprule
 \delta'&d_*&(2\ell)^{q_*}\ \text{vs.}\ v^{p_*}
 &h^{q_*}\ \text{vs.}\ (1-d_*)^{q_*}v^{q_*-p_*}&X-X_0&Y-Y_0\\
\midrule
 1/2&0.5     &=&=&7/9000&1/2250\\
 3/8&0.59460 &>&>&677/3600000&11/75000\\
 2/5&0.57434 &>&>&89/100000&1/20000\\
 1/5&0.75785 &>&>&13/20000&1/2500\\
\bottomrule
\end{array}
\]
For each row check the following rational comparisons
by clearing denominators.
\[
 d_*^{q_*}2^{2p_*}\le1,\qquad
 (2\ell)^{q_*}\ge v^{p_*},\qquad
 h^{q_*}\ge(1-d_*)^{q_*}v^{q_*-p_*}.
\]
The first gives $d_*\le2^{-2\delta'}$, so the last two
give $\ell\ge v^{\delta'}/2$ and
$h\ge(1-2^{-2\delta'})v^{1-\delta'}$ by positive roots. For example,
the row $\delta'=3/8$ uses $0.59460^8\,2^6<1$,
$0.3536^8>1/16^3$ and $0.0717^8>0.40540^8/16^5$.
The last two columns follow by substitution in Claim~13
with $\mathfrak b_4=53/45$ or $\mathfrak b_5=7/2$.
All eight differences are positive. \qed

\medskip
\Needspace{4\baselineskip}
\noindent\emph{Claim 15.} Inequality~\eqref{eq:endpoint} holds for every $0<\alpha\le1/2$.\nopagebreak

\noindent\emph{Proof of Claim~15.}
For each row Claims~13 and~14 bound the left side of~\eqref{eq:affine}
by $X+Y\alpha$. We compare this line with $(1+\alpha)/(1-\alpha)$ by
reducing the difference to a quadratic with negative
discriminant $-Z$.
Multiplying by $1-\alpha>0$, subtracting and completing the square gives
\[
 1+\alpha-(1-\alpha)(X+Y\alpha)
 =Y\alpha^2+(1+X-Y)\alpha+1-X
 =Y\left(\alpha+\frac{1+X-Y}{2Y}\right)^2+\frac{Z}{4Y}>0.
\]
Both $Y$ and $Z$ are positive in each row of Claim~14.
This proves~\eqref{eq:affine} and hence~\eqref{eq:endpoint}. \qed

\medskip
\noindent\emph{Completion of the proof of Lemma~\ref{lem:pair}.}
For $\cos\theta>0$, Claim~3 bounds both tangents at radius one.
At $\mathcal R_*$, Claim~9 bounds the second tangent and Claim~15
bounds the first. Since $1\le\mathcal R<\mathcal R_*$, Claim~6
gives the desired inequalities at $\mathcal R$. Claim~6 already
settled $\cos\theta\le0$. Reflection covers the remaining angles,
proving Lemma~\ref{lem:pair}. \qed

\Needspace{8\baselineskip}
\section*{Acknowledgments}

The author used Claude (Anthropic) and Codex (OpenAI)
for literature searches, mathematical derivations and
checks, and drafting and editing parts of the abstract,
introduction, preliminaries, proofs and concluding remarks.
This work included the geometry in
Sections~\ref{sec:stars}--\ref{sec:examples} and
Appendix~\ref{sec:pair}, and the scheduling arguments
in Section~\ref{sec:implications}. Codex also assisted
with manuscript review and revisions to the illustrations
in Section~\ref{sec:sigma}. Remark~\ref{rem:lean} describes
the tools' roles in the Lean formalization. The author is
responsible for the contents of the paper.

The author's access to OpenAI models was supported in part by a grant from the
ChatGPT for Academic Researchers Program.

\small
\bibliographystyle{myplain}
\bibliography{refs_ag}

\end{document}